\documentclass[runningheads,envcountsame,envcountsect]{llncs}
\usepackage[T1]{fontenc}
\usepackage{stmaryrd}
\usepackage{silence}
\usepackage{amsmath}
\usepackage{amssymb}
\usepackage{aligned-overset}
\usepackage{graphicx}
\usepackage{emptypage}
\usepackage{paralist}
\usepackage{xcolor}
\usepackage{mathrsfs}
\usepackage[hidelinks,breaklinks]{hyperref}
\usepackage{aliascnt}

\usepackage{pifont}
\usepackage{booktabs}
\newcommand{\cmark}{\ding{51}}
\newcommand{\xmark}{\ding{55}}

\usepackage{etoolbox}
\AtEndEnvironment{proof}{\qed}

\usepackage{makecell}
\usepackage{multirow,bigstrut}
\usepackage{algpseudocode}
\usepackage{ bbold }
\usepackage{cleveref}
\usepackage{tikz}
\usetikzlibrary{arrows.meta, positioning,automata,patterns}
\usepackage{float}
\usepackage[scr=dutchcal]{mathalpha}
\usepackage{thm-restate}

\makeatletter
\renewcommand\subsubsection{\@startsection{subsubsection}{3}{\z@}%
                       {-12\p@ \@plus -4\p@ \@minus -4\p@}%
                       {6\p@ \@plus 2\p@ \@minus 2\p@}%
                       {\normalfont\normalsize\bfseries\boldmath
                        \rightskip=\z@ \@plus 8em\pretolerance=10000 }}
\g@addto@macro\appendix{\crefalias{section}{appendix}%
  \crefalias{subsection}{appendix}\crefalias{subsubsection}{appendix}}
\makeatother

\makeatletter
\newcommand{\nestgap}{\\[\dimexpr 4pt-\ht\@arstrutbox-\dp\@arstrutbox\relax]}
\makeatother

\def\reals{\mathbb{R}}
\newcommand{\eps}{\varepsilon}

\newcommand{\natur}{\mathbb{N}}

\newcommand{\E}{E}
\newcommand{\G}{\mathcal{G}}
\newcommand{\V}{\mathcal{V}}
\newcommand{\Vbid}{\V_{\mathit{bid}}}
\newcommand{\bud}{B}
\newcommand{\budprof}{\boldsymbol{\bud}}
\newcommand{\bid}{\mathscr{b}}
\newcommand{\bidprof}{\boldsymbol{\bid}}
\newcommand{\vertprof}{\boldsymbol{u}}
\newcommand{\off}{\mathscr{o}}
\newcommand{\offprof}{\boldsymbol{\off}}
\newcommand{\offset}{\mathcal{O}}
\newcommand{\confset}{\mathcal{C}}
\newcommand{\winf}{\mathsf{win}}

\newcommand{\pay}{\mathsf{pay}}
\newcommand{\bidmech}{\mathcal{M}}

\newcommand{\pathset}{\mathsf{Path}}
\newcommand{\strat}{\sigma}
\newcommand{\stratprof}{\boldsymbol{\sigma}}
\newcommand{\stratprofbis}{\boldsymbol{\tau}}
\newcommand{\spec}{\varphi}
\newcommand{\specprof}{\boldsymbol{\varphi}}
\newcommand{\set}[1]{\{#1\}}

\newcommand{\reachavoid}{\mathsf{ReachAvoid}}

\newcommand{\play}{\pi}
\newcommand{\win}{\mathcal{W}}
\newcommand{\players}{\mathcal{P}}
\newcommand{\notplayers}{-\players}
\newcommand{\closure}[1]{\mathsf{Cl}\!\left(#1\right)}
\newcommand{\longclosure}[1]{\mathsf{Cl}\!\left(#1\right)}
\newcommand{\interior}[1]{\mathsf{Int}\!\left({#1}\right)}

\newcommand{\allbudprof}{\mathcal{\reals}^n_{+}}
\newcommand{\length}{N} % binary encoding length of the input
\newcommand{\Pre}{\mathsf{Pre}}
\newcommand{\Post}{\mathsf{Post}}
\newcommand{\cp}{\mathsf{cp}}
\newcommand{\QE}{\mathsf{QE}}

\begin{document}
\title{Multiplayer Bidding Games}
\author{Léonard Brice\inst{1}\and
Ehsan Goharshady\inst{1}\and
Thomas Henzinger\inst{1}\and 
Pavol Kebis\inst{1} \and 
Kaushik Mallik\inst{2} \and
Satya Prakash Nayak\inst{1}}
%\author{Anonymous Author(s)}
%
\authorrunning{L. Brice et al.}
% \authorrunning{Anonymous}
\institute{Insitute of Science and Technology Austria (ISTA)
\email{\{lbrice,egoharsh,tah,pkebis,snayak\}@ista.ac.at}\\
\and
IMDEA Software Institute\\
\email{kaushik.mallik@imdea.org}}

% \acknowledgements{}

%
\maketitle              % typeset the header of the contribution
\begin{abstract}
Bidding games model sequential decision-making problems that combine strategic choices with auctions.
While most applications involve multiple competing parties, existing work on continuous bidding (where bids are real-valued rather than discrete) has only studied two-player games.
In this paper, we initiate the study of multiplayer continuous bidding games with bounded-time reach-avoid specifications with an arbitrary number of players.
These games are played on finite graphs where each vertex is either a control vertex, owned by one of the players, or a bidding vertex.
A token moves from vertex to vertex: at control vertices, the owner chooses the successor; at bidding vertices, players submit bids from their budgets in an auction, and the highest bidder chooses the successor.
We consider several bidding mechanisms that distribute payments differently
among players, extending existing two-player mechanisms---like Richman, Poorman,
and All-pay---to the multiplayer setting, and study their game-theoretic properties
under both zero-sum and non-zero-sum settings.
For zero-sum games, we establish determinacy for almost all budget configurations under a broad class of mechanisms, and provide symbolic dynamic programming algorithms using linear real arithmetic to compute winning budget regions.
For non-zero-sum games, we prove existence of Nash equilibria for almost all budget configurations under appropriate mechanisms, and provide algorithms to compute the budget regions admitting equilibria with specific coalitions of winners.

\end{abstract}

\section{Introduction}

\textit{Bidding games} model sequential decision-making problems that combine strategic choices with auctions~\cite{LLPSU99,avni2020survey}; applications include online advertisements~\cite{avni2018infinite} and mechanism design in multi-agent systems~\cite{avni2024auction}.
These games are played on directed graphs in which each vertex is either a \textit{control vertex}, owned by one of the players, or a \textit{bidding vertex}.\footnote{We build upon the model of \textit{generalized} bidding games~\cite{DBLP:conf/concur/AsadiHGKM26}, which extends the classical model with exclusively bidding vertices.}
The game proceeds as follows.
Initially, each player is allocated a budget of imaginary money, and a token is placed on a designated initial vertex.
At each step, the token moves to a successor of its current vertex, and who chooses the successor depends on the type of vertex. At a control vertex, its owner chooses. At a bidding vertex, an auction takes place: the players submit bids within their budgets, the highest bidder wins the right to choose the successor, and the budgets are updated according to a prespecified \textit{bidding mechanism}.
This process continues indefinitely, and the protagonist wins if the resulting infinite path satisfies a given temporal specification.

Although most potential applications of bidding games require more than two players, nearly all existing works study variants of the two-player setting~\cite{avni2020survey}.
In this paper, we consider multiplayer bidding games, and study their game-theoretic properties such as determinacy, and develop algorithms for determining the winner.
We consider a broad family of multiplayer bidding games, which share the same kind of arena---with control and bidding vertices---but differ in their bidding mechanisms and winning conditions.

Our bidding mechanisms extend existing ones from the two-player setting.
Some extensions are immediate, like \textit{Poorman}, where the winner%
\footnote{One of the highest bidders wins, with ties resolved in a predetermined manner.}
pays their bid to the bank and the money is permanently lost, and \textit{All-pay}, where all players pay their bids to the bank: these mechanisms extend naturally to the multiplayer setting.
On the other hand, the widely used Richman mechanism does not extend beyond two players. Recall that in two-player Richman games, the winner pays their bid to the opponent. With three or more players, there are multiple options to distribute the winner's bid among the multiple opponents.
To address this, we introduce two natural generalizations: \textit{Richman-equal}, where the winner's bid is split equally among the opponents, and \textit{Richman-proportional}, where it is split in proportion to the opponents' bids.
Many of our technical results go beyond these concrete bidding mechanisms.
We introduce families of bidding mechanisms, namely linear, self-linear,
and winner-linear, based on the shape (linearity, dependence between individuals' bids and budgets, etc.) of the functions that describe them.

We consider bounded-horizon reach-avoid specifications, with both zero-sum and non-zero-sum winning conditions.
In the zero-sum setting, the players are partitioned into two teams with complementary specifications, and the goal is to determine which team can guarantee that its specification is satisfied.
This raises some fundamental challenges that go beyond the two-player zero-sum setting.
The root cause is that, with just two players and for a wide variety of mechanisms including Richman and Poorman, who wins the game from a given
vertex and a given budget allocation is determined by a threshold on the ratio
of the players' budgets: above this threshold player~$1$ wins, below the threshold
player $2$ wins, and on the threshold, the outcome depends on the tie-breaking
mechanism.
The algorithmic problems then boil down to finding this threshold, and for bounded-horizon specifications, thresholds can be computed using dynamic programming.
With more than two players, it is no longer possible to attribute winning simply to a scalar threshold ratio, as we show in the following example.

\begin{figure}
    \centering
    \tikzset{every state/.style={inner sep=0pt, outer sep=0pt, minimum size=15pt, font=\footnotesize}}
    \begin{tikzpicture}[node distance=0.5cm]
        \node[state,initial]    (v0)     at  (0,0)  {$v_0$};
        \node[state]    (v1)    [right=of v0]   {$v_1$};
        \node[state,accepting]    (v2)    [right=of v1]   {$v_2$};
        \node[state]    (v3)    [right=of v2]     {$v_3$};

        \path[->]
            (v0)    edge    (v1)
                    edge[bend right]    (v2)
            (v1)    edge    (v2)
                    edge[bend right]    (v3);

        % Add images next to vertices
        \node[above=-5pt of v0] {\includegraphics[width=1cm]{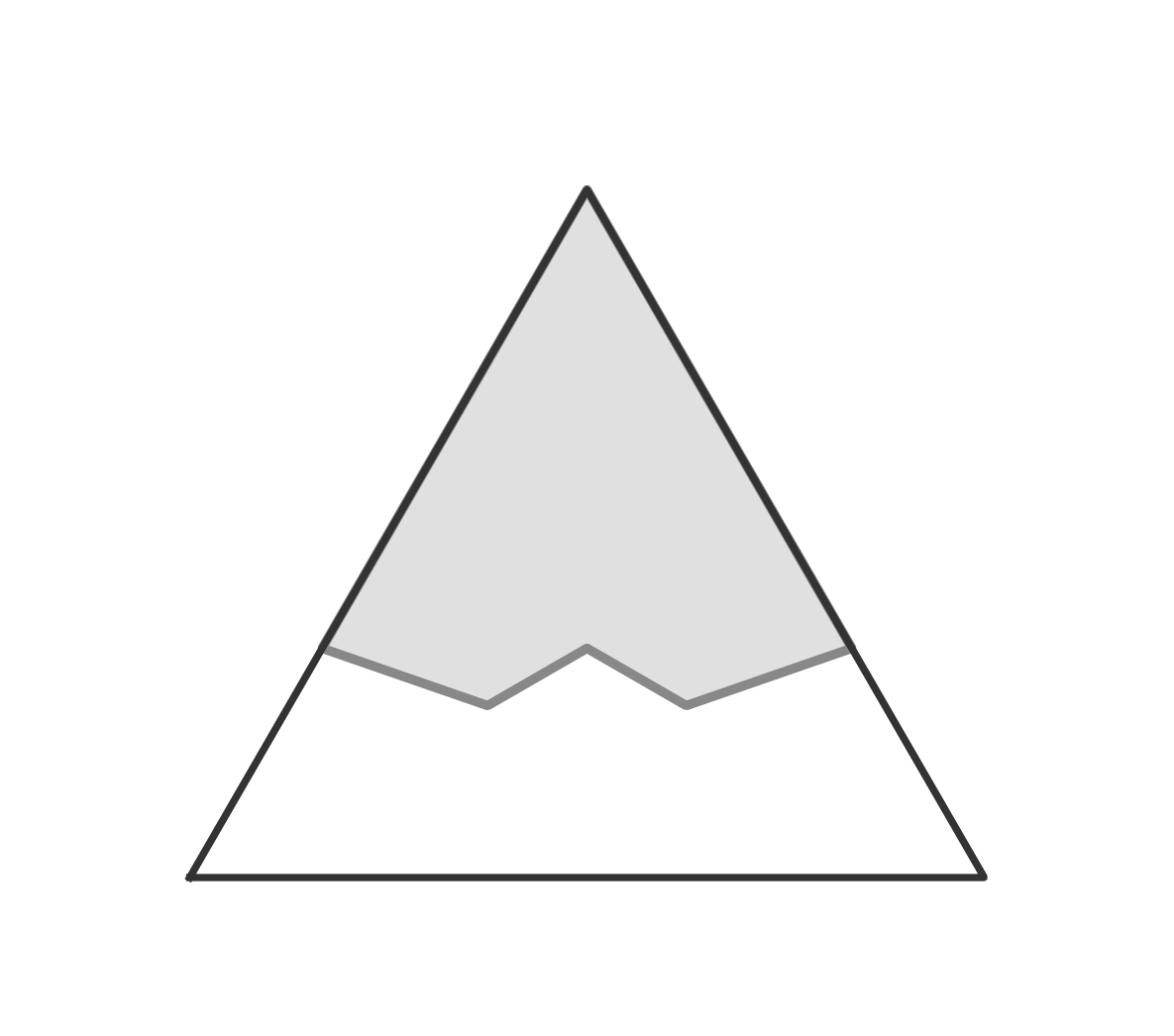}};
        \node[above=-5pt of v1] {\includegraphics[width=1cm]{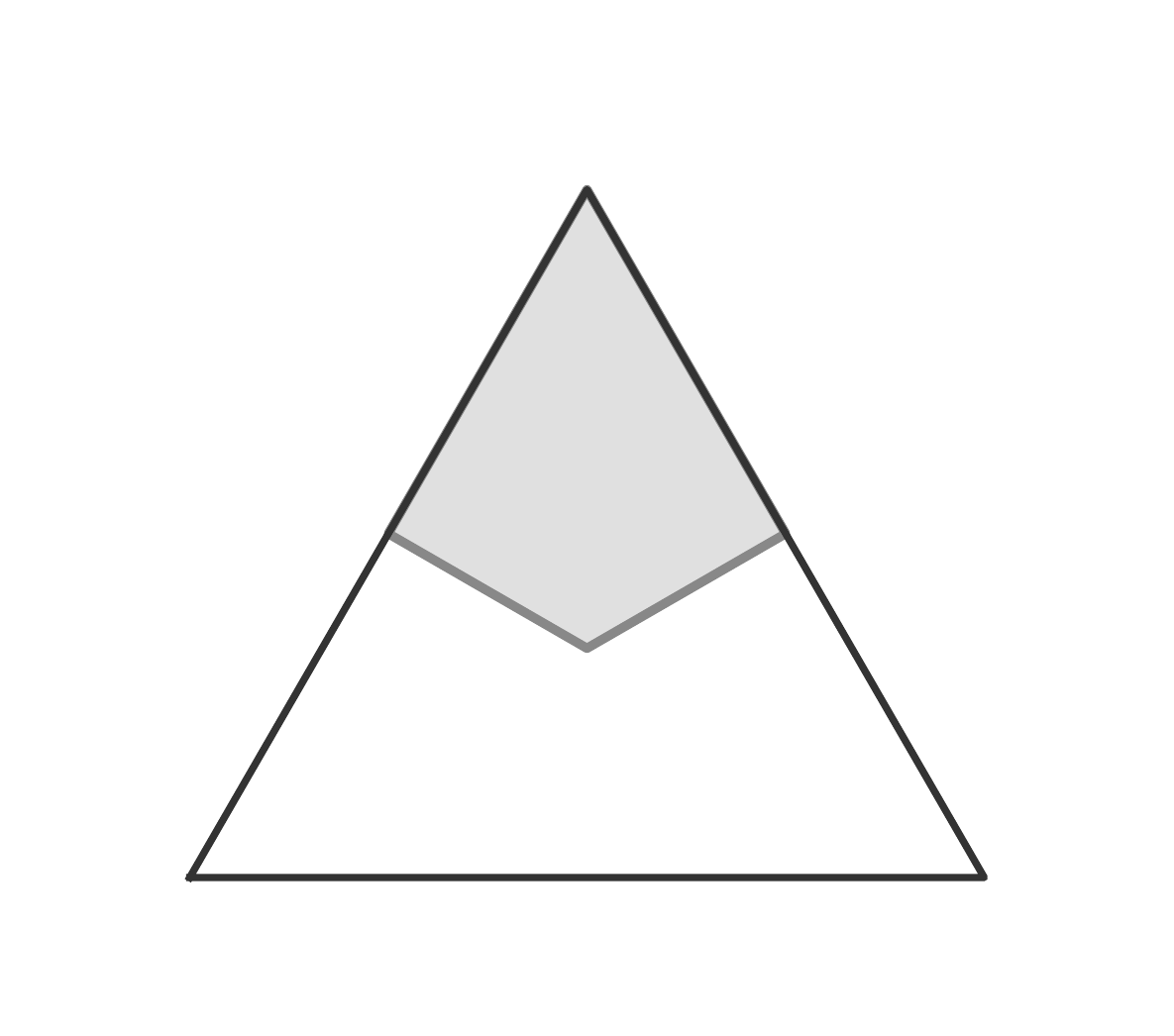}};
        \node[above=-5pt of v2] {\includegraphics[width=1cm]{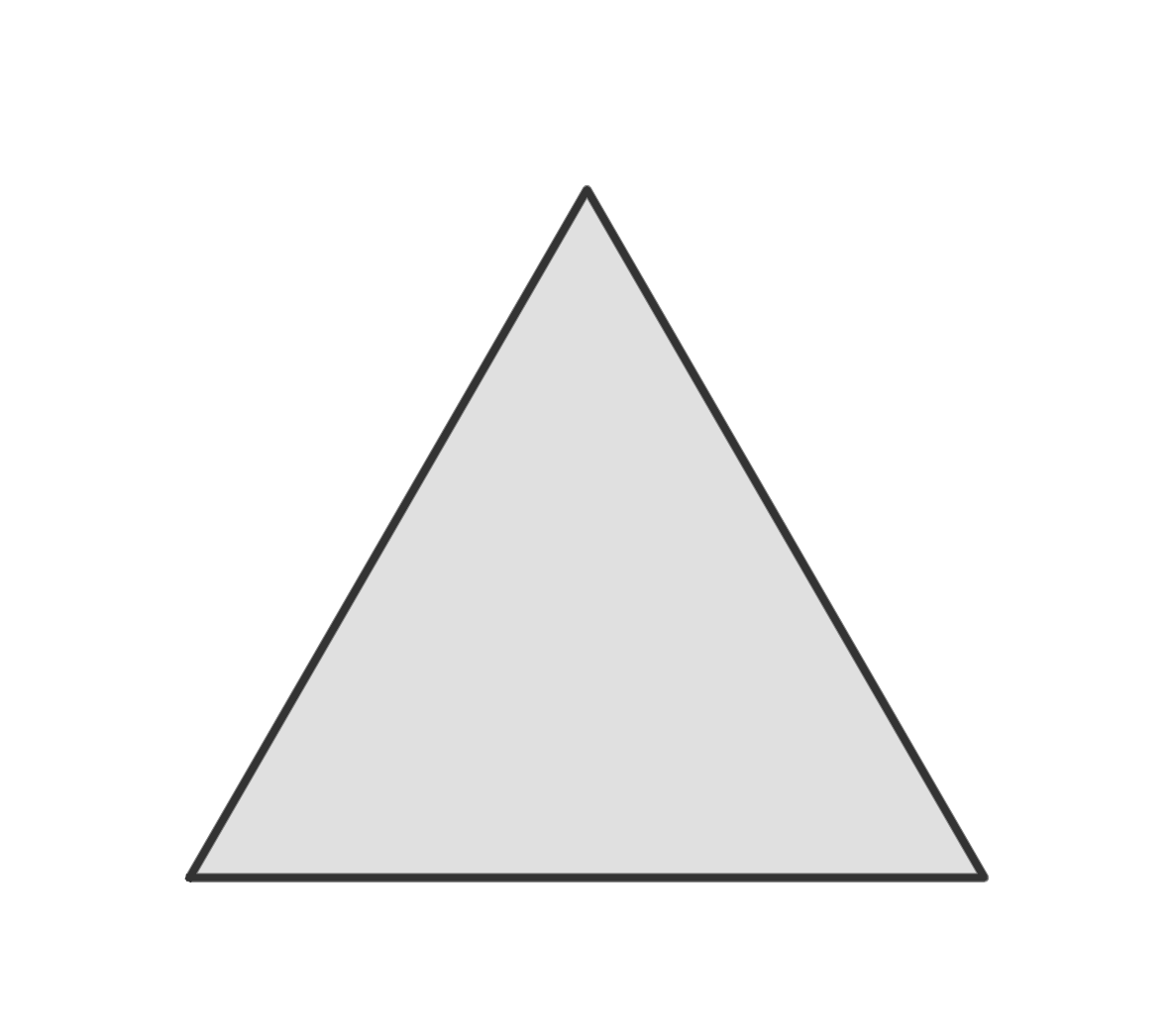}};
        \node[above=-5pt of v3] {\includegraphics[width=1cm]{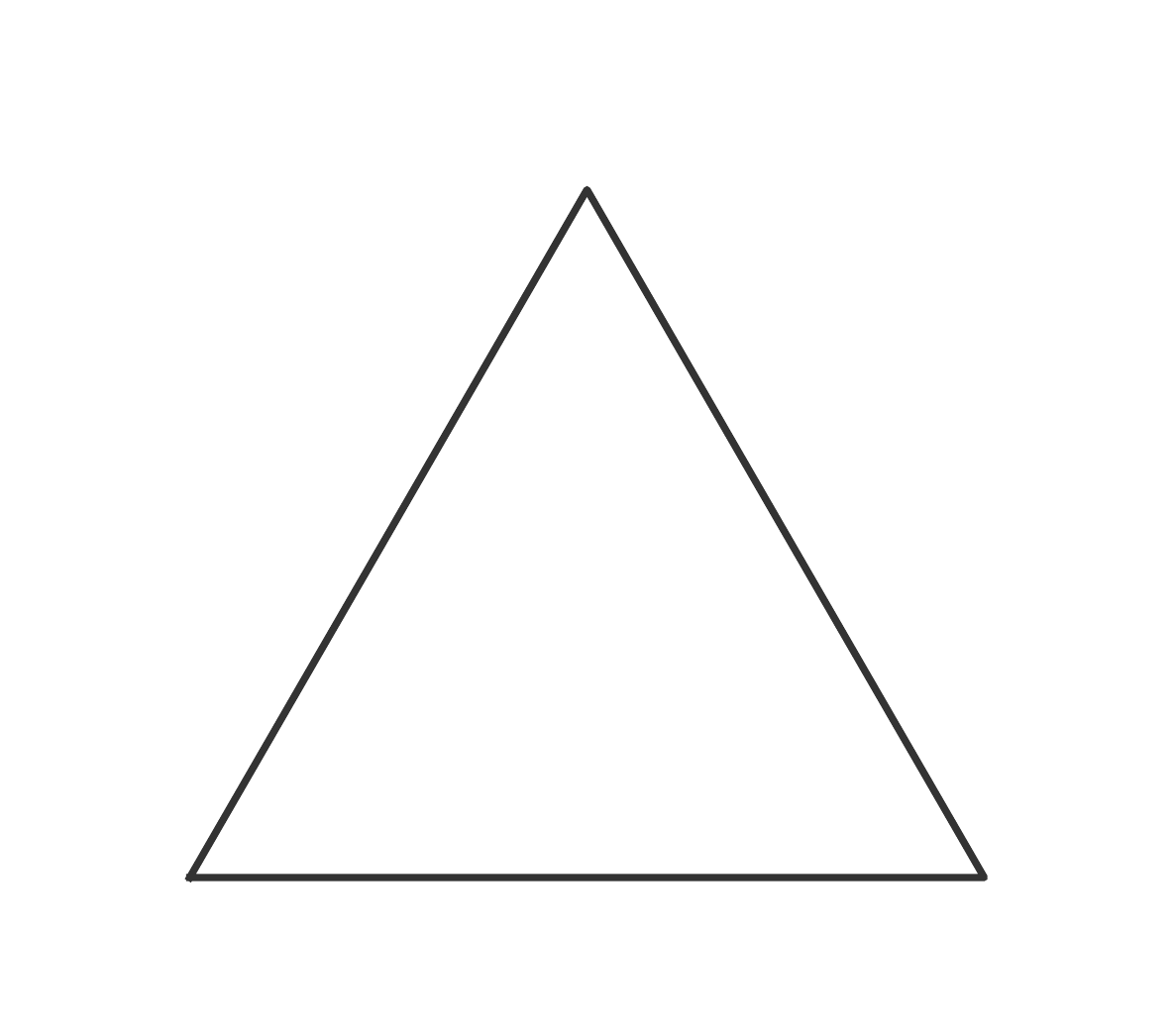}};
    \end{tikzpicture}
    \hspace{0.2cm}
    \begin{tikzpicture}[node distance=0.5cm]
        \node[state,initial]    (v0)     at  (0,0)  {$v_0$};
        % \node[state]    (v1)    [above right=of v0]   {$v_1$};
        \node[state]    (v1)    [right=of v0]   {$v_1$};
        \node[state]    (v2)    [right=of v1]     {$v_2$};
        \node[state]    (v3)    [right=of v2]   {$v_3$};
        % \node[state]    (v5)    [above right=of v4]     {$v_5$};
        \node[state,accepting]    (v4)    [right=of v3]     {$v_4$};

        \path[->]
            (v0)    %edge    (v1)
                    edge    (v1)
            (v1)    edge    (v2)
                    edge[bend right]    (v3)
            (v3)    edge    (v2)
                    edge    (v4);

        % Add images next to vertices
        \node[above=-5pt of v0] {\includegraphics[width=1cm]{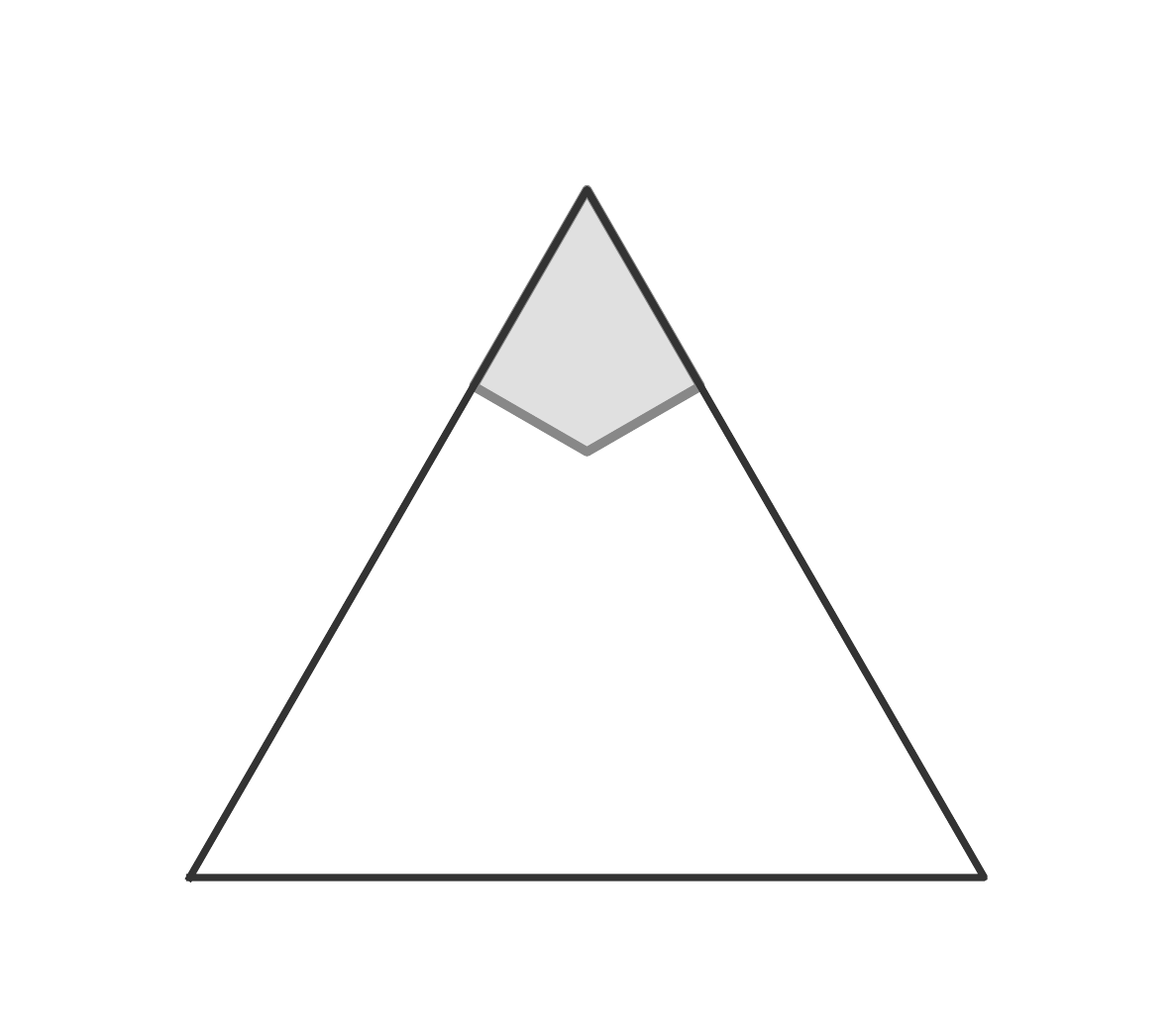}};
        \node[above=-5pt of v1] {\includegraphics[width=1cm]{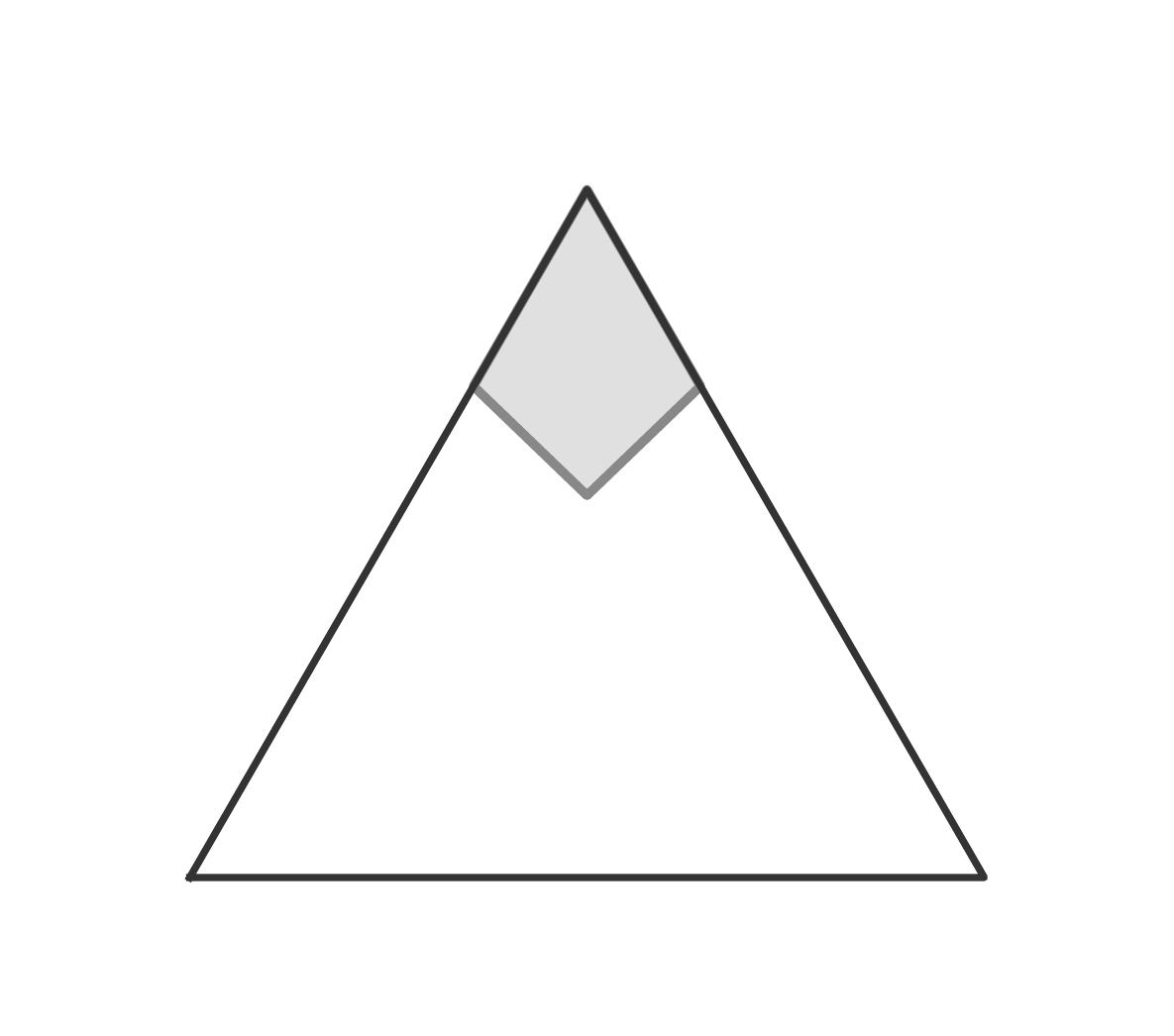}};
        \node[above=-5pt of v2] {\includegraphics[width=1cm]{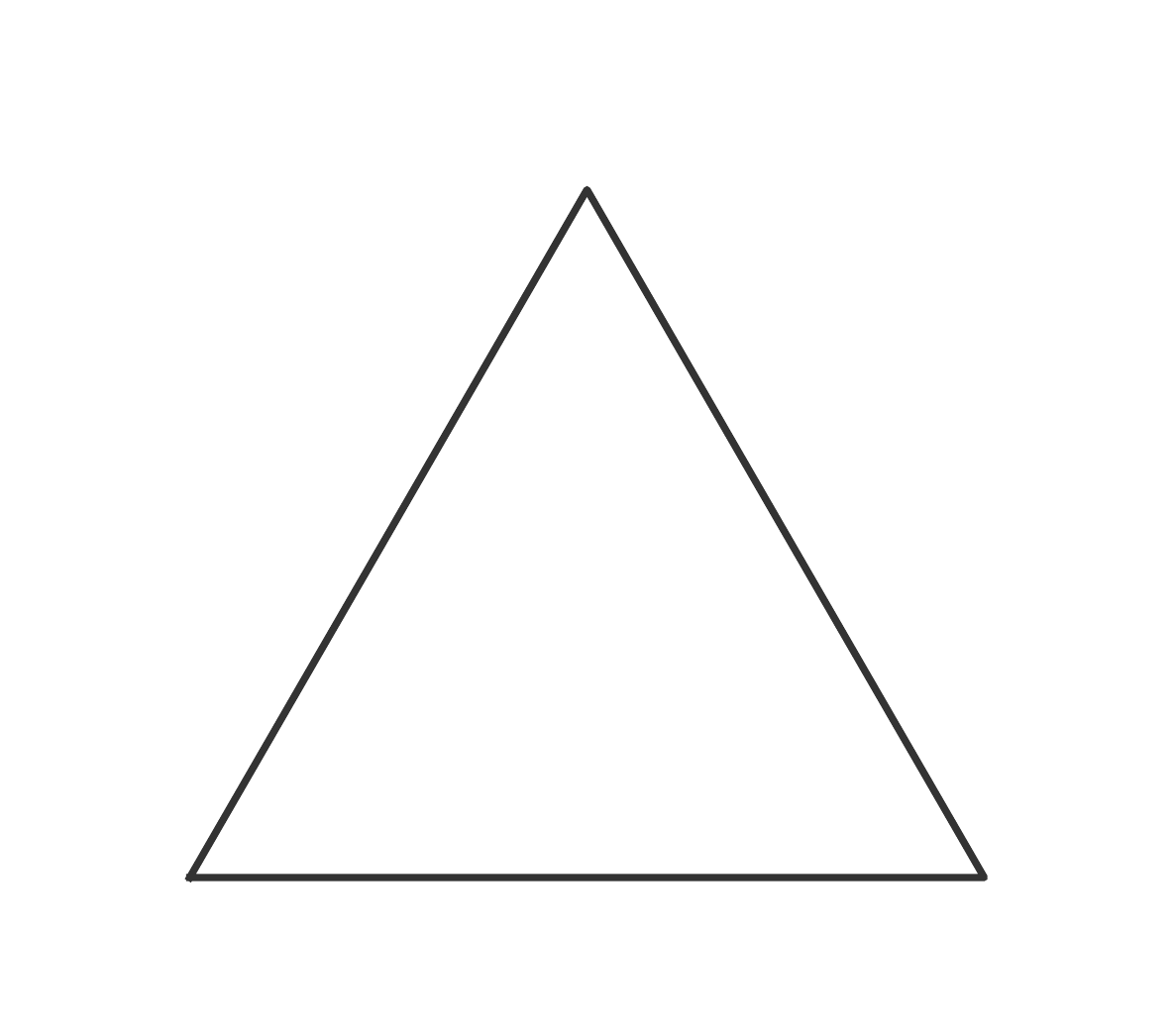}};
        \node[above=-5pt of v3] {\includegraphics[width=1cm]{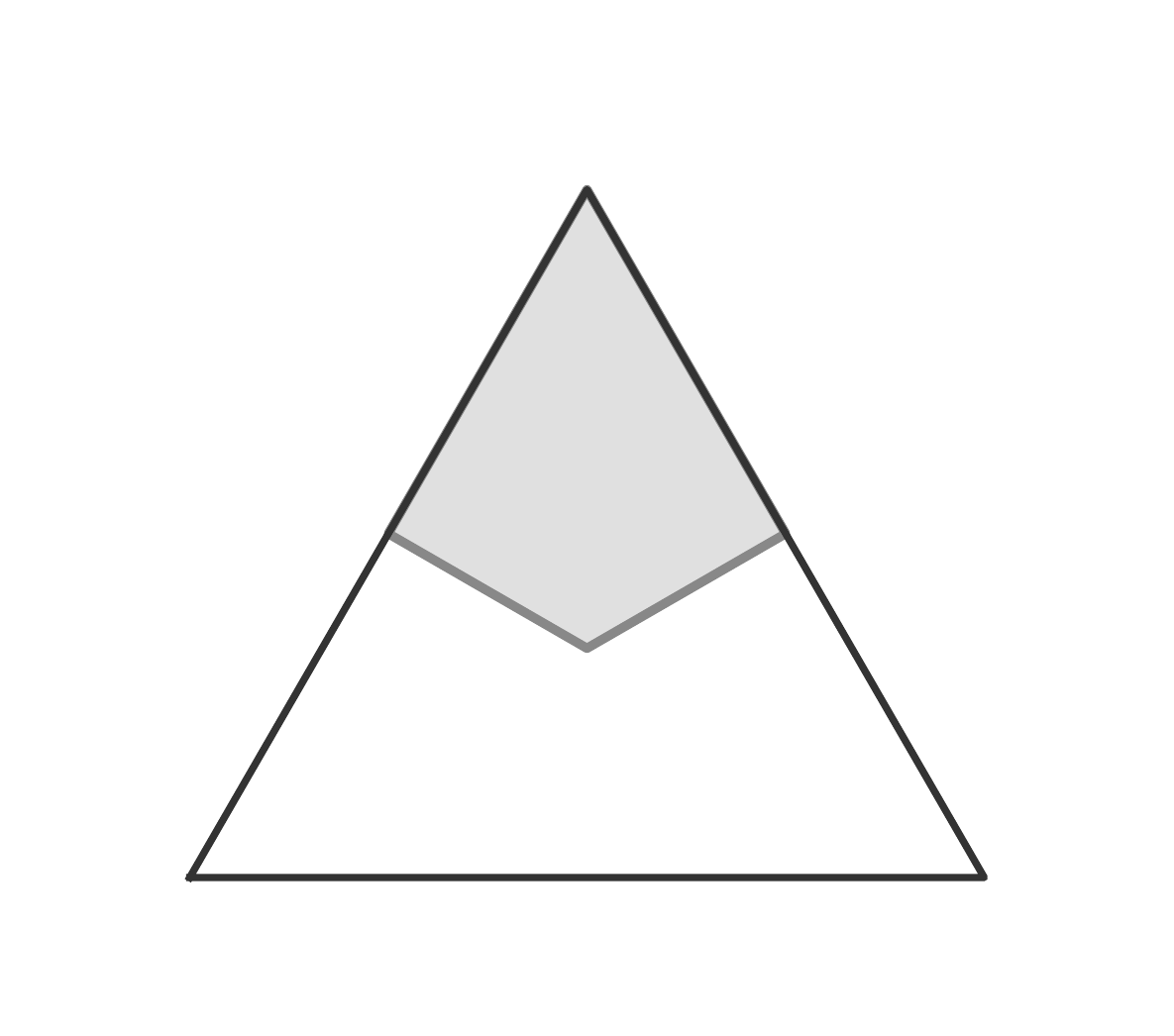}};
        \node[above=-5pt of v4] {\includegraphics[width=1cm]{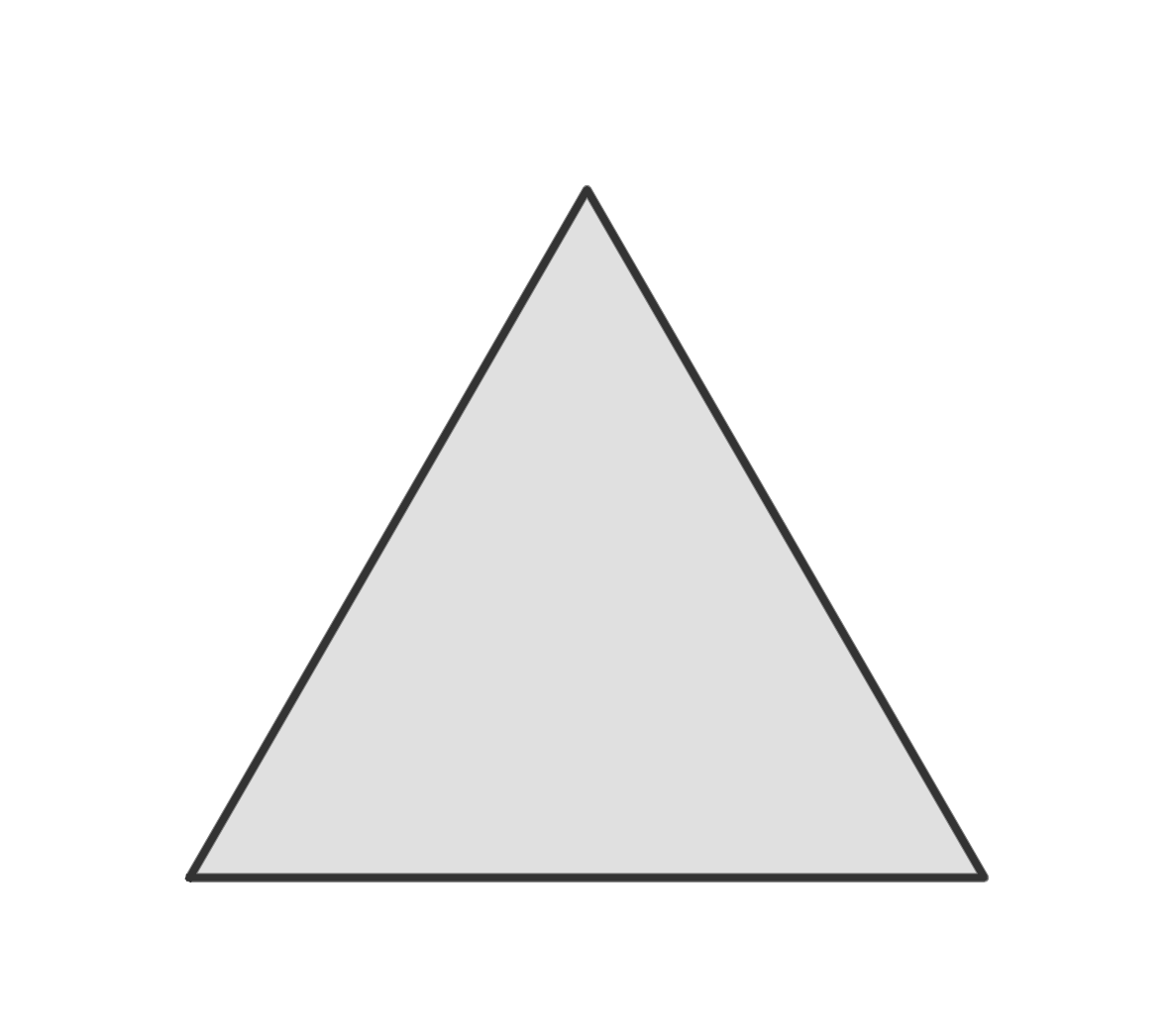}};
    \end{tikzpicture}
    \caption{Illustrative examples of $3$-player zero-sum bidding games between
    players $\{1,2,3\}$, where player~$1$'s goal is to reach the double circle
    vertices, against every adversarial strategy of the set  $\{2,3\}$ of
    opponents. 
    The LEFT and RIGHT subfigures use Poorman and Richman-equal mechanisms, respectively, and all vertices are bidding vertices.
    The set of all normalized budget profiles of the players forms a simplex---depicted using triangles in which the top, bottom-left, and bottom-right corners correspond to maximum
    budgets for players~$1$, $2$, and $3$, respectively; the budget for each player decreases linearly
    along the perpendicular from that player's corner to the opposite edge.
    The set of profiles winning for player~$1$ is shown as shaded regions within
    the simplex next to each vertex.
    }
    \label{fig:illustrative example}
\end{figure}
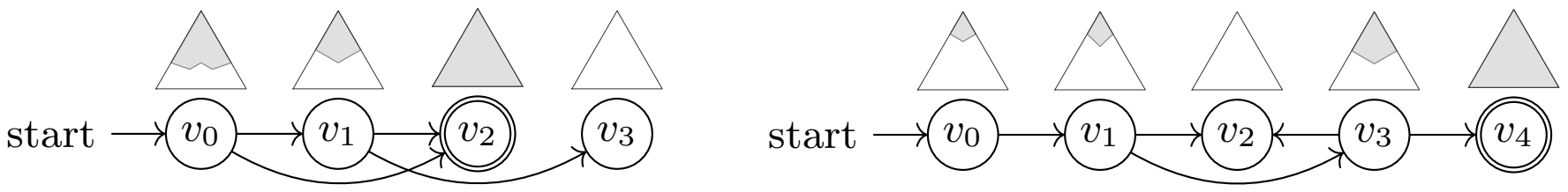

\begin{example}[Winning in two-player versus multiplayer zero-sum bidding games]
    Consider the $3$-player zero-sum bidding game in the left sub-figure of
    Figure~\ref{fig:illustrative example}.   
    Clearly, from $v_1$, player~$1$ wins the game iff his budget is larger than
    the budgets of both the opponents (with worst-case tie-breaking).
    For example, in $v_1$, the budget profile $(0.4,0.3,0.3)$ is winning for
    player~$1$, but the profile $(0.4,0.6,0)$ is losing.
    In both cases, the ratio of player~$1$'s budget to the sum of
    opponents budgets is the same, namely $0.4/0.6$, but the outcomes are
    different.
    In contrast, in two-player games, this ratio would uniquely determine the winner.
    
    Additionally, in two-player games, the game outcome is monotone in the
    budget of player~$1$, i.e., if the budget $\bud_1$ is sufficient for player~$1$ to win then so
    is every $\bud_1'>\bud_1$.
    This is no longer the case for multiplayer games: the
    profile $(0.4,0.3,0.3)$ is winning for player~$1$ but $(0.45,0.55,0)$ is
    losing, despite player~$1$ having more budget in the latter case.
    In fact, vertex $v_0$ shows that the set of winning budget
    profiles need not be even convex.
    %For instance, the budget profiles $\bud_1=(0.32, 0.28, 0.4)$ and $\bud_1'=(0.32, 0.4, 0.28)$ are winning for player 1 in vertex $v_0$ but $(\bud_1+\bud_1')/2 = (0.32, 0.34, 0.34)$ is losing. LEONARD: I removed this sentence because most readers will see the non-convexity on the figure and skip the explanation
    
    Finally, consider the game in the right sub-figure of Figure~\ref{fig:illustrative
    example}, where the game outcome is not monotonic even in the
    bids of the players in the Richman-equal mechanism.
    Consider the budget profile $(3/5, 1/5, 1/5)$, which is losing
    for player~$1$ in vertex $v_0$ but winning in vertex $v_1$: a winning strategy for opponents in vertex $v_0$ is to bid $1/5$ to redistribute the budget so that one of the opponents has $1/5 + 1/10= 3/10$, which is sufficient to avoid reaching vertex $v_4$ starting from $v_1$.
    In the two-player variant, it would be against the interest for a player
    to bid any nonzero amount at $v_0$, since the game would anyway move to
    $v_1$.    
    
    All these characteristics indicate that multiplayer zero-sum bidding games
    require dedicated and more involved analysis techniques.
    \qed
\end{example}

Let us now describe the non-zero-sum setting.
Existing works on two-player bidding games consider only the zero-sum setting,
but the non-zero-setting becomes relevant when there are many players.
In the non-zero-sum variant of the problem, each player has an individual
specification that may or may not interfere with the others' specifications.
The first important question is whether Nash equilibria exist in these games for
a given bidding and tie-breaking mechanism.
Secondly, we study the following computational problem: given a subset
$\players$ of players and given a vertex, compute the set of all budget
configurations such that there exists a Nash equilibrium in which $\players$ are
the exact set of winners.

\subsection*{Contributions}
Our results are summarized in Table~\ref{tab:results_summary} and described below.

First, we provide a complete picture of determinacy%
\footnote{A family of zero-sum bidding games is determined if for every game from that family, for every initial configuration (vertex and budget), exactly one of the two teams wins.}
in multiplayer zero-sum bidding games, which is very different from the two-player counterpart.
In two-player bidding games, if ties are broken according to a fixed order of
priority over player indices, called least-index tie-breaking, then the games are shown to be determined.
Surprisingly, this is not the case for multiplayer zero-sum games with Poorman and Richman-equal mechanisms.
Nonetheless, we show that every game with a winner-linear mechanism (which includes Poorman and Richman-equal) with every tie-breaking mechanism is determined for ``almost all'' initial budget configurations, where ``almost all'' is interpreted in a topological sense. 

Second, for zero-sum games with any linear bidding mechanism, we present a symbolic dynamic programming algorithm to compute the \textit{region} of winning budget profiles.
Recall that in two-player games, winning profiles are characterized by a \textit{scalar} threshold budget, and therefore the existing techniques do not extend to our setting.
Our algorithm represents regions of budget profiles as formulas in linear real arithmetic (LRA), and applies a custom predecessor operator to map the $k$-step winning region to the $(k+1)$-step winning region.
% This procedure is compatible with any tie-breaking mechanism expressible as an LRA formula. \pavol{I would just drop the last sentence.}

Third, we initiate the study of non-zero-sum games, which have never been considered in the context of bidding games with continuous bids.
Given an initial vertex and an initial budget distribution, a strategy profile
of the players is said to form a Nash equilibrium if no single player can
unilaterally deviate to a different strategy to improve their outcome.
We show that for winner-linear mechanisms, ``almost all'' initial
budget configurations admit a Nash equilibrium.
Moreover, with least-index endorsement (LIE) tie-breaking, Nash equilibrium exists for \textit{all} budget distributions.
Furthermore, for a given subset of players $\players$, we provide an iterative
procedure to compute the set of all budget distributions such that there exists
a Nash equilibrium where the set of winners is exactly $\players$.

% \pavol{Drop?}To summarize, our contributions are:
% \begin{itemize}[leftmargin=*,topsep=3pt,itemsep=2pt]
%     \item We establish determinacy for almost all budget configurations in multiplayer zero-sum bidding games with winner-linear mechanisms.
%     \item We develop symbolic dynamic programming algorithms using linear real arithmetic to compute winning budget regions for zero-sum games.
%     \item We prove existence of Nash equilibria for almost all budgets in non-zero-sum games with winner-linear mechanisms, and provide algorithms to compute equilibrium regions.
% \end{itemize}

\begin{table}
    \centering
    \scriptsize
    \begin{tabular}{|c|l|c|c|c|}
        \cline{2-5}                                                   % top of Linear
        \multicolumn{1}{c|}{} & & \multicolumn{3}{c|}{} \nestgap
        \cline{3-4}                                              % top of Self-linear
        \multicolumn{1}{c|}{} & & \multicolumn{2}{c|}{} & \multicolumn{1}{c|}{} \nestgap
        \cline{3-3}                                              % top of Winner-linear
        \multicolumn{1}{c|}{\rule[-2.8ex]{0pt}{7ex}}% some breathing room inside the header boxes
        & \textbf{Property}
        & \begin{tabular}{@{}c@{}}\textbf{Winner-linear}\\(e.g., Poorman, Richman-eq.)\end{tabular}
        & \begin{tabular}{@{}c@{}}\textbf{Self-linear}\\(e.g., All-pay)\end{tabular}
        & \multicolumn{1}{c|}{\textbf{Linear}} \\
        \cline{2-5}
        \cline{1-5}
        \multirow{8}{*}{\rotatebox[origin=c]{90}{\textit{Zero-sum}}} & Almost-determinacy & \checkmark & \texttimes & \texttimes \\
        & (any tie-breaking) & (Thm.~\ref{thm:almost-determinacy}) &
        ({\cite{avni2020all}, Prop.~\ref{prop:bidprop-not-almost-determined}}) & (Prop.~\ref{prop:bidprop-not-almost-determined}) \\
        \cline{2-5}
        & Determinacy with & \checkmark & \texttimes & \texttimes \\
        & LIE tie-breaking & (Thm.~\ref{thm:lie-determinacy}) &
        (Prop.~\ref{prop:bidprop-not-almost-determined} implies) & (Prop.~\ref{prop:bidprop-not-almost-determined} implies)\\
        \cline{2-5}
        & Determinacy with & \texttimes & \texttimes & \texttimes \\
        & least-index tie-breaking & (Prop.~\ref{prop:least-index-non-determinacy}) & (Prop.~\ref{prop:bidprop-not-almost-determined} implies) & (Prop.~\ref{prop:bidprop-not-almost-determined} implies) \\
        \cline{2-5}
        & Computational complexity & $\length^{2^{O(K)}}$ &
        $\length^{2^{O(K)}}$ & $\length^{2^{O(nK)}}$ \\
        & (any tie-breaking in LRA) & (Cor.~\ref{cor:two-bid-winning}) & (Cor.~\ref{cor:two-bid-winning}) & (Thm.~\ref{thm:winning-general}) \\
        \hline
        \hline
        \multirow{6}{*}{\rotatebox[origin=c]{90}{\textit{Non-zero-sum}}} & NE exists (almost all & \checkmark & \texttimes & \texttimes \\
        & budgets, any tie-breaking) & (Thm.~\ref{thm:almost-NE}) & (Prop.~\ref{prop:allpay-not-almost-NE}) & (Prop.~\ref{prop:allpay-not-almost-NE}) \\
        \cline{2-5}
        & NE exists (all budgets, & \checkmark & \texttimes & \texttimes \\
        & LIE tie-breaking) & (Thm.~\ref{thm:lie-NE}) & (Prop.~\ref{prop:allpay-not-almost-NE} implies) & (Prop.~\ref{prop:allpay-not-almost-NE} implies)\\
        \cline{2-5}
        & Computing NE regions & $\length^{2^{O(nK)}}$ & $\length^{2^{O(nK)}}$ &  $\length^{2^{O(nK)}}$\\
        & (any tie-breaking in LRA) & (Thm.~\ref{thm:nash-computation}) & (Thm.~\ref{thm:nash-computation}) & (Thm.~\ref{thm:nash-computation})\\
        \hline
    \end{tabular}
    \caption{Summary of our main results. The ``\checkmark'' and ``\texttimes'' marks indicate positive and negative  (counterexample exists) results, respectively. LIE stands for least-index endorsement tie-breaking. Complexity bounds are per coalition, with horizon $K$, $n$ players, and the size of binary encoding of the game arena (graph and mechanism) $\length$. }
    \label{tab:results_summary}
\end{table}

\subsection*{Related Work}

Bidding games have a long history, dating back to the seminal work of Lazarus et al.~\cite{LLPSU99}.
This work studied the two-player variant, and introduced widely used
bidding mechanisms including Richman and Poorman, which are among the mechanisms
we extend to the multiplayer setting.
The two-player All-pay mechanism that we also consider was introduced later
by Avni et al.~\cite{avni2020all}.
Two-player bidding games have been extensively studied and extended to richer
specifications (temporal, quantitative)~\cite{avni2018infinite,avni2019infinite,avni2020infinite},
arenas (Markov decision processes~\cite{avni2024bidding}, generalized arenas~\cite{DBLP:conf/concur/AsadiHGKM26}), and
bidding mechanisms (discrete bidding~\cite{develin2008discrete,avni2025computing}, charging~\cite{DBLP:conf/concur/AvniGHM24}).
All these works are limited to the two-player setting.

On the other hand, multiplayer nonzero-sum games and their applications to reactive synthesis have raised a growing attention over the past decade: the reader may refer to~\cite{DBLP:conf/lata/BrenguierCHPRRS16,DBLP:conf/dlt/Bruyere17,DBLP:journals/siglog/Bruyere21,DBLP:conf/tacas/FismanKL10,DBLP:conf/mfcs/BriceRB23} and their references.

Nonzero-sum bidding games were studied only in a two-player setting~\cite{DBLP:journals/geb/MeirKT18}, until a recent work in the
context of discrete bidding~\cite{AvniMurra26}, where bids
and budgets are restricted to integer values.
%The discrete and continuous settings differ fundamentally.
In discrete bidding, the configuration space (vertex-budget combinations)
is finite, which places them close to finite-state concurrent games~\cite{de2000concurrent}. 
This is no longer true for  our continuous setting, where the number of bidding outcomes for any budget configuration
is uncountably infinite.
Moreover, additional care must be taken for tie-breaking:
while the least index tie-breaking
ensures determinacy in discrete bidding, this is not the case in continuous bidding.

Multiplayer bidding games directly extend auction-based
scheduling~\cite{avni2024auction}, a decentralized framework for
multi-objective decision-making in which local policies, one per objective,
bid at each step for the right to choose the next action. Since bidding
games have so far been limited to two players, the framework has supported
only two policies; our results lift this restriction.
\section{Multiplayer Bidding Games: Definitions and Notation} \label{sec:prelims}

We write $[n] = \{1, \ldots, n\}$ and $[m;n] = \{m,  \ldots, n\}$ for $m, n \in \mathbb{N}$ where $m \leq n$.
We write $\natur = \{0, 1, \ldots\}$.
We have $0 \in \reals_+, \mathbb{Q}_+$.
For any subset $X$ of $\reals^n$, we denote its topological closure and interior, respectively, by $\closure{X}$ and $\interior{X}$. For a number of players $n$, and a set of players $\players \subseteq [n]$, we write $-\players$ for $[n] \setminus \players$.

\subsection{Syntax}

%\paragraph{Game graphs.}
An $n$-player bidding game graph, or \textit{game graph} when $n$ is clear or irrelevant, is a tuple of the form $\G = ( (\V_i)_{i \in [n]},\Vbid, \E)$ where the set of vertices $\V$ is the disjoint union of $\Vbid$ and all $\V_i$'s, and the edges are $\E \subseteq \V \times \V$. For each $i \in [n]$, we say that the vertices in $\V_i$ \textit{belong to} player $i$ and are \textit{control vertices}, and vertices in $\Vbid$ are \textit{bidding vertices}.
We will use $\E$ interchangeably as a relation and as a function, where $\E(v)\coloneqq \{v'\in \V\mid (v,v')\in \E\}$ for every $v\in \V$.
We assume that every vertex in the graph $(\V, \E)$ has an outgoing edge.
A (finite) \emph{path} in $\G$ started at a given vertex $v^0$ is a \textit{finite} sequence of vertices $\rho = v^0v^1\cdots v^k$ such that $v^{\ell+1} \in E(v^\ell)$ for all $\ell \in [0; k-1]$.
We write $\pathset_v^{\G, k}$ to denote the set of all paths of length $k$ starting at $v$; moreover, $\pathset_v^{\G}\coloneqq \cup_{k\in \natur} \pathset_v^{\G, k}$.

%\pavol{Drop?} Intuitively, given an $n$-player game graph $\G$, a bidding game is played as follows. 
%The players are allocated some budgets.
%A token is placed on an initial vertex and, at each time step, one of the players moves it to one of the successors of the current vertex.
%Who moves the token depends on the current vertex $v$: if $v\in \V_i$ for some $i\in [n]$, then player~$i$ chooses the successor, and if $v\in \Vbid$, then the players bid from their budgets to win the privilege of choosing the successor.
%We formalize this below.

% \paragraph{Budgets.} 
A \emph{budget profile} is a tuple $\budprof = (\bud_i)_{i \in [n]} \in \reals_+^{n}$.
We say $\bud_i$ is player $i$'s \emph{budget}.
%We denote $|\budprof| = \sum_{i \in [n]}\bud_i$.
%We say a budget is \textit{normalized} if $|\budprof| = 1$.
%A normalization of budget profile $\budprof$ is a normalized budget profile $\budprof'$ such that $\budprof' = \budprof / |\budprof|$.
Given a set $\players \subseteq [n]$ of players, we write $\budprof \leq_\players \budprof'$ if $\bud_i \leq \bud_i'$ for all $i \in \players$.
A budget profile $\budprof'$ is \emph{favourable to $\budprof$ for $\players$} if $\budprof \leq_\players \budprof'$ and $\budprof \geq_{-\players} \budprof'$; equivalently, the change from $\budprof$ to $\budprof'$ is \emph{favourable to $\players$}.
It is \emph{strictly favourable} if $\bud_i < \bud_i'$ for every $i \in \players$ and $\bud_j > \bud_j'$ for every $j \in -\players$.
A set $R \subseteq \reals_+^n$ of budget profiles is \emph{upward closed with respect to $\players$} if, whenever $\budprof \in R$ and $\budprof' \in \reals_+^n$ is favourable to $\budprof$ for $\players$, we have $\budprof' \in R$.
When the coalition is clear from context, we simply say \emph{upward closed}.
%\paragraph{Configurations.} 
For a given game graph $\G$ with vertices $\V$, a \emph{configuration} of $\G$ is a pair $(v, \budprof)$ from $\V \times \reals_+^{n}$.
We denote by $\confset$ the set of all configurations of $\G$.
%Given a configuration $(v, \budprof)$, we write $\prover((v, \budprof)) = v$ and $\probud((v, \budprof)) = \budprof$.

We distinguish between bids and offers.
%A bid is a real number. An offer is a pair of a vertex and a bid, where the former indicates where the player wants to go if they win the bidding. 
Formally, a \emph{bid profile $\bidprof$ compatible with budget profile} $\budprof$ is a tuple $(\bid_i)_{i \in [n]} \in \reals_+^{n}$ such that $\bid_i \leq \bud_i$ for all $i \in [n]$.
We say $\bid_i$ is player $i$'s \emph{bid}.
We denote $|\bidprof| = \sum_{i \in [n]}\bid_i$.
%Let $\budprof$ be a budget profile and $\bid_i$ player $i$'s bid. We denote $\budprof - \bid_i = (\bud_1, \ldots, \bud_{i} - \bid_i, \ldots, \bud_n)$.
An \emph{offer profile compatible with a configuration} $(v, \budprof) \in \confset$ is a pair $\offprof = ((u_i)_{i \in [n]},\bidprof)$ where $u_i \in E(v)$ for all $i \in [n]$ and $\bidprof$ is a bid profile compatible with the budget profile $\budprof$.
By $\offset$, we denote the set of all offer profiles.
We say $\off = (u_i, \bid_i)$ is player $i$'s \emph{offer}.
%Given an offer $\off = (u, \bid)$, we write $\prover(\off) = u$ and $\probid(\off) = \bid$.

% \paragraph{} 
% Given a budget profile and a compatible bid profile,  who wins the bidding is determined using \emph{bidding mechanisms}.
% When the current vertex is not a bidding vertex, the mechanism ignores the bids and the next vertex depends solely on the offer of the player who controls the vertex.

On control vertices, the edge taken is chosen by the player controlling the vertex.
On bidding vertices, it is chosen by the player who wins the bidding, and that one is determined using \emph{bidding mechanisms}.
% Given a budget profile and a compatible bid profile,  who wins the bidding is determined using \emph{bidding mechanisms}.
% When the current vertex is not a bidding vertex, the mechanism ignores the bids and the next vertex depends solely on the offer of the player who controls the vertex.

\begin{definition}[Bidding mechanisms]
An \emph{bidding mechanism} of an $n$-player game $\G$ is a tuple $\bidmech := \langle \winf, \pay \rangle$ where $\winf: \offset \rightarrow [n]$ is the \emph{winner-determination mechanism} and $\pay: \reals_+^n \times \reals_+^n \times [n] \rightarrow \reals_+^n$ is the \emph{payment mechanism} that takes as inputs a budget profile, a compatible bid profile, and the winner of the bidding (determined by $\winf$) and outputs the new budget profile.

We interchangeably use the semantic version of the definition where $\bidmech$ is a (partial) function $\bidmech: \confset \times \offset \rightarrow \confset$ transforming configurations: given a configuration $(v, \budprof)$ and an offer profile $\offprof = ((u_i)_{i \in [n]}, \bidprof)$ compatible with $(v, \budprof)$,
\begin{align*}
\bidmech((v, \budprof), \offprof) \coloneqq 
    \begin{cases}
        (u_{\winf(\offprof)}, \pay(\budprof, \bidprof, \winf(\offprof)))    &   \text{if } v\in \Vbid,\\
        (u_i, \budprof)    &   \text{if } v \in \V_i.
    \end{cases}
\end{align*}
% and if $v \in \V_i$ for some $i \in [n]$ then 
% \begin{align*}
% \bidmech((v, \budprof), \offprof)) = (u_i, \budprof).
% \end{align*}

An $n$-player \emph{bidding game arena} is a pair $(\G,\bidmech)$ where $\G$ is an $n$-player bidding game graph and $\bidmech$ is a bidding mechanism.
\end{definition}

In this work, we consider winner-determination mechanisms where the winner is among the highest bidders, i.e., $\winf(\offprof) \in \{i ~|~ \bid_i = \max_{j \in [n]} \bid_j\}$. When there are multiple highest bidders, a \emph{tie-breaking mechanism} is needed. Our results are almost in all cases independent of the choice of the tie-breaking mechanism, a major advantage compared to multiplayer discrete bidding games~\cite{AvniMurra26}. In \Cref{sec:determinacy}, we discuss determinacy %of various common tie-breaking mechanisms.
and its dependency on tie-breaking  mechanisms.

% \paragraph{Specifications.} 
Arenas formalize the legal moves of the game, and the winning conditions are given using specifications.
For a given game graph $\G$, a \emph{specification} $\spec$ is a subset of finite paths in $\G$, i.e., $\spec\subseteq\pathset_v^{\G}$ for some $v \in \V$.
We consider bounded $\reachavoid$ specifications, i.e., paths that visits a given set $T$ of \textit{target vertices} within a bounded amount of time, and avoid a given set $U$ of \textit{unsafe vertices}:% until $T$ is visited.Formally,
\begin{align*}
\reachavoid^{T, U, k}_{v^0}\coloneqq \{v^0\ldots v^k\in \pathset^{\G, k}_{v^0}\mid \exists t \in [0;k], v^t\in T \text{ and } \forall s \in [0;t], v^s \not\in U\}.
\end{align*}
For a specification $\spec \subseteq \pathset^{\G, k}_{v}$, we write $\neg\spec \coloneqq \pathset^{\G, k}_{v} \setminus \spec$.

Given an $n$-player bidding game graph $\G$, a \emph{specification profile} (or simply specifications) is a tuple $\specprof = (\spec_i)_{i \in [n]}$ where $\spec_i$ is a specification for player $i$. Notice that the time horizon may differ among the players.

We are now ready to formally introduce multiplayer bidding games.
We distinguish between zero-sum and non-zero-sum games: in zero-sum games, the players are divided into two teams with opposing specifications; in non-zero-sum games, each individual player may have a different specification.
Therefore,
\begin{align*}
    \text{\textit{non-zero-sum} games} \supset 
    \text{\textit{zero-sum} games} \supset 
    \text{\textit{two-player} zero-sum games (existing).}
\end{align*}

\begin{definition}[Multiplayer zero-sum bidding games]
    An $n$-player zero-sum bidding game is a tuple $(\G,\bidmech,\players,\spec)$ where 
    $(\G,\bidmech)$ is an $n$-player bidding game arena, 
    $\players\subseteq [n]$ is a coalition of players, and
    $\spec$ is a specification.    
\end{definition}

\begin{definition}[Multiplayer non-zero-sum bidding games]
    For a given $n\in \natur$, an $n$-player non-zero-sum bidding game is a tuple $(\G,\bidmech,\specprof)$ where 
    $(\G,\bidmech)$ is an $n$-player bidding game arena and
    $\specprof$ is a specification profile.    
\end{definition}

%\pavol{Drop?} Unless specified otherwise, ``games'' and ``bidding games'' will always refer to multiplayer bidding games of one of the two types (zero-sum or non-zero-sum).

% \begin{definition}[Multiplayer Bidding Game]
% \footnote{We build upon the recently introduced model of \textit{generalized} bidding games~\cite{DBLP:conf/concur/AsadiHGKM26}, which extends the classical model, with solely bidding vertices, by including vertices controlled by players.} For $n \in \natur$, an $n$-player \emph{bidding game} is a tuple $(\G, \bidmech)$ where $\G$ is an arena of an $n$-player game and $\bidmech$ is a bidding mechanism.
% \end{definition}
% \KM{Naming suggestion: ``$n$-player game arena'' instead of ``arena of an $n$-player game.''}

\subsection{Semantics}

%\pavol{Drop?} The semantics of multiplayer bidding games are interpreted over the set of initial configurations from which a given player can generate a path satisfying their specification. We formalize this below.

In a bidding game arena $(\G, \bidmech)$, a \emph{play} is a sequence $\play = (v^0, \budprof^0)\offprof^0(v^1, \budprof^1)\offprof^1\cdots$ of configurations and offer profiles  which satisfy the following for all $k \in \natur$:
\begin{enumerate}
    \item The offer profile $\offprof^k$ is compatible with $(v^k, \budprof^k)$.
    \item $(v^{k+1}, \budprof^{k+1}) = \bidmech((v^k, \budprof^k), \offprof^k)$.  Recall that when $v^k$ is not a bidding vertex, then $\budprof^{k+1} = \budprof^k$ and $v^{k+1}$ is the vertex proposed by the player who owns $v^k$.
\end{enumerate}
The path induced by $\play$ is $\rho = v^0v^1\cdots$.
A given play \textit{satisfies} a given specification $\spec$ if the path induced by it is in the infinite closure of $\spec$, i.e., in $\spec\cdot \V^\omega$.

A \emph{history} $h$ is a finite prefix of a play ending with a configuration.
%We denote $\last(h) = (v^k, \budprof^k)$ the last configuration of $h$.
% \paragraph{Strategies.} 
A \emph{strategy} for a given player $i$ is a function $\sigma_i \colon (\confset \times \offset)^* \times \confset \rightarrow (\V \times \reals_+)$
mapping a history $h$ to an offer compatible with the last configuration of $h$. A strategy profile for a set $\players \subseteq [n]$ of players is a tuple $\stratprof_\players = (\strat_i)_{i \in \players}$ where $\strat_i$ is a strategy for player $i$. We denote by $\stratprof_{-\players}$ a strategy profile for the set $-\players$ of players, and by $\stratprof$ a strategy profile for the whole set $[n]$ of players. A strategy profile $\stratprof$ induces a unique infinite play from an initial configuration $(v^0, \budprof^0)$.
%where for each $k$, the offer profile $\offprof^k$ is determined by the strategy profile $\stratprof$ taking into account the whole history of the play ending in the $k$-th configuration. We denote this induced play by $\inducedplay{\stratprof}_{(v^0, \budprof^0)}$ or simply $\inducedplay{\stratprof}$ if the initial configuration is clear from the context.

% \paragraph{Winning configurations.} 
Given an $n$-player non-zero-sum bidding game $(\G, \bidmech,\specprof)$, we say a play $\play$ is \emph{winning for} player $i$ if $\pi$ satisfies $\spec_i$. We extend this to say that a strategy profile $\stratprof$ is winning for a player $i$ from $(v^0, \budprof^0)$ if the induced play is winning for $i$.
%Given a strategy profile $\stratprof$, the set of \emph{winners} of $\stratprof$ \textit{from} a given initial configuration $(v, \budprof)$ is the set of players that are winning in the play induced by $\stratprof$ from the initial configuration $(v, \budprof)$. The set of \textit{losers} is the complementary set.

For the special case of zero-sum games of the form $(\G,\bidmech,\players,\spec)$, we adapt the notion of winning as follows: a given configuration $(v, \budprof)$ is \emph{winning for the players in $\players$} if there exists a strategy profile $\stratprof_\players$ such that for all strategy profiles of the opponents $\stratprof_{-\players}$, the resulting play
%$\inducedplay{\stratprof_\players, \stratprof_{-\players}}_{(v, \budprof)}$
satisfies $\spec$.

For zero-sum games, the main object of interest will be winning regions.
%which is the set of initial budget profiles for a given initial vertex from which the players in $\players$ can win the game.

\begin{definition}[Winning regions]
Given an $n$-player zero-sum bidding game $(\G, \bidmech,\players,\spec)$ and a vertex $v$, the \emph{winning region}, denoted as $\win_{\G, \bidmech}(\players, \spec, v)$, is the set of budget profiles $\budprof$ such that $(v, \budprof)$ is winning for the players in $\players$. When the arena $(\G, \bidmech)$ is clear from context, we simply write $\win(\players, \spec, v)$.
\end{definition}

Intuitively, a family of zero-sum games, parametrized by bidding mechanisms, will be called determined if every budget profile in every vertex in every game (from that family) is either winning for $\players$ or for $-\players$.
We distinguish between determinacy and almost determinacy since some tie-breaking mechanisms will be shown to be not determined in a marginal set of configurations.

\begin{definition}[Determinacy]
We say that an $n$-player bidding mechanism $\bidmech$ is \emph{determined} if for all all vertices $v \in \V$ and all $n$-player zero-sum bidding games $(\G, \bidmech, \players, \spec)$, we have
$\win(\players, \spec, v) \cup \win(- \players, \neg\spec, v) = \reals_+^n.$

We say that $\bidmech$ is \emph{almost determined} if 
for all $(\G, \bidmech, \players, \spec)$ and all $v \in \V$, we have
$\longclosure{\win(\players, \spec, v)} \cup  \longclosure{\win( - \players, \neg \spec,  v)} = \reals_+^n.$
\end{definition}

For non-zero-sum games, we will study the existence and computation of the set of budget profiles that form Nash equilibria from a given vertex. 

\begin{definition}[Nash Equilibrium]
Given an $n$-player non-zero-sum bidding game $(\G, \bidmech,\specprof)$ and the initial configuration $(v,\budprof)$, a strategy profile $\stratprof$ is a \emph{Nash equilibrium (NE)} from $(v, \budprof)$ if for every \emph{losing} player $i$ (of $\stratprof$ from $(v,\budprof)$), every strategy profile $(\stratprof_{-i}, \strat_i')$ is losing for $i$ from $(v, \budprof)$.
\end{definition}

\subsection{Bidding Mechanisms} \label{sec:properties}

In a two-player setting, one usually considers Poorman, Richman and All-pay as the bidding mechanisms. While Poorman and All-pay have a natural generalization to multiplayer setting, we propose two different Richman variants.
%As we show below, only one of them is determined and for only one of them we are able to compute the set of winning configurations using our methods.

Moreover, we prove our results regarding determinacy, computing the winning region and Nash equilibria not only for particular bidding mechanism, but for classes of mechanisms based on the shape of their payment functions.

\begin{definition}
\label{def:mechanisms}
Let $n\geq 2$. We define the following payment mechanisms:
\begin{enumerate}[(i)]
\item \textbf{Poorman}: $
\pay_{\mathit{Poor}}(\budprof, \bidprof, i) := (\bud_1, \ldots, \bud_i - \bid_i, \ldots, \bud_n).
$ The winner pays their bid amount to an imaginary ``bank'' and every other player's budget remains unchanged.

\item \textbf{Richman-equal}: $
\pay_{\mathit{Rich-eq}}(\budprof, \bidprof, i) := (\bud_1 + \frac{1}{n-1} \bid_i, \ldots, \bud_i - \bid_i, \ldots, \bud_n  + \frac{1}{n-1} \bid_i).$ Winner pays their bid and it is distributed equally to everyone else.
%\item \pavol{should we remove it?}\satya{I think we should, as we do not have any result for this.}\textbf{Richman-budget-proportional}: The winner pays their bid and it is redistributed proportionally to everyone's budget.
%\begin{align*}
%\pay_{\text{Rich-bud-prop}}(\budprof, \bidprof, i) := (\bud_1 + \frac{\bud_1}{|\budprof| - \bud_i} \bid_i, \ldots, \bud_i - \bid_i, \ldots, \bud_n  + \frac{\bud_n}{|\budprof| - \bud_i} \bid_i).
%\end{align*}
\item \textbf{Richman-proportional}: $
\pay_{\mathit{Rich-prop}}(\budprof, \bidprof, i) := (\bud_1 + \frac{\bid_1}{|\bidprof| - \bid_i} \bid_i, \ldots, \bud_i - \bid_i, \ldots, \bud_n  + \frac{\bid_n}{|\bidprof| - \bid_i} \bid_i)$. The winner pays their bid and it is distributed to the losers in proportion to their own bids.
\item \textbf{All-pay}: $
\pay_{\mathit{All-pay}}(\budprof, \bidprof, i) := (\bud_1 - \bid_1, \ldots, \bud_i - \bid_i, \ldots, \bud_n - \bid_n).$ Everyone pays their bid.
%\item \pavol{should we remove it?}\satya{we can, unless we want to include results for it.}\textbf{Second-price}: The winner pays the amount of the second highest bid.
%\begin{align*}
%\pay_{\mathit{Second-price}}(\budprof, \bidprof, i) := (\bud_1, \ldots, \bud_i - \max_{j \neq i}\bid_j, \ldots, \bud_n).
%\end{align*}
\end{enumerate}
\end{definition}

We define a class of bidding mechanisms whose payment mechanism is a linear function of the budgets and the bid values. In  \Cref{sec:winning}, we show that we can compute the winning set for all such linear mechanisms. 
\begin{definition}[Linear Mechanisms]
\label{def:linear-mech}
We say $\bidmech$ is \emph{linear} if for all $i \in [n]$, there is a rational linear function $\pay_i: \reals_+^{n} \times \reals_+^{n} \to \reals_+^{n}$ such that 
$\pay(\budprof, \bidprof, i) = \pay_i(\budprof, \bidprof)$. That is, for all $i \in [n]$, there exist matrices $\mathbf{M}_i, \mathbf{N}_i \in \mathbb{Q}^{n\times n}$ such that
\begin{align*}
\pay(\budprof, \bidprof, i) = \mathbf{M}_i \budprof + \mathbf{N}_i \bidprof
\end{align*}
\end{definition}

Next, we restrict linear mechanisms to those where the budget change depends only on bid of the winner and negatively depends on one's own bid. In \Cref{sec:winning-almost-determined}, we prove that computing the set of winning configurations is more efficient in this case. By $\mathbf{e}_i$, we denote the $i$th unit vector.
\begin{definition}[Self-linear] \label{def:self-linear}
We say a linear mechanism $\bidmech$ is \emph{self-linear} if for all $i \in [n]$, $\mathbf{M}_i$ is the identity matrix, $\mathbf{N}_i = \mathbf{d}_i\mathbf{e}_i^{\top} - \mathbf{C}_i$ where $\mathbf{d}_i \in \mathbb{Q}^{n}_{+}$ and $\mathbf{C}_i \in \mathbb{Q}^{n \times n}_{+}$ is a diagonal matrix.  That is, for all $i \in [n]$, there exist $d_{1, i}, \ldots, d_{n, i}, c_{1, i}, \ldots, c_{n, i} \in \mathbb{Q}_{+}$ such that
\begin{align*}
\pay(\budprof, \bidprof, i) = (\bud_1 + d_{1,i}\bid_i - c_{1, i}\bid_1, \ldots, \bud_n + d_{n,i}\bid_i - c_{n, i}\bid_n).
\end{align*}
\end{definition}

%\begin{remark}
%The constant term in the linear function can be used to model bidding games with charging as studied in TODO. In order to have different charges for different vertices, one needs to generalize the current definition of bidding mechanism to be able to depend on the whole configuration and not only the budget profile. We expect all the results in this paper to follow. Notice that if the constant term is nonzero, the mechanism does not satisfy the scale-invariant property.
%\end{remark}

%\begin{remark}
%Even though Second-price is not linear, it is piece-wise linear for which the results of Theorem TODO apply with potential increase in complexity. \ehsan{I suggest we move this remark after the results e.g. in winning regions section.}
%\end{remark}

Finally, we restrict self-linear mechanisms to those where the budget change only depends on the winner's bid. 
In \Cref{sec:determinacy}, we show that all such mechanisms are almost determined.
\begin{definition}[Winner-linear]
\label{def:winner-bid-linear}
We say a self-linear mechanism $\bidmech$ is \emph{winner-linear} if there exist $\mathbf{c, d} \in \mathbb{Q}^n_{+}$ such that for all $i \in [n]$, $\mathbf{M}_i$ is the identity matrix, and $\mathbf{N}_i = (\mathbf{d} - c_i\mathbf{e}_i)\mathbf{e}_i^{\top}$.
That is, there exist $c_1, \ldots, c_n, d_1, \ldots, d_n \in \mathbb{Q}_{+}$ such that for all $i \in [n]$,
\begin{align*}
\pay(\budprof, \bidprof, i) = (\bud_{1} + d_{1}\bid_i, \; \ldots,\; \bud_i + (d_i - c_i) \bid_i, \ldots, \; \bud_{n} + d_{n}\bid_i).
\end{align*}
\end{definition}

It is easy to see that Poorman and Richman-equal are winner-linear; All-pay is self-linear but not winner-linear; Richman-proportional is not linear.

\begin{remark}
\Cref{def:linear-mech} and \Cref{def:self-linear} can be extended to affine functions by adding a constant term which can model mechanisms like charging \cite{DBLP:conf/concur/AvniGHM24}. All the results in this paper easily follow. For \Cref{def:winner-bid-linear}, one needs to restrict the constant term to be equal for all players.
\end{remark}

\section{Zero-sum Games}
We start with the zero-sum setting, where the players are divided into two teams: $\players$, which plays for a specification $\spec$, and $\notplayers$, which plays for $\neg\spec$. We use the terms coalition and opposition, respectively.
We first discuss when such games are determined, and then how to compute the winning regions.
All proofs of this section are in \Cref{app:almost-determinacy,app:winning}.

\subsection{Determinacy}
\label{sec:determinacy}
In the two-player case, determinacy is usually characterized through a \emph{threshold}: for every vertex $v$ there is a threshold ratio $\mathrm{Th}(v)$ such that player~$1$ wins from $v$ whenever the budget ratio is above $\mathrm{Th}(v)$, and player~$2$ wins whenever it is below.
Determinacy above and below the threshold is a standard result, and it leaves out one case only; what happens \emph{at} the threshold depends on the tie-breaking mechanism~\cite{avni2021bidding}.
It is settled as soon as the ties are broken by a \emph{fixed global priority}, say in favour of player~$1$: the game is then determined everywhere, even at the threshold budget.
A formal statement with a proof is given in Appendix~\ref{app:two-player-determinacy}.

A fixed global priority generalises to $n$ players as \emph{least-index} tie-breaking, where the round is won by the highest bidder of least index.

\begin{definition}[Least-index]
Least-index is the winner-determination mechanism $\winf: \offset \rightarrow [n]$ with $\winf((u_i)_{i \in [n]}, \bidprof) = \min \set{i \in [n] \mid \bid_i = \max_{j \in [n]} \bid_j}$. That is, the winner is the player with the least index among the highest bidders.
\end{definition}

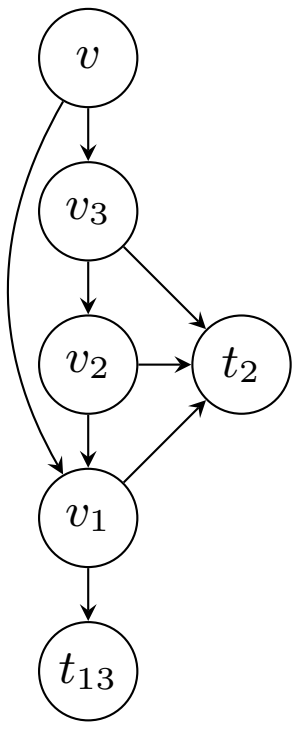
\begin{figure}[htbp]
\begin{minipage}[c]{0.17\textwidth}
\centering
\begin{tikzpicture}[->, >=stealth, node distance=0.35cm and 0.35cm, every node/.style={circle, draw, minimum size=6.5mm, inner sep=1pt}]
    \node (v) {$v$};
    \node[below=of v] (v3) {$v_3$};
    \node[below=of v3] (v2) {$v_2$};
    \node[below=of v2] (v1) {$v_1$};
    \node[below=of v1] (t13) {$t_{13}$};
    \node[right=of v2] (t2) {$t_2$};
    \draw (v) -- (v3);
    \draw (v) to[bend right=30] (v1);
    \draw (v3) -- (v2);
    \draw (v2) -- (v1);
    \draw (v1) -- (t13);
    % \draw (t13) edge[loop right] (t13);
    % \draw (t2) edge[loop right] (t2);
    \draw (v3) -- (t2);
    \draw (v2) -- (t2);
    \draw (v1) -- (t2);
\end{tikzpicture}
\end{minipage}\hfill
\begin{minipage}[c]{0.81\textwidth}
\setlength\abovecaptionskip{0pt}
\caption{A $3$-player Richman-equal game that is not determined under least-index tie-breaking. Player~$2$ targets $t_2$, players~$1$ and~$3$ target $t_{13}$; all vertices are bidding vertices.
From $(v, (1, 4, 7))$, neither player~$2$ nor the coalition $\set{1, 3}$ can force a win.
If player~$2$ bids $\bid_2 < 2$, player~$3$ outbids them with some $\bid_3 < 2$ and moves to $v_1$, where $7 - \bid_3 > 4 + \bid_3 / 2$ lets player~$3$ win again; if $\bid_2 \ge 2$, the coalition lets player~$2$ win, leaving them with at most~$2$, and blocks every later round.
Conversely, if both coalition bids are below~$2$, player~$2$ outbids them with less than~$2$ and moves to $v_3$, where player~$1$ stays poorer than player~$2$ and player~$3$ cannot afford three blocking bids.
Otherwise player~$3$, the only one who can afford it, has bid $\bid_3 \ge 2$; player~$2$ bids~$0$, and the resulting budgets $(1 + \bid_3 / 2, 4 + \bid_3 / 2, 7 - \bid_3)$ let player~$2$ win the next round and move to $t_2$, using their priority over player~$3$ in case of a tie.}
\label{fig:least-index-nondeterminacy}
\end{minipage}
\end{figure}

The conclusion, however, does not generalise with it: already for a $3$-player game, least-index tie-breaking breaks determinacy, as shown in \Cref{fig:least-index-nondeterminacy} for the Richman-equal mechanism, where player~$2$ plays against the coalition $\set{1, 3}$.

\begin{restatable}{proposition}{propLeastIndexNonDeterminacy}\label{prop:least-index-non-determinacy}
    Poorman and Richman-equal with least-index tie-breaking are not determined for $\reachavoid$ specifications.
\end{restatable}

\begin{remark}
For discrete bidding, where budgets and bids are natural numbers, Avni and Murra~\cite{AvniMurra26} show that multiplayer Richman-equal games are determined under a vertex-dependent version of least-index tie-breaking.
\Cref{prop:least-index-non-determinacy} shows that, for continuous bidding, least-index tie-breaking, vertex-dependent or not, no longer guarantees determinacy.
\end{remark}

Determinacy is therefore not to be expected of every tie-breaking mechanism, and there are two ways out.
The first one asks for a more involved tie-breaking mechanism: we show in \Cref{subsec:lie} that a new tie-breaking mechanism, least-index endorsement, restores determinacy for every winner-linear mechanism.
The second one follows the two-player picture, where determinacy is proved off a threshold budget: we ask for it off a boundary instead, that is, we ask for \emph{almost-determinacy}, so that determinacy can fail only on a set with empty interior.
We show in \Cref{subsec:almost-determinacy} that every winner-linear mechanism is almost determined in this sense, whatever the tie-breaking mechanism.

% All the proofs of this section are in Appendix~\ref{app:almost-determinacy}.

\subsubsection{Determinacy under Least-index Endorsement}
\label{subsec:lie}

We first introduce the \emph{least-index endorsement} tie-breaking mechanism.
The winner of a round is always a highest bidder, and which one depends on the successors the players bid for.
Every player, whatever their bid, is seen as \emph{endorsing} the successor they have bid for, and endorsements of players of smaller index take precedence.
Among the successors endorsed by at least one highest bidder, the one endorsed by the least-index player is \emph{elected}: the token moves there, and the round is won by the least-index highest bidder that has endorsed it.

\begin{definition}[Least-index Endorsement]
Formally, let $\offprof = ((u_i)_{i \in [n]}, \bidprof)$ be an offer profile compatible with a configuration $(v, \budprof)$, and let
\begin{align*}
\bid^\ast = \max_{i \in [n]} \bid_i, \qquad H = \set{i \in [n] \mid \bid_i = \bid^\ast}, \qquad S = \set{u_i \mid i \in H}
\end{align*}
be the highest bid, the set of the highest bidders, and the set of the successors they have bid for.
With $j^\ast = \min \set{j \in [n] \mid u_j \in S}$, the winner of the bidding is
$\winf_{\text{LIE}}(\offprof) = \min \set{i \in H \mid u_i = u_{j^\ast}}.$
\end{definition}
Note that $j^\ast \le \winf_{\text{LIE}}(\offprof)$, with equality as soon as $j^\ast$ is a highest bidder.

\begin{example}
Consider $n = 5$, a bidding vertex with successors $w_1, w_2, w_3$, and the offer profile $\offprof = ((w_3, w_1, w_2, w_1, w_2), (0.1, 0, 0.2, 0.2, 0.2))$, in which players~$1$ to~$5$ bid $0.1$, $0$, $0.2$, $0.2$ and $0.2$ for $w_3$, $w_1$, $w_2$, $w_1$ and $w_2$, respectively.
Then, the highest bid is $\bid^\ast = 0.2,$ the set of the highest bidders is $H = \{3, 4, 5\},$ the set of the considered successors is $S = \{w_1, w_2\},$ the player with the least index who bids for the considered successors is $j^\ast = 2,$ the chosen successor is $u_{j^\ast} = w_1,$ and the winner of the bidding is $\winf_{\text{LIE}}(\offprof) = 4.$
\end{example}

With least-index endorsement, we recover determinacy for every winner-linear mechanism, and in particular for Poorman and Richman-equal.
As in the two-player case, this rests on a global priority: in a tie between a team $\players$ and its opponents $\notplayers$, the team to which player~$1$ belongs decides where the token moves, as player~$1$ can endorse the successor bid for by a highest bidder of their own team, and that successor is then elected.

\begin{restatable}{theorem}{thmLieDeterminacy}\label{thm:lie-determinacy}
    Any winner-linear mechanism with least-index endorsement is determined for any $\reachavoid$ specifications.
\end{restatable}

The proof is by induction on the horizon: we show that, for every $\reachavoid$ specification $\spec$, every budget profile $\budprof$ lies in $\win(\players, \spec, v)$ or in $\win(\notplayers, \neg\spec, v)$, and that the region of the coalition of player~$1$ is closed, since this coalition wins the ties.
At a bidding vertex, we compare the two coalitions by the largest bid with which a coalition can win the round and still be winning afterwards: the coalition whose bid is larger bids more than the bid of the other coalition, so it either wins the round, or it is outbid by an opponent who has then bid too much to move to a vertex good for their own coalition.
If the two bids are equal, this closedness lets the coalition of player~$1$ bid exactly that bid, and the global priority above decides the tie in its favour.

\subsubsection{Almost Determinacy}
\label{subsec:almost-determinacy}

\Cref{thm:lie-determinacy} relies on a particular tie-breaking mechanism.
We now make no assumption on the tie-breaking mechanism, and show that all winner-linear mechanisms are almost determined. 
% which, by \Cref{prop:least-index-non-determinacy}, cannot be strengthened to determinacy.
The proof follows the same idea as the one of \Cref{thm:lie-determinacy}, except that we only show that, for every $\eps > 0$, some profile at distance $\eps$ from $\budprof$ lies in one of the two regions, which allows the coalition whose bid is larger to exceed that bid slightly and thus avoid ties.

\begin{restatable}{theorem}{thmAlmostDeterminacy}\label{thm:almost-determinacy}
    Any winner-linear mechanism is almost determined for any \\$\reachavoid$ specifications.
\end{restatable}

In contrast, All-pay and Richman-proportional are not even almost determined, whatever the tie-breaking mechanism.
% ; in particular, \Cref{thm:lie-determinacy} does not extend to them.
This follows from~\cite[Theorem~5.1]{avni2020all} for All-pay, and we prove it with a similar example for Richman-proportional.
\begin{restatable}{proposition}{propBidPropNotAlmostDetermined}\label{prop:bidprop-not-almost-determined}
    All-pay and Richman-proportional mechanisms are not almost determined for $\reachavoid$ specifications.
\end{restatable}

\subsection{Computing Winning Regions}\label{sec:winning}

We proceed to the algorithmic computation of winning regions in zero-sum games.
Fix an $n$-player bidding game arena $(\G,\bidmech)$, a coalition $\players \subseteq [n]$, disjoint target and unsafe sets $T,U \subseteq \V$ (w.l.o.g., by replacing $T$ with $T \setminus U$), and a horizon $K$. We compute the configurations from which $\players$ can force a visit to $T$ within $K$ transitions while avoiding $U$ up to that visit. From an initial vertex $v$, the coalition's objective is $\reachavoid^{T,U,K}_v$, and the opposition's objective is $\neg\reachavoid^{T,U,K}_v$. Ties are resolved adversarially: whenever several players submit a maximal bid, any of them may be selected as the winner.

% We first give a symbolic backward-induction procedure for arbitrary linear payment mechanisms. The procedure represents sets of budget profiles by formulas in linear real arithmetic and computes predecessors using quantifier elimination (Theorem~\ref{thm:winning-general}). We then give a more efficient algorithm for self-linear mechanisms (including Poorman, Richman-equal, and All-pay) (Corollary~\ref{cor:two-bid-winning}). For these mechanisms, changing the tie-breaking mechanism preserves the interiors of the winning regions (Theorem~\ref{thm:winning-boundary}).

% The proofs of this section are given in Appendix~\ref{app:winning}.

\subsubsection{General Linear Mechanisms}\label{sec:winning-general}

Assume that $\bidmech$ is linear. For each $v \in \V$ and $0 \leq k \leq K$, let $\mathcal{R}^k_v \subseteq \allbudprof$ be the set of budget profiles from which $\players$ can force a visit to $T$ within $k$ transitions while avoiding $U$ up to that visit, under adversarial tie-breaking. Thus, $\mathcal{R}^k_v \subseteq \win^k_{\players,v} \coloneqq \win(\players, \reachavoid^{T,U,k}_v, v)$ for any fixed tie-breaking mechanism.

We represent each budget region by a formula of linear real arithmetic (LRA), whose free variables are the players' budgets. For such a formula $\psi$, let $\llbracket\psi\rrbracket=\{\budprof\in\reals_+^n\mid\psi(\budprof)\}$ denote its satisfying assignments in $\reals_+^n$. We construct formulas $\rho^k_v$ so that $\mathcal{R}^k_v=\llbracket\rho^k_v\rrbracket$. The construction uses a predecessor operator \cite{AlfaroHM01} that maps a family of successor-region formulas to a formula describing the budgets from which the coalition can force entry into those regions in one transition.

\smallskip
\noindent\textit{Predecessor Operator $\Pre$.} Let $(\psi_u)_{u \in \V}$ be a family of LRA formulas specifying a budget region for each vertex. At a bidding vertex $v \in \Vbid$, the coalition chooses a compatible bid and a successor for each of its players. These choices must succeed against every compatible opposing bid profile and every possible resolution of a tie. If a coalition player wins, the chosen successor must satisfy its region formula after payment. If an opposing player wins, this condition must hold for every successor.
We first define the following formulas for each $Q \subseteq [n]$ and player $i \in [n]$, over the budget variables $\budprof$ and the bid variables $\bidprof$: 
\[
\cp_Q(\budprof,\bidprof_Q)
=\bigwedge_{i\in Q}(0\leq\bid_i\wedge\bid_i\leq\bud_i),
\qquad
H_i(\bidprof)=\bigwedge_{h\in[n]}\bid_h\leq\bid_i.
\]
The formula $\cp_Q(\budprof,\bidprof_Q)$ holds exactly when the bids of the players in $Q$ are compatible with their budgets. The formula $H_i(\bidprof)$ holds exactly when $i$ is among the highest bidders.
For a bidding vertex $v \in \Vbid$ and a player $i \in \players$, define
\[
F_{v,i}(\budprof,\bidprof_\players)
\coloneqq\bigvee_{u\in\E(v)}\forall\bidprof_{\notplayers}\;
\Bigl(\cp_{\notplayers}(\budprof,\bidprof_{\notplayers})\rightarrow
\bigl(H_i(\bidprof)\rightarrow \psi_u(\pay_i(\budprof,\bidprof))\bigr)\Bigr)
\]
The formula $F_{v,i}$ requires that there is a successor $u$ such that, against every compatible opposing bid profile, selecting $i$ as the winner and moving to $u$ yields a budget profile satisfying $\psi_u$. For the case where the opposition wins, define
\[
G_v(\budprof,\bidprof_\players)
\coloneqq\forall\bidprof_{\notplayers}\;
\Bigl(\cp_{\notplayers}(\budprof,\bidprof_{\notplayers})\rightarrow
\bigwedge_{j\in\notplayers}\bigl(H_j(\bidprof)\rightarrow
\bigwedge_{u\in\E(v)}\psi_u(\pay_j(\budprof,\bidprof))
\bigr)\Bigr)
\]
The formula $G_v$ requires that every possible opposing winner and every successor they choose yield a budget profile satisfying the corresponding successor formula.

For each bidding vertex $v \in \Vbid$, define the predecessor operator by
\[
\Pre_v[(\psi_u)_{u \in \V}](\budprof)\coloneqq
\exists\bidprof_\players\;
\Bigl(\cp_\players(\budprof,\bidprof_\players)\wedge
\bigwedge_{i\in\players}
F_{v,i}(\budprof,\bidprof_\players)
\wedge G_v(\budprof,\bidprof_\players)\Bigr).
\]
The disjunction over successors in $F_{v,i}$ lies outside the universal quantification over opposing bids because an offer commits to a successor before those bids are known. The formula $\Pre_v$ quantifies over $\bidprof_\players$ and $\bidprof_{\notplayers}$, leaving only $\bud_1,\dots,\bud_n$ free. The following lemma establishes its correctness:
\begin{restatable}{lemma}{lemWinningPre}\label{lem:pre}
    Let $(\G, \bidmech)$ be an $n$-player bidding game arena where $\bidmech$ is a linear mechanism and let $(\psi_u)_{u \in \V}$ be LRA formulas specifying a budget region for each vertex $u$, with only budget variables free. The following holds:
    \begin{compactitem}
        \item For each $v \in \Vbid$, $\Pre_v[(\psi_u)_{u \in \V}]$ is a quantified formula in LRA.
        \item For each $v \in \Vbid$, $\llbracket\Pre_v[(\psi_u)_{u \in \V}]\rrbracket$ is the set of budget profiles $\budprof$ from which the coalition $\players$ can guarantee to reach the region specified by $(\psi_u)_{u \in \V}$ in one step, assuming an adversarial tie-breaking mechanism.
    \end{compactitem}
\end{restatable}

We now define the formulas $\rho^k_v$ representing $\mathcal{R}^k_v$ for each $v \in \V$ and $k \leq K$:
\begin{compactitem}
    \item (\textbf{Base case}) For each $v \in \V$, $\rho^0_v = \top$ if $v \in T$ and $\rho^0_v = \bot$, otherwise.
    \item (\textbf{Inductive case}) For each $0 \leq k < K$, define
    \begin{equation}\label{eq:winning-recurrence}
    \rho^{k+1}_v\coloneqq\begin{cases}
        \top & \text{if } v \in T,\\
        \bot & \text{if } v \in U,\\
        \bigvee_{u\in\E(v)} \rho^k_u & \text{if } v \in \V_i \setminus (T \cup U) \text{ for some } i \in \players,\\
        \bigwedge_{u \in \E(v)} \rho^k_u & \text{if } v \in \V_j \setminus (T \cup U) \text{ for some } j \in \notplayers,\\
        \QE\big(\Pre_v[(\rho^k_u)_{u \in \V}]\big) & \text{if } v \in \Vbid \setminus (T \cup U).
    \end{cases}
    \end{equation}
    where $\QE(\psi)$ is a quantifier elimination procedure for LRA that returns a quantifier-free formula $\psi'$ such that $\llbracket\psi'\rrbracket=\llbracket\psi\rrbracket$ (see e.g. \cite{LoosWeispfenning1993,FerranteR75,bradleymannabook}).
\end{compactitem}

The following theorem establishes the correctness of the construction:

\begin{restatable}{theorem}{thmWinningGeneral}\label{thm:winning-general}
    Let $(\G, \bidmech)$ be an $n$-player bidding game arena where $\bidmech$ is a linear mechanism. For each $v \in \V$ and $0 \leq k \leq K$, the following holds:
    \begin{compactitem}
        \item $\rho^k_v$ is a quantifier-free formula in LRA.
        \item $\llbracket\rho^k_v\rrbracket=\mathcal{R}^k_v$ is the set of budget profiles $\budprof$ from which the coalition $\players$ can guarantee to reach $T$ in at most $k$ steps while avoiding $U$ up to that visit (regardless of the tie-breaking mechanism).
        \item $\rho^K_v$ can be computed in time $\length^{2^{O(nK)}}$ where $\length \geq 2$ is the binary encoding length of $(\G,\bidmech)$, and sets $T$ and $U$.
    \end{compactitem}
\end{restatable}

\begin{remark}
For a fixed tie-breaking mechanism that selects the winner as a (piecewise) linear function of the offers, the predecessor formula can be adapted to yield the exact winning region $\win^k_{\players,v}$ for that mechanism (Appendix~\ref{app:winning-fixed-ties}).
\end{remark}

\subsubsection{Self-linear Mechanisms}\label{sec:winning-almost-determined}

The algorithm of the previous subsection is doubly exponential in the number of players and the horizon, mainly because it eliminates $n$ bid variables in each round. For self-linear mechanisms, including Poorman, Richman-equal, and All-pay, we show that each predecessor computation needs only two real bid variables, the highest coalition bid and the highest opposing bid, while the bidders' identities are handled by finite disjunctions and conjunctions (Theorem~\ref{thm:two-bid-predecessor}). This yields an algorithm that is polynomial in the input size for every fixed horizon (Corollary~\ref{cor:two-bid-winning}). Moreover, the computed regions have the same interiors as the winning regions under any fixed tie-breaking mechanism, so tie-breaking affects the winning regions only on their boundaries (Theorem~\ref{thm:winning-boundary}).

\smallskip
\noindent\textit{Upward Closure.} In a self-linear mechanism (\Cref{def:self-linear}), for a fixed winner and winning bid, reducing a losing bid can only increase that bidder's remaining budget, leaving all other budgets unchanged. The following lemma shows that the winning regions are upward closed with respect to $\players$:

\begin{restatable}{lemma}{lemWinningUpwardClosed}\label{lem:adversarial-winning-upward-closed}
    For self-linear mechanisms, each region $\mathcal{R}^k_v$ is upward closed.
\end{restatable}

% \smallskip
\noindent\textit{Predecessor Operator with Two Bids.} Intuitively, the coalition needs only one member to submit its highest bid, and it suffices to check responses in which only one opponent bids. For a coalition bidder $i\in\players$, an opposing bidder $j\in\notplayers$, and bids $\bid_i,\bid_j$, define
\[
    p_i(\budprof,\bid_i)\coloneqq\pay(\budprof,\bid_i\mathbf{e}_i, i),
    \qquad
    q_{i,j}(\budprof,\bid_i,\bid_j)\coloneqq\pay(\budprof,\bid_i\mathbf{e}_i+\bid_j\mathbf{e}_j, j),
\]
that is, the budget updates when only $i$ bids and wins, and when only $i$ and $j$ bid and $j$ wins, respectively.
For successor-region formulas $(\psi_u)_{u\in\V}$ and each $i\in\players$, we define the two-bid versions of $F, G$ and $\Pre$ as follows:
\begin{align*}
    F^{\mathrm{two}}_{v,i}(\budprof,\bid_i)
    &\coloneqq 0\leq \bid_i\leq\bud_i\ \wedge\!
        \bigvee_{u\in\E(v)}\psi_u\bigl(p_i(\budprof,\bid_i)\bigr),\\
    G^{\mathrm{two}}_{v,i}(\budprof,\bid_i)
    &\coloneqq\bigwedge_{j\in\notplayers}\forall \bid_j\;
        \big((\bid_i\leq \bid_j\wedge \bid_j\leq\bud_j)\rightarrow
        \bigwedge_{w\in\E(v)}\psi_w\bigl(q_{i,j}(\budprof,\bid_i,\bid_j)\bigr)\big) \\
    \Pre^{\mathrm{two}}_v[(\psi_u)_{u\in\V}](\budprof)
        &\coloneqq\bigvee_{i\in\players}\exists \bid_i\;
        \left(F^{\mathrm{two}}_{v,i}(\budprof,\bid_i)\wedge
        G^{\mathrm{two}}_{v,i}(\budprof,\bid_i)\right).
\end{align*}
$F^{\mathrm{two}}_{v,i}$ and $G^{\mathrm{two}}_{v,i}$ are formulas corresponding to $F_{v,i}$ and $G_{v,i}$ defined in Section~\ref{sec:winning-general} with the additional assumption that only one coalition bidder and one opposing bidder submit bids. The next theorem shows that $\Pre^{\mathrm{two}}_v$ is equivalent to $\Pre_v$ for self-linear mechanisms on upward closed sets:

\begin{restatable}{theorem}{thmWinningTwoBidPredecessor}\label{thm:two-bid-predecessor}
    Let $\bidmech$ be self-linear, let $v\in\Vbid$, and let $(\psi_u)_{u\in\V}$ be LRA formulas with only budget variables free such that every $\llbracket\psi_u\rrbracket$ is upward closed. Then $\Pre^{\mathrm{two}}_v[(\psi_u)_{u\in\V}]$ belongs to LRA and is equivalent to $\Pre_v[(\psi_u)_{u\in\V}]$.
\end{restatable}

\smallskip
\noindent\textit{Winning Region Computation.} Theorem~\ref{thm:two-bid-predecessor} and Lemma~\ref{lem:adversarial-winning-upward-closed} together show that the winning regions of self-linear mechanisms can be computed by the two-bid predecessor operator $\Pre^{\mathrm{two}}_v$ instead of the $n$-bid operator $\Pre_v$. The following corollary states the correctness and complexity of the resulting algorithm.

\begin{restatable}{corollary}{corWinningTwoBid}\label{cor:two-bid-winning}
    Let $(\G, \bidmech)$ be an $n$-player bidding game arena where $\bidmech$ is self-linear. Let $\tau^k_v$ be the quantifier-free LRA formulas obtained from the recurrence~\eqref{eq:winning-recurrence} by replacing $\Pre_v$ with $\Pre^{\mathrm{two}}_v$. For each $v \in \V$ and $0 \leq k \leq K$, the following holds:
    \begin{itemize}
        \item $\llbracket\tau^k_v\rrbracket=\llbracket\rho^k_v\rrbracket$.
        \item $\tau^K_v$ can be computed in time $\length^{2^{O(K)}}$ where $\length \geq 2$ is the binary encoding length of $(\G,\bidmech)$, and sets $T$ and $U$. 
    \end{itemize}
\end{restatable}

The improvement removes the number of players from the exponent governing formula growth. The bound still depends doubly exponentially on the numerical value of the horizon.

\smallskip
\noindent\textit{Interiors of the Winning Regions.}
So far, ties were resolved adversarially. We now show that the tie-breaking mechanism affects the winning regions only on their boundaries, so the computed regions are tight approximations of the winning regions under any fixed tie-breaking mechanism.

\begin{restatable}{theorem}{thmWinningBoundary}\label{thm:winning-boundary}
    Let $\bidmech$ be self-linear, and let $\mathcal{R}^k_v$ be the region computed by Corollary~\ref{cor:two-bid-winning}. For every fixed tie-breaking mechanism,
    $
        \interior{\mathcal{R}^k_v}=\interior{\win^k_{\players,v}}.
    $
    In particular, for every fixed horizon $K$, one can compute in polynomial time a quantifier-free LRA formula $\tau^K_v$ such that $\interior{\llbracket\tau^K_v\rrbracket} = \interior{\win^K_{\players,v}}$ for every tie-breaking mechanism.
\end{restatable}

\section{Non-Zero-Sum Games}\label{sec:nash}
We now consider the non-zero-sum setting, where each player plays for their own specification.
A natural solution concept is then the Nash equilibrium (NE): a strategy profile in which no losing player can win by changing their own strategy.
We first discuss the configurations from which there exists an NE,
and then how to compute those that admit one with a given set of winners.
All proofs of this section are in \Cref{app:nash-existence,app:nash-computation-section}.

\subsection{Existence of Nash equilibria}
\label{sec:nash-existence}
Fix an $n$-player non-zero-sum bidding game $(\G,\bidmech,\specprof)$ with $\reachavoid$ specifications. 
For each vertex $v$, we write $\mathcal{N}_v$ to denote the set of budget profiles $\budprof$ such that there exists an NE from $(v, \budprof)$.
For every winner-linear mechanism, an NE exists from every budget profile under least-index endorsement.

\begin{restatable}{theorem}{thmLieNE}\label{thm:lie-NE}
    For any winner-linear $\bidmech$ with least-index endorsement, we have $\mathcal{N}_v = \reals_+^{n}$ for every $v$.
\end{restatable}

The proof is by induction on the horizon.
At a bidding vertex, we compare the players by the largest bid with which a player can win the round and afterwards satisfy their specification on their own: the player whose bid is largest is made to win the round, so that they are a winner with no reason to deviate, while anyone who outbids them has bid above their own threshold, and is then defeated by the others together, by \Cref{thm:lie-determinacy}.
% Ties among the players with the largest bid are resolved by least-index endorsement.

Without any assumption on the tie-breaking mechanism, the budget profiles from which an NE exists still cover $\reals_+^{n}$ up to closure.
The proof follows the same idea, except that we only find an NE from a budget profile arbitrarily close to the given one, which allows the player whose bid is largest to exceed that bid slightly and thus avoid ties, and that we use \Cref{thm:almost-determinacy} instead of \Cref{thm:lie-determinacy}.

\begin{restatable}{theorem}{thmAlmostNE}\label{thm:almost-NE}
    For any winner-linear $\bidmech$, we have $\longclosure{\mathcal{N}_v} = \reals_+^{n}$ for every $v$.
\end{restatable}

However, for All-pay, there can be open sets of budget profiles without an NE, whatever the tie-breaking mechanism, already in the two-player example for \Cref{prop:bidprop-not-almost-determined}.
% ; in particular, \Cref{thm:lie-NE} does not extend to All-pay.
% that shows that All-pay is not almost-determined.

\begin{restatable}{proposition}{propAllPayNotAlmostNE}\label{prop:allpay-not-almost-NE}
    There is an All-pay game with $\longclosure{\mathcal{N}_v} \neq \reals_+^{n}$ for some $v$.
\end{restatable}

\subsection{Computing Nash equilibria}
\label{sec:nash-computing}

We consider an $n$-player bidding game arena $(\G, \bidmech)$, a finite horizon $K$, and for each player $i$, a target set $T_i$ and an unsafe set $U_i$.
By adding to the game vertices a counter $k \in [0;K]$ and a memory of which set $U_i$ and $T_i$ have been seen, for $i$ ranging over $[n]$, one can build an exponentially larger game where the unsafe sets are empty, and where all target vertices are absorbing.
Therefore, in what follows, we assume a fixed horizon $K$, and each player $i$'s specification is $\reachavoid^{T_i, \emptyset, K}$ with aborbing target set $T_i$.

We fix a set $\players$ of players, and for each horizon $k\in [0;K]$, we denote by $\mathcal{N}^k$ the set of configurations from which there exists an NE whose winners are exactly the players in $\players$, where each player $i$ has specification $\reachavoid^{T_i, \emptyset, k}$.
Further, for each $i \in [n]$, we denote by $\win^k_{-i}$ the set of configurations $(u, \budprof)$ such that $\budprof \in \win(-\set{i}, \neg\reachavoid^{T_i, \emptyset, k}_u, u)$, i.e., from which the coalition $-\set{i}$ can make player~$i$ lose. 
Then one can characterize the set $\mathcal{N}^k$ inductively as follows.

\begin{restatable}
% [App.~\ref{app:Nk}]
{theorem}{thmNk}\label{thm:Nk}
    For $k \geq 1$, we have $(v, \budprof) \in \mathcal{N}^k$ if and only if there exists an offer profile $\offprof$ compatible with $(v, \budprof)$ such that $\bidmech((v, \budprof), \offprof) \in \mathcal{N}^{k-1}$, and that for each player $j \not\in \players$, for every offer $\off'_j$ of player~$j$ compatible with $(v, \budprof)$, we have $\bidmech((v, \budprof), (\offprof_{-j}, \off'_j)) \in \win^{k-1}_{-j}$.
\end{restatable}

\smallskip
\noindent\textit{The tie-breaking mechanism matters.} 
Contrary to what we did in \Cref{sec:winning}, we present here an algorithm that depends on the tie-breaking mechanism.
The reason is that there is no equivalent of \Cref{thm:winning-boundary} for NEs: the set of configurations from which an NE with the desired winner set exists heavily depends on the tie-breaking mechanism.

\begin{example}\label{ex:tie-breaking}
    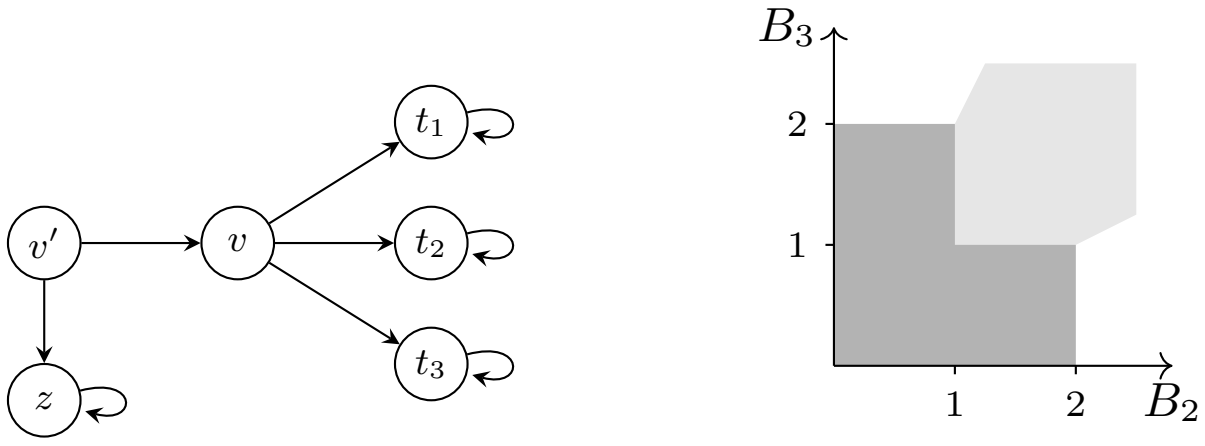
\begin{figure}[t]
        \centering
        \begin{tikzpicture}[->, >=stealth, scale=0.8, every node/.style={scale=0.8,circle, draw, minimum size=6mm, inner sep=1pt}]
            \node (vp) at (0,0) {$v'$};
            \node (v) at (1.6,0) {$v$};
            \node (z) at (0,-1.3) {$z$};
            \node (t1) at (3.2,1) {$t_1$};
            \node (t2) at (3.2,0) {$t_2$};
            \node (t3) at (3.2,-1) {$t_3$};
            \draw (vp) -- (v);
            \draw (vp) -- (z);
            \foreach \w in {t1, t2, t3} {\draw (v) -- (\w); \draw (\w) edge[loop right] (\w);}
            \draw (z) edge[loop right] (z);
        \end{tikzpicture}
        \hspace{1.2cm}
        \begin{tikzpicture}[scale=0.8]
            \begin{scope}
                \clip (0,0) rectangle (2.5,2.5);
                \fill[gray!20] (0,0) -- (2.5,1.25) -- (2.5,2.5) -- (1.25,2.5) -- cycle;
            \end{scope}
            \fill[gray!60] (0,0) -- (2,0) -- (2,1) -- (1,1) -- (1,2) -- (0,2) -- cycle;
            % \draw[dashed] (0,0) -- (2.5,1.75);
            % \draw[dashed] (0,0) -- (1.75,2.5);
            \draw[->] (0,0) -- (2.8,0) node[below] {$\bud_2$};
            \draw[->] (0,0) -- (0,2.8) node[left] {$\bud_3$};
            \foreach \x in {1,2} {
                \draw (\x,0) -- (\x,-0.07) node[below] {\scriptsize $\x$};
                \draw (0,\x) -- (-0.07,\x) node[left] {\scriptsize $\x$};
            }
        \end{tikzpicture}
        \caption{Left: the arena of Example~\ref{ex:tie-breaking}. All vertices are bidding vertices. Right: the slices at $\bud_1 = 1$ of $\mathcal{N}^{2}_{\mathrm{LI}}(v')$ (dark gray) and of $\mathcal{N}^{2}_{\mathrm{LIE}}(v')$ (dark and light gray; the light region is unbounded).}
        \label{fig:tie-breaking}
    \end{figure}
    
    Consider the three-player bidding game with Poorman payments whose arena is depicted in \Cref{fig:tie-breaking} (left), with the target sets $T_i = \set{t_i}$ for $i \in \set{1, 2, 3}$.
    Consider the set of players $\players = \set{1}$, and the horizon $K = 2$.
    For each vertex $u$, we write $\mathcal{N}^{k}_{\mathrm{LI}}(u)$ and $\mathcal{N}^{k}_{\mathrm{LIE}}(u)$ for the sets of budget profiles $\budprof$ such that $(u, \budprof) \in \mathcal{N}^k$, obtained with least-index and with least-index endorsement tie-breaking, respectively: $\mathcal{N}^{2}_{\mathrm{LI}}(v')$ and $\mathcal{N}^{2}_{\mathrm{LIE}}(v')$ are the sets of budget profiles from which there is an NE whose only winner is player~$1$.
    The slices at $\bud_1 = 1$ of those sets are depicted on \Cref{fig:tie-breaking} (right).
    As we can see, not only are these two sets different, but so are their interiors, and the latter is even unbounded while the former is bounded.
\end{example}

\paragraph{Computational results.}
With a reasoning analogous to \Cref{sec:winning}, we now show how to use \Cref{thm:Nk} to compute a representation of the desired set.

\begin{restatable}
% [App.~\ref{app:nash-computation}]
{theorem}{thmNashComputation}\label{thm:nash-computation}
    Let us assume that $\bidmech$ is linear, and that the winner-determination mechanism is LRA-definable.
    One can construct in time $\length^{2^{O(nK)}}$ an LRA formula defining the set $\mathcal{N}^K$.
\end{restatable}
%\pavol{Can this be improved for self-linear mechanisms?}

\section{Conclusion and Future Work}

We study bidding games on graphs where the number of players is arbitrary and is possibly more than two.
The analysis of these games introduces many new intricacies that were not present in the existing two-player model.
We provide a complete picture of determinacy of these games under various different bidding mechanisms, and develop algorithms to compute the set of winning budget profiles for zero-sum and non-zero-sum games.

Our work is among the first to study multi-player bidding games, and it opens
several directions for future research. 
\textit{First}, we consider only finite-horizon
reach-avoid specifications; the natural next step is to extend our results to
infinite-horizon objectives (such as safety and parity) and to quantitative
objectives (such as mean-payoff). 
\textit{Second}, our algorithms for computing winning
regions run in doubly exponential time, and practical improvements to these
bounds are desirable. One approach is to seek parametrized complexity bounds
by treating the number $n$ of players as a parameter. For instance, in the
zero-sum setting with the Richman-equal mechanism, winning regions can be
computed in polynomial time for $n = 2$~\cite{LLPSU99}, whereas our algorithm for general $n$
remains doubly exponential. 
\textit{Finally}, the restriction to two players has
prevented many applications from fully exploiting bidding games~\cite{avni2024auction}. With the
extension to multiple players, we plan to revisit these applications.

% In this work, we only consider specifications over finite paths since specifications over infinite paths (e.g., parity, discounted sum, mean-payoff) are much more involved.

\newpage

\section*{Acknowledgements}
This work  was partially funded by the project VAMOS that has received funding from the European Research Council (ERC), grant agreement No 101020093;
by the DOC program of the OeAW;
by the project RYC2024-
049116-I funded by MICIU/AEI/10.13039/501100011033 and the ESF+;
and by the Austrian Science Fund (FWF) 10.55776/COE12.

\section*{Data Availability Statement}
This work is purely theoretical. All results, including the determinacy and almost-determinacy theorems, the existence results for Nash equilibria, and the correctness and complexity bounds of the symbolic dynamic programming algorithms, are established by mathematical proof, and complete proofs are provided in the appendices. No datasets were generated, collected, or analysed, and the results do not depend on any data or software artifacts. Data sharing is therefore not applicable to this article.
\bibliographystyle{plain}
\bibliography{references}

\newpage
\appendix
\section{Appendix for \Cref{sec:properties}} \label{app:properties}

We prove the relations, stated in \Cref{sec:properties}, between the mechanisms of \Cref{def:mechanisms} and the classes of linear, self-linear, and winner-linear mechanisms.

\begin{proposition}
\label{prop:mechanism-classes}
\begin{enumerate}[(a)]
\item Poorman and Richman-equal are winner-linear, hence self-linear and linear.
\item All-pay is self-linear, but not winner-linear.
\item For $n \ge 3$, Richman-proportional is not linear, hence neither self-linear nor winner-linear.
\end{enumerate}
\end{proposition}

\begin{proof}
Every payment function of the form of \Cref{def:winner-bid-linear} is of the form of \Cref{def:self-linear}, with $\mathbf{d}_i = \mathbf{d}$ and $\mathbf{C}_i = c_i \mathbf{e}_i \mathbf{e}_i^{\top}$ for every $i \in [n]$.

(a)
For Poorman, we have $\pay(\budprof, \bidprof, i) = \budprof - \bid_i \mathbf{e}_i$, which is of the form of \Cref{def:winner-bid-linear} with $d_\ell = 0$ and $c_\ell = 1$ for every $\ell \in [n]$.
For Richman-equal, every player $\ell \neq i$ receives $\frac{1}{n-1}\bid_i$, and the winner~$i$ pays $\bid_i$.
This is of the form of \Cref{def:winner-bid-linear} with $d_\ell = \frac{1}{n-1}$ and $c_\ell = \frac{n}{n-1}$ for every $\ell \in [n]$, since $d_i - c_i = -1$.

(b)
For All-pay, we have $\pay(\budprof, \bidprof, i) = \budprof - \bidprof$, which is of the form of \Cref{def:self-linear} with $\mathbf{d}_i = \mathbf{0}$ and $\mathbf{C}_i$ the identity matrix, for every $i \in [n]$.
However, for a winner-linear mechanism, $\pay(\budprof, \bidprof, 1)$ only depends on $\budprof$ and on $\bid_1$.
For All-pay and $\budprof = (1, \ldots, 1)$, the bid profiles $\mathbf{0}$ and $\mathbf{e}_2$ are compatible with $\budprof$, and both give the bid~$0$ to player~$1$, but we have $\pay(\budprof, \mathbf{0}, 1) = \budprof \neq \budprof - \mathbf{e}_2 = \pay(\budprof, \mathbf{e}_2, 1)$.

(c)
Let $n \ge 3$, let $\budprof = (3, \ldots, 3)$, and, for $x \in \set{0, 1, 2}$, let $\bidprof^{(x)} = (3, x, 1, 0, \ldots, 0)$, which is compatible with $\budprof$.
If player~$1$ wins with $\bidprof^{(x)}$, then the bids of the losers sum up to $x + 1$, and player~$2$ receives $\frac{3x}{x+1}$.
Thus, the second entry of $\pay(\budprof, \bidprof^{(x)}, 1)$ is $3$, $\frac{9}{2}$, and $5$ for $x = 0$, $1$, and $2$, respectively.
For a linear mechanism, this entry would be an affine function of $x$, since $\bidprof^{(x)} = \bidprof^{(0)} + x \mathbf{e}_2$.
This is not the case, since $\frac{9}{2} - 3 \neq 5 - \frac{9}{2}$.
\end{proof}

For $n = 2$, Richman-proportional coincides with Richman-equal whenever the loser bids a positive amount, since the loser then receives the whole bid of the winner.

\section{Appendix for \Cref{sec:determinacy}}
\label{app:almost-determinacy}

Throughout this section, we fix an arbitrary $n$-player bidding game arena $(\G, \bidmech)$, and two arbitrary disjoint sets $T, U \subseteq \V$ (w.l.o.g., by replacing $T$ with $T \setminus U$).
For every coalition $\players \subseteq [n]$, every horizon $m \in \natur$ and every vertex $v$, we write $\win^{m}_{\players, v}$ for the set of budget profiles from which $\players$ can ensure $\reachavoid^{T, U, m}_{v}$ against every strategy of $\notplayers$, and $\win^{m}_{\notplayers, v}$ for the set of budget profiles from which $\notplayers$ can ensure its negation.
If $\bidmech$ is winner-linear, then we have $\pay(\budprof, \bidprof, i) = \budprof + f_i(\bid_i)$ for every $i \in [n]$, where $f_i(\bid) = (d_1\bid, \ldots, (d_i - c_i)\bid, \ldots, d_n\bid)$ for the coefficients $c_i$ and $d_\ell$ of \Cref{def:winner-bid-linear}.
That is, every player~$\ell$ receives $d_\ell\bid$, and the winner additionally pays $c_i\bid$.

\begin{lemma}
\label{lem:wbl-upward-closed}
If $\bidmech$ is winner-linear, then each winning region $\win(\players, \spec, v)$ is upward closed with respect to $\players$. In particular, $\win^{m}_{\players, v}$ and $\win^{m}_{\notplayers, v}$ are upward closed with respect to $\players$ and $\notplayers$, respectively.
\end{lemma}

\begin{proof}
Let $\bidmech$ be winner-linear, so that $\pay(\budprof, \bidprof, i) = \budprof + f_i(\bid_i)$.
We only use this form below, and not the linearity of the functions $f_i$.
We show, by induction on $m$, that, for every vertex $v$, if $\budprof \in \win^{m}_{\players, v}$ and $\budprof'$ is favourable to $\budprof$ for $\players$, then $\budprof' \in \win^{m}_{\players, v}$; the proof for $\win^{m}_{\notplayers, v}$ is the same, with the roles of $\players$ and $\notplayers$ exchanged.

If $m = 0$ or $v \in T \cup U$, then $\win^{m}_{\players, v}$ is $\reals_+^{n}$ or $\emptyset$, and the claim holds.
Otherwise, let $\stratprof_{\players}$ be a strategy profile that witnesses $\budprof \in \win^{m}_{\players, v}$, and let $\stratprofbis'_{\notplayers}$ be an arbitrary strategy profile of $\notplayers$.
Let $\offprof$ be the offer profile in which the players of $\players$ play their first offers of $\stratprof_{\players}$ from $(v, \budprof)$, and the players of $\notplayers$ play their first offers of $\stratprofbis'_{\notplayers}$ from $(v, \budprof')$.
The offer profile $\offprof$ is compatible with both configurations $(v, \budprof)$ and $(v, \budprof')$, since we have $\bud_i \le \bud'_i$ for every $i \in \players$ and $\bud'_j \le \bud_j$ for every $j \in \notplayers$.
Since $\winf$ only depends on the offer profile, we have $\bidmech((v, \budprof), \offprof) = (u, \budprof + \mathbf{x})$ and $\bidmech((v, \budprof'), \offprof) = (u, \budprof' + \mathbf{x})$ for the same successor $u$, where $\mathbf{x} = f_i(\bid_i)$ for the winner $i = \winf(\offprof)$ if $v \in \Vbid$, and $\mathbf{x} = \mathbf{0}$ otherwise.
Since $\stratprof_{\players}$ wins from $(v, \budprof)$ within $m$ steps against all strategy profiles of $\notplayers$, in particular against those that first play the offers of $\notplayers$ in $\offprof$, it wins from $(u, \budprof + \mathbf{x})$ within $m - 1$ steps after the first step, that is, $\budprof + \mathbf{x} \in \win^{m-1}_{\players, u}$.
Since $\budprof' + \mathbf{x}$ is favourable to $\budprof + \mathbf{x}$ for $\players$, the induction hypothesis gives $\budprof' + \mathbf{x} \in \win^{m-1}_{\players, u}$.
Thus, if the players of $\players$ play, from $(v, \budprof')$, their first offers of $\stratprof_{\players}$ from $(v, \budprof)$, then $\players$ wins within $m - 1$ steps from the configuration $(u, \budprof' + \mathbf{x})$ reached after the first step.
As $\stratprofbis'_{\notplayers}$ is arbitrary, we obtain $\budprof' \in \win^{m}_{\players, v}$.
\end{proof}

\subsection{Determinacy for Two-player Games}\label{app:two-player-determinacy}
The following result shows that, in two-player bidding games, determinacy also holds at the threshold budget when ties are broken by a fixed global priority, say in favour of player~$1$.

Throughout this subsection, we have $n = 2$, and $\bidmech$ is Poorman or Richman-equal (which is the same as Richman in the two-player setting).
We write $\win^{m}_{1, v}$ and $\win^{m}_{2, v}$ for the two regions defined at the beginning of this section, with $\players = \set{1}$.
When ties are broken by a fixed priority, as in the next proposition, whether a configuration is winning only depends on the vertex and on the ratio $r(\budprof) = \bud_1 / (\bud_1 + \bud_2)$, since multiplying all budgets and bids by the same positive number does not change the winner of a round.
In particular, we use the following known result~\cite{avni2021bidding}.
For every vertex $v$ and every horizon $m$, let $\mathrm{Th}^{m}(v)$ be the infimum of the ratios from which player~$1$ wins within $m$ steps.
Then, whatever the tie-breaking mechanism, player~$1$ wins from every ratio above $\mathrm{Th}^{m}(v)$, and player~$2$ wins from every ratio below it.
Thus, the threshold ratio itself is the only one that is left undecided, and the tie-breaking mechanism decides which of the two players wins there.

\begin{restatable}{proposition}{propTwoPlayerPriority}\label{prop:two-player-priority}
    Let $\bidmech$ be Poorman or Richman-equal with two players, and assume that every tie is won by player~$1$.
    Then player~$1$ wins from the threshold ratio as well, so that $\win^{m}_{1, v} \cup \win^{m}_{2, v} = \reals_+^{2}$ for every vertex $v$ and every horizon $m$.
\end{restatable}

\begin{proof}
We say that a configuration $(u, \budprof')$ with $u \in E(v)$ is \emph{good} if $u \in T$, or if $u \notin U$ and $\budprof' \in \win^{m-1}_{1, u}$.
Thus, if $v \notin T \cup U$, then, after the first round from $v$, player~$1$ can ensure a win within $m$ steps if and only if the configuration reached is good.
We prove, by induction on $m$, that $\win^{m}_{1, v}$ is closed.
Since it contains every ratio above $\mathrm{Th}^{m}(v)$, it then also contains the threshold ratio, which is what we want.

At horizon $0$, whether the only play from $v$ satisfies the specification does not depend on the budgets.
Therefore, $\win^{0}_{1, v}$ is either $\reals_+^{2}$ or $\emptyset$, and both sets are closed.
Let $m \ge 1$, and assume that every set $\win^{m-1}_{1, u}$ is closed.
If $v \in T$, then every play from $v$ satisfies the specification, and if $v \in U$, then every play from $v$ violates it.
In both cases, $\win^{m}_{1, v}$ is $\reals_+^{2}$ or $\emptyset$, so it is closed.
We assume from now on that $v \notin T \cup U$.
Then, for every $u \in E(v)$, the set of profiles $\budprof'$ such that $(u, \budprof')$ is good is $\reals_+^{2}$, $\emptyset$ or $\win^{m-1}_{1, u}$, hence it is closed as well.
If $v$ belongs to player~$1$, then the round does not change the budgets, and player~$1$ chooses the successor.
Therefore, $\win^{m}_{1, v}$ is the union of these sets over $u \in E(v)$.
Similarly, if $v$ belongs to player~$2$, then $\win^{m}_{1, v}$ is their intersection.
In both cases, $\win^{m}_{1, v}$ is closed, since $E(v)$ is finite.

Now, assume that $v$ is a bidding vertex, and let $\budprof^{(1)}, \budprof^{(2)}, \ldots$ be profiles of $\win^{m}_{1, v}$ that tend to $\budprof$.
For every $k$, let $\strat_1^{(k)}$ be a strategy of player~$1$ that wins within $m$ steps from $(v, \budprof^{(k)})$, and let $(u^{(k)}, \bid^{(k)})$ be the offer that it makes in the first round.
In particular, we have $\bid^{(k)} \le \bud^{(k)}_1$.
Since $E(v)$ is finite and the bids $\bid^{(k)}$ are bounded, we may assume, by passing to a subsequence, that $u^{(k)} = u$ does not depend on $k$, and that $\bid^{(k)}$ tends to some bid $\bid$.
Then we have $\bid \le \bud_1$.
From $(v, \budprof)$, let player~$1$ offer $(u, \bid)$ in the first round, and then play a winning strategy from the configuration reached.
We show that this configuration is good, which proves $\budprof \in \win^{m}_{1, v}$.

If player~$1$ wins the round, then the token moves to $u$, and the profile reached is $\budprof + f_1(\bid)$, whatever player~$2$ has bid, since the payment only depends on the winner and on their bid.
Now, for every $k$, if player~$2$ bids~$0$ against $\strat_1^{(k)}$, then they lose the round, since the ties go to player~$1$.
Therefore, the configuration $(u, \budprof^{(k)} + f_1(\bid^{(k)}))$ is good.
Since $\budprof^{(k)} + f_1(\bid^{(k)})$ tends to $\budprof + f_1(\bid)$, and since the set of profiles $\budprof'$ such that $(u, \budprof')$ is good is closed, the configuration $(u, \budprof + f_1(\bid))$ is good as well.

If player~$2$ wins the round instead, with an offer $(u', \bid')$, then we have $\bid' > \bid$, again since the ties go to player~$1$.
Let $\bid'^{(k)} = \min(\bid', \bud^{(k)}_2)$, which is a bid that player~$2$ can afford at $\budprof^{(k)}$.
Since $\bid' \le \bud_2$, the bids $\bid'^{(k)}$ tend to $\bid'$, so we have $\bid'^{(k)} > \bid^{(k)}$ for every large enough $k$.
Then, if player~$2$ offers $(u', \bid'^{(k)})$ against $\strat_1^{(k)}$, they win the round, and the configuration $(u', \budprof^{(k)} + f_2(\bid'^{(k)}))$ is good, since $\strat_1^{(k)}$ is winning.
When $k$ tends to infinity, the profiles $\budprof^{(k)} + f_2(\bid'^{(k)})$ tend to $\budprof + f_2(\bid')$, so the configuration $(u', \budprof + f_2(\bid'))$ is good as well.
\end{proof}

\subsection{Non-determinacy under Least-index Tie-breaking}
\label{app:least-index-non-determinacy}

\propLeastIndexNonDeterminacy*

\begin{proof}
We treat the two mechanisms in turn.
In both cases, ties are won by the player of least index, so player~$2$ wins a round if and only if their bid is strictly above the bid of player~$1$, and at least the bid of player~$3$.

\paragraph{Richman-equal.}
Consider the game of \Cref{fig:least-index-nondeterminacy}, with $T = \set{t_2}$, $U = \emptyset$, and the horizon $m = 4$.
Player~$2$ plays for $\reachavoid^{T, U, 4}_{v}$, and the coalition $\set{1, 3}$ plays for its negation, which here amounts to reaching $t_{13}$.
We write budget profiles as $(\bud_1, \bud_2, \bud_3)$, and we show that $(v, (1, 4, 7))$ is winning for neither side.
Recall that the winner of a round pays their bid, and that half of it goes to each of the other two players.
At $v_3$, $v_2$ and $v_1$, the coalition never moves the token to $t_2$.
Therefore, player~$2$ wins if and only if they win one of the rounds played there: there are three such rounds if the first round takes the token to $v_3$, and only one if it takes the token to $v_1$.

\smallskip
\emph{Player~$2$ does not win.}
Let $\bid_2$ be the bid of player~$2$ in the first round.
If $\bid_2 < 2$, then player~$1$ bids~$0$, and player~$3$ bids some $\bid_3 \in (\bid_2, 2)$ and moves the token to $v_1$.
The profile becomes $(1 + \frac{\bid_3}{2},\ 4 + \frac{\bid_3}{2},\ 7 - \bid_3)$, where player~$3$ is richer than player~$2$, since $(7 - \bid_3) - (4 + \frac{\bid_3}{2}) = 3 - \frac{3}{2}\bid_3 > 0$.
Therefore, player~$3$ can outbid player~$2$ at $v_1$, and move the token to $t_{13}$.
If $\bid_2 \ge 2$, then the coalition bids~$0$.
Player~$2$ wins the round, and the profile becomes $(1 + \frac{\bid_2}{2},\ 4 - \bid_2,\ 7 + \frac{\bid_2}{2})$, where player~$2$ has at most~$2$, and player~$3$ has at least~$8$.
If the token goes to $v_1$, then player~$3$ outbids player~$2$ there, and moves the token to $t_{13}$.
If it goes to $v_3$, then player~$1$ bids~$2$ at $v_3$, which they can afford, and which player~$2$ cannot beat.
Then player~$3$ bids $\frac{7}{2}$ at $v_2$ and~$5$ at $v_1$, and moves the token to $t_{13}$.
These bids are affordable, and player~$2$ beats none of them.
Indeed, the profiles are $(\frac{\bid_2}{2} - 1,\ 5 - \bid_2,\ 8 + \frac{\bid_2}{2})$ at $v_2$ and $(\frac{\bid_2}{2} + \frac{3}{4},\ \frac{27}{4} - \bid_2,\ \frac{9}{2} + \frac{\bid_2}{2})$ at $v_1$, so player~$2$ has at most~$3$ at $v_2$, and at most $\frac{19}{4}$ at $v_1$.

\smallskip
\emph{The coalition does not win.}
Let $(\bid_1, \bid_3)$ be the bids of the coalition in the first round, and let $\beta = \max(\bid_1, \bid_3)$.
If $\beta \ge 2$, then we have $\bid_3 \ge 2$, since player~$1$ only has~$1$.
In that case, player~$2$ bids~$0$.
Player~$3$ wins the round, and the profile becomes $(1 + \frac{\bid_3}{2},\ 4 + \frac{\bid_3}{2},\ 7 - \bid_3)$.
There, player~$2$ is strictly richer than player~$1$, and at least as rich as player~$3$, since $\frac{3}{2}\bid_3 \ge 3$.
Therefore, by bidding their whole budget, player~$2$ wins the next round, wherever the token is, and moves the token to $t_2$.
If $\beta < 2$, then player~$2$ bids some $\bid_2 \in (\beta, 2)$ and moves the token to $v_3$.
Player~$2$ wins the round, and the profile becomes $(1 + \frac{\bid_2}{2},\ 4 - \bid_2,\ 7 + \frac{\bid_2}{2})$.
From there, player~$2$ bids their whole budget in each of the three remaining rounds.
Player~$1$ never wins one of these rounds, since their budget stays $3 - \frac{3}{2}\bid_2 > 0$ below the budget of player~$2$.
Indeed, these two players receive the same amount whenever player~$3$ pays, and player~$1$ would have to bid at least the whole budget of player~$2$ in order to win a round and pay.
Therefore, player~$3$ has to win all three rounds, each time by bidding more than the whole budget of player~$2$.
The first of these rounds costs player~$3$ more than $4 - \bid_2 \ge 2$, and brings the budget of player~$2$ above $\frac{3}{2}(4 - \bid_2) \ge 3$.
The second one costs player~$3$ more than~$3$, and brings the budget of player~$2$ above $\frac{9}{2}$, while the budget of player~$3$ drops below $7 + \frac{\bid_2}{2} - (4 - \bid_2) - 3 = \frac{3}{2}\bid_2 < 3$.
Thus, player~$3$ cannot win the third round, which player~$2$ wins, and player~$2$ moves the token to $t_2$.

\paragraph{Poorman.}
Consider now the Poorman game of \Cref{fig:least-index-nondeterminacy-poorman}, with $T = \set{t_2}$, $U = \emptyset$, and the horizon $m = 5$.
Player~$2$ plays for $\reachavoid^{T, U, 5}_{v}$, and the coalition $\set{1, 3}$ plays for its negation.
We show that $(v, (2, 5, 8))$ is winning for neither side.

\begin{figure}[htbp]
\centering
\begin{tikzpicture}[->, >=stealth, node distance=1cm and 1cm]
    \node[circle, draw] (v4) {$v_4$};
    \node[circle, draw, right=of v4] (v3) {$v_3$};
    \node[circle, draw, right=of v3] (v2) {$v_2$};
    \node[circle, draw, right=of v2] (v1) {$v_1$};
    \node[circle, draw, right=of v1] (t13) {$t_{13}$};
    \node[circle, draw, left=of v4] (v) {$v$};
    \node[circle, draw, below=0.3cm of v2] (t2) {$t_2$};
    \draw (v) to (v4);
    \draw (v) to[bend left=20] (v1);
    \draw (v4) -- (v3);
    \draw (v3) -- (v2);
    \draw (v2) -- (v1);
    \draw (v1) -- (t13);
    \draw (t13) edge[loop right] (t13);
    \draw (t2) edge[loop right] (t2);
    \draw (v4) -- (t2);
    \draw (v3) -- (t2);
    \draw (v2) -- (t2);
    \draw (v1) -- (t2);
\end{tikzpicture}
\caption{A $3$-player Poorman game that is not determined under least-index tie-breaking. Player~$2$ targets $t_2$, players~$1$ and~$3$ target $t_{13}$; all the vertices are bidding vertices.}
\label{fig:least-index-nondeterminacy-poorman}
\end{figure}
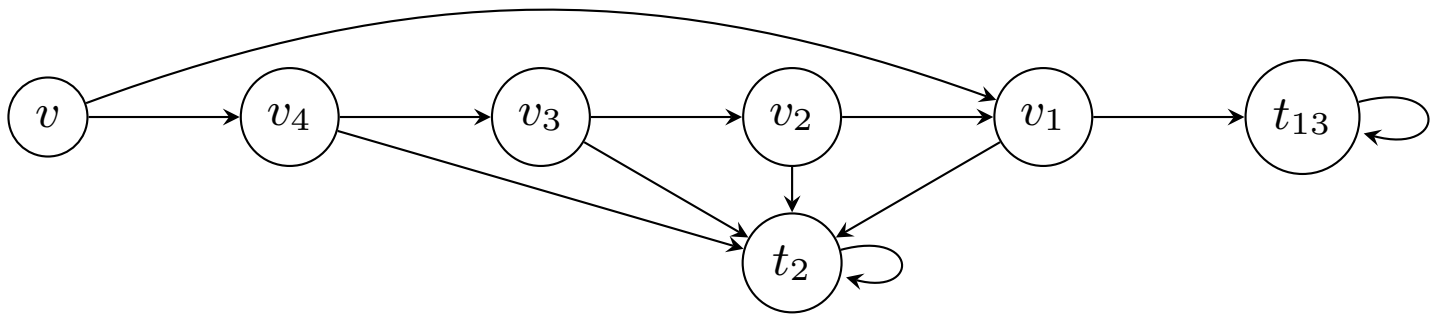

\smallskip
\emph{The winning regions at the $v_j$.}
At $v_1$, player~$2$ wins if and only if they win the round and move to $t_2$, i.e., if they beat player~$1$ strictly (since player~$1$ wins the ties) and player~$3$ weakly.
Therefore, we have $\win^{m}_{2, v_1} = \set{\budprof \mid \bud_2 > \bud_1 \text{ and } \bud_2 \ge \bud_3}$ for every $m \ge 1$.
For every $j \in \set{2, 3, 4}$ and every $m \ge j$, we claim that
\begin{align*}
\win^{m}_{2, v_j} = \bigcup_{i = 1}^{j} \set{\budprof \mid i\,\bud_2 > \bud_1 \text{ and } (j + 1 - i)\,\bud_2 \ge \bud_3} .
\end{align*}
Indeed, at $v_j$, either player~$2$ wins the round and moves to $t_2$, or an opponent wins it and moves the token to $v_{j-1}$.
Player~$2$ pays nothing before they win a round, so their budget stays $\bud_2$, and they can bid $\bud_2$ in every round.
To win a round against this bid, player~$1$ has to bid at least $\bud_2$, and player~$3$ more than $\bud_2$.
Conversely, these bids win the round against every bid of player~$2$, since player~$1$ wins the ties against player~$2$.
Therefore, the coalition wins from $v_j$ if and only if it can win all the $j$ rounds at $v_j, \ldots, v_1$, i.e., if and only if there is $a \in [0;j]$ such that player~$1$ can pay for $a$ of these rounds and player~$3$ for the other $j - a$ (in any order, since only the winner of a round pays).
This means that we have $a\,\bud_2 \le \bud_1$, and $(j - a)\,\bud_2 < \bud_3$ if $a < j$.
If there is no such $a$, then player~$2$ wins by always bidding $\bud_2$.
Let $i$ be the least positive integer such that $i\,\bud_2 > \bud_1$, with $i = \infty$ if $\bud_2 = 0$, so that $a\,\bud_2 \le \bud_1$ if and only if $a \le i - 1$.
The best choice for the coalition is then $a = \min(i - 1, j)$, so the coalition wins if and only if $i > j$, or $(j + 1 - i)\,\bud_2 < \bud_3$.
Equivalently, player~$2$ wins if and only if $i \le j$ and $(j + 1 - i)\,\bud_2 \ge \bud_3$.
Since $(j + 1 - i')\,\bud_2$ does not increase when $i'$ increases, this holds if and only if some $i' \in [j]$ satisfies $i'\,\bud_2 > \bud_1$ and $(j + 1 - i')\,\bud_2 \ge \bud_3$, which gives the claim.
In each case, the complement of that region is winning for the coalition, so every vertex $v_j$ is determined.

\smallskip
\emph{Player~$2$ does not win.}
Let $\bid_2$ be a bid of player~$2$ at $v$.
If $\bid_2 \ge 3$, then the coalition bids~$0$, and player~$2$ wins the round.
However, both moves of player~$2$ reach the profile $(2, 5 - \bid_2, 8)$, at $v_4$ or at $v_1$, and player~$2$ wins from neither, since $5 - \bid_2 \le 2 \le 8$.
If $\bid_2 < 3$, then player~$3$ bids some $\bid_3 \in (\bid_2, 3)$, wins the round, and moves to $v_1$.
This leaves the profile $(2, 5, 8 - \bid_3)$, with $8 - \bid_3 > 5$, which again is not winning for player~$2$.

\smallskip
\emph{The coalition does not win.}
Let $(\bid_1, \bid_3)$ be bids of the coalition, with $\bid_1 \le 2$, and let $\beta = \max(\bid_1, \bid_3)$.
If $\beta < 3$, then player~$2$ bids some $\bid_2 \in (\beta, 3)$, outbids both coalition players, and moves to $v_4$.
This leaves the profile $(2, 5 - \bid_2, 8)$, with $5 - \bid_2 > 2$, which is winning for player~$2$.
If $\beta \ge 3$, then we have $\bid_3 \ge 3$, and player~$2$ bids~$0$.
Player~$3$ wins the round, and any move leaves the profile $(2, 5, 8 - \bid_3)$, with $8 - \bid_3 \le 5$, which is winning for player~$2$.
In both cases, player~$2$ wins, so the coalition does not.
\end{proof}

\subsection{Determinacy under Least-index Endorsement}
\label{app:lie-determinacy}

The proof of \Cref{thm:lie-determinacy} relies on one property of winner-linear mechanisms: a coalition is never harmed when one of its opponents pays instead of one of its players.

\begin{definition}[Payer-monotone]
\label{def:payer-monotone}
We say that $\bidmech$ is \emph{payer-monotone} if every $n$-player zero-sum bidding game $(\G, \bidmech, \players, \spec)$ satisfies, for all $i \in \players$ and $\ell \in \notplayers$, all budget profiles $\budprof$, all bid profiles $\bidprof$ compatible with $\budprof$ such that $\bid_i = \bid_\ell$, and all vertices $u$,
\begin{align*}
\pay(\budprof, \bidprof, i) \in \win(\players, \spec, u)
\quad\text{implies}\quad
\pay(\budprof, \bidprof, \ell) \in \win(\players, \spec, u) .
\end{align*}
\end{definition}

\begin{lemma}\label{lem:winner-linear-payer-monotone}
Every winner-linear mechanism is payer-monotone.
\end{lemma}

\begin{proof}
Let $\bidmech$ be winner-linear, and let $\players$, $\spec$, $i$, $\ell$, $\budprof$, $\bidprof$ and $u$ be as in \Cref{def:payer-monotone}, with $\bid = \bid_i = \bid_\ell$.
We write $\budprof^i = \pay(\budprof, \bidprof, i) = \budprof + f_i(\bid)$ and $\budprof^\ell = \pay(\budprof, \bidprof, \ell) = \budprof + f_\ell(\bid)$.
By upward closedness (\Cref{lem:wbl-upward-closed}), it is enough to show that $\budprof^\ell$ is favourable to $\budprof^i$ for $\players$, i.e., that $\budprof^i \le_\players \budprof^\ell$ and $\budprof^i \ge_{\notplayers} \budprof^\ell$.
The two profiles agree on $[n] \setminus \set{i, \ell}$, since every player $k \notin \set{i, \ell}$ receives $d_k\bid$ in both.
Moreover, since $c_i, c_\ell \ge 0$, we have $\bud^i_i = \bud_i + (d_i - c_i)\bid \le \bud_i + d_i\bid = \bud^\ell_i$ and $\bud^\ell_\ell = \bud_\ell + (d_\ell - c_\ell)\bid \le \bud_\ell + d_\ell\bid = \bud^i_\ell$.
\end{proof}

Throughout this subsection, $\bidmech$ is winner-linear, and ties are broken by least-index endorsement.
Of winner-linearity, we only use payer-monotonicity (\Cref{lem:winner-linear-payer-monotone}) and three further consequences: the transfer $f_i(\bid)$ only depends on the winner and on their bid, it is continuous in that bid, and we have $f_i(0) = 0$.
\begin{remark}\label{rem:endorsement}
Least-index endorsement can leave the ties to player~$1$, while the mechanism remains a function of the offer profile alone.
Indeed, if player~$1$ bids for the successor $u_i$ of a highest bidder $i$, then we have $j^\ast = 1$, so the elected successor is $u_{j^\ast} = u_1 = u_i$.
Thus, player~$1$ can choose which of the successors endorsed by the highest bidders is elected.
Moreover, player~$1$ makes a given highest bidder $i$ win the bidding as soon as no highest bidder of smaller index has endorsed $u_i$.
In particular, player~$1$ wins the bidding whenever they are a highest bidder.
\end{remark}

We only use least-index endorsement through the following two consequences of its definition.
First, the winner of a round is a highest bidder that has endorsed the elected successor, so \emph{the token always moves to the successor endorsed by the winner}.
Second, by \Cref{rem:endorsement}, \emph{if player~$1$ endorses a successor that some highest bidder endorses, then that successor is elected}, and the round is won by the least-index highest bidder that has endorsed it.
In particular, the round is won by player~$1$ when they are a highest bidder.

\thmLieDeterminacy*

\begin{proof}
A coalition and its complement cannot both win, since playing two winning strategies against each other would produce a play that both satisfies and violates $\reachavoid^{T, U, m}_{v}$.
For the converse, we prove, by induction on $m$, the following stronger claim: for every coalition $\players$ and every vertex $v$, the regions $\win^{m}_{\players, v}$ and $\win^{m}_{\notplayers, v}$ partition $\reals_+^{n}$, and the region of the coalition that contains player~$1$ is closed, while the other one is open.
We assume that $\players \neq \emptyset$ and $\notplayers \neq \emptyset$, since the other cases are trivial.

\paragraph{Base case ($m = 0$).}
The only play of horizon $0$ from $(v, \budprof)$ is the path $v$, and whether it belongs to $\reachavoid^{T, U, 0}_{v}$, i.e., whether $v \in T$, does not depend on the budget profile.
Therefore, one of $\win^{0}_{\players, v}$ and $\win^{0}_{\notplayers, v}$ is $\reals_+^{n}$, and the other one is $\emptyset$.
These sets partition $\reals_+^{n}$, and both are closed and open in $\reals_+^{n}$.

\paragraph{Inductive step.}
Let $m \ge 1$.
If $v \in T$, then every play from $v$ satisfies the specification, and if $v \in U$, then every play from $v$ violates it.
In both cases, the two regions are again $\reals_+^{n}$ and $\emptyset$.
We assume from now on that $v \notin T \cup U$.
After the first round, the token is at a successor $u$ of $v$, and the budget profile is some $\budprof'$.
Then the coalition $\players$ has won if $u \in T$, it has lost if $u \in U$, and it has to ensure $\reachavoid^{T, U, m-1}_{u}$ otherwise.
Accordingly, we say that $(u, \budprof')$ is \emph{safe} if $u \in T$, or if $u \notin U$ and $\budprof' \in \win^{m-1}_{\players, u}$, and that it is \emph{unsafe} otherwise.
By induction hypothesis, $(u, \budprof')$ is unsafe if and only if $u \in U$, or $u \notin T$ and $\budprof' \in \win^{m-1}_{\notplayers, u}$.
For a fixed $u$, the set of profiles $\budprof'$ such that $(u, \budprof')$ is safe is $\reals_+^{n}$, $\emptyset$ or $\win^{m-1}_{\players, u}$.
Therefore, by induction hypothesis, this set is closed if $1 \in \players$, and open if $1 \in \notplayers$.
Moreover, the set of profiles $\budprof'$ such that $(u, \budprof')$ is unsafe is its complement.

\smallskip
\emph{Control vertices.}
If $v$ belongs to a player $i$, then the round does not change the budget profile, and the token moves to the successor that player~$i$ has bid for.
If $i \in \players$, then the coalition $\players$ wins within $m$ steps if and only if $(u, \budprof)$ is safe for some $u \in E(v)$, and $\notplayers$ wins in the other cases.
Hence, $\win^{m}_{\players, v}$ is the union of the sets $\set{\budprof \mid (u, \budprof) \text{ safe}}$ over $u \in E(v)$, and $\win^{m}_{\notplayers, v}$ is the intersection of the sets $\set{\budprof \mid (u, \budprof) \text{ unsafe}}$ over $u \in E(v)$.
The two regions $\win^{m}_{\players, v}$ and $\win^{m}_{\notplayers, v}$ partition $\reals_+^{n}$, since every successor is safe or unsafe for a budget profile and the complement of a union is the intersection of the complements.

Furthermore, as shown above, the sets $\set{\budprof \mid (u, \budprof) \text{ safe}}$ are closed if $1 \in \players$, and open if $1 \in \notplayers$.
Since $E(v)$ is finite, their union $\win^{m}_{\players, v}$ is closed if $1 \in \players$, and open if $1 \in \notplayers$, and its complement $\win^{m}_{\notplayers, v}$ is open if $1 \in \players$, and closed if $1 \in \notplayers$.
The case $i \in \notplayers$ is symmetric, with the roles of $\players$ and $\notplayers$ exchanged.

\smallskip
\emph{Bidding vertices.}
Now, assume that $v$ is a bidding vertex, and let $\budprof$ be a budget profile.
With the convention $\sup \emptyset = -\infty$, we let
\begin{align*}
S_{\players} &= \set{\bid \ge 0 \mid \exists i \in \players,\ \bid \le \bud_i,\ \exists u \in E(v),\ (u, \budprof + f_i(\bid)) \text{ safe}} , \\
S_{\notplayers} &= \set{\bid \ge 0 \mid \exists j \in \notplayers,\ \bid \le \bud_j,\ \exists u \in E(v),\ (u, \budprof + f_j(\bid)) \text{ unsafe}} ,
\end{align*}
and we let $\rho_{\players} = \sup S_{\players}$ and $\rho_{\notplayers} = \sup S_{\notplayers}$.
Intuitively, $\rho_{\players}$ is the largest bid with which a player of $\players$ can win the round and move to a safe successor, and similarly for $\rho_{\notplayers}$.

\smallskip
\emph{(a) The coalition that contains player~$1$ attains its threshold.}
Assume that $1 \in \players$ and $\rho_{\players} \ge 0$.
For fixed $i \in \players$ and $u \in E(v)$, the set of bids $\bid \in [0, \bud_i]$ such that $(u, \budprof + f_i(\bid))$ is safe is closed.
Indeed, it is $[0, \bud_i]$, or $\emptyset$, or the preimage of the closed set $\win^{m-1}_{\players, u}$ under the continuous map $\bid \mapsto \budprof + f_i(\bid)$.
Since $S_{\players}$ is the union of these finitely many closed and bounded sets, it is closed and bounded, so we have $\rho_{\players} \in S_{\players}$.
Symmetrically, we have $\rho_{\notplayers} \in S_{\notplayers}$ whenever $1 \in \notplayers$ and $\rho_{\notplayers} \ge 0$.

\smallskip
\emph{(b) The two thresholds are not both $-\infty$.}
Since $f_i(0) = 0$, the equality $\rho_{\players} = -\infty$ means that no successor of $v$ is safe at $\budprof$, and the equality $\rho_{\notplayers} = -\infty$ means that no successor of $v$ is unsafe at $\budprof$.
Since $v$ has a successor, and since each successor is safe or unsafe, the two equalities cannot both hold.

\smallskip
\emph{(c) If $\rho_{\players} > \rho_{\notplayers}$, then $\budprof \in \win^{m}_{\players, v}$.}
Let $\bid \in S_{\players}$ be such that $\bid > \rho_{\notplayers}$, witnessed by a player $i \in \players$ and a safe configuration $(u, \budprof + f_i(\bid))$.
Every player of $\players$ bids for $u$: player~$i$ bids $\bid$, and the others bid~$0$.
Whoever wins the round, the configuration reached is safe:
\begin{itemize}
\item If a player $p$ of $\players$ wins the round, then the token moves to $u$.
If $p = i$, then the profile reached is $\budprof + f_i(\bid)$.
Otherwise, $p$ has bid~$0$ and is a highest bidder, so we have $\bid = 0$, and the profile reached is $\budprof = \budprof + f_i(0)$.
\item If a player $\ell \in \notplayers$ wins the round, then they have bid $\bid_\ell \ge \bid > \rho_{\notplayers}$, with $\bid_\ell \le \bud_\ell$.
Therefore, by definition of $\rho_{\notplayers}$, no successor is unsafe at $\budprof + f_\ell(\bid_\ell)$.
\end{itemize}
Then, by induction hypothesis, $\players$ wins within the remaining $m - 1$ steps.
Symmetrically, if $\rho_{\notplayers} > \rho_{\players}$, then we have $\budprof \in \win^{m}_{\notplayers, v}$.

\smallskip
\emph{(d) If $\rho_{\players} = \rho_{\notplayers} = \rho \ge 0$, then the coalition that contains player~$1$ wins.}
Let $Q$ be that coalition, and let $-Q$ be the other one.
We say that a configuration is \emph{good for $Q$} if it is safe when $Q = \players$, and unsafe when $Q = \notplayers$.
By~(a), there are a player $i \in Q$ with $\rho \le \bud_i$ and a successor $u^{\ast} \in E(v)$ such that $(u^{\ast}, \budprof + f_i(\rho))$ is good for $Q$.
Every player of $Q$ bids for $u^{\ast}$: player~$i$ bids $\rho$, and the others bid~$0$.
If some player of $-Q$ bids more than $\rho$, then the round is won by such a player $\ell$, with $\rho_{-Q} = \rho < \bid_\ell \le \bud_\ell$.
Therefore, no successor is good for $-Q$ at $\budprof + f_\ell(\bid_\ell)$, and the configuration reached is good for $Q$.
Otherwise, the highest bid is $\rho$.
Then player~$i$ is a highest bidder who endorses $u^{\ast}$, and player~$1$ endorses $u^{\ast}$.
Therefore, $u^{\ast}$ is elected, and the round is won by the least-index highest bidder $p$ that has endorsed it, with $\bid_p = \rho \le \bud_p$.
If $p \in Q$, then the profile reached is $\budprof + f_i(\rho)$, or $p \neq i$ has bid $0 = \rho$, and the profile reached is $\budprof = \budprof + f_i(0)$.
If $p \in -Q$, then the profile reached is $\budprof + f_p(\rho)$, and $(u^{\ast}, \budprof + f_p(\rho))$ is good for $Q$ by payer-monotonicity (\Cref{lem:winner-linear-payer-monotone}), applied to the coalition $Q$, its player $i$, its opponent $p$, and a bid profile in which both bid $\rho \le \min(\bud_i, \bud_p)$.
In both cases, the configuration reached is good for $Q$, and we conclude by induction hypothesis.

\smallskip
By (b), (c) and (d), the two regions partition $\reals_+^{n}$, and
\begin{gather*}
\win^{m}_{\players, v} = \set{\budprof \mid \rho_{\players}(\budprof) \ge \rho_{\notplayers}(\budprof)} \quad \text{if } 1 \in \players , \\
\win^{m}_{\players, v} = \set{\budprof \mid \rho_{\players}(\budprof) > \rho_{\notplayers}(\budprof)} \quad \text{if } 1 \in \notplayers .
\end{gather*}

\paragraph{Closedness.}
We assume that $1 \in \players$, since the other case is symmetric.
Let $\budprof^{(1)}, \budprof^{(2)}, \ldots$ be profiles of $\win^{m}_{\players, v}$ that tend to $\budprof$.
We show that $\budprof \in \win^{m}_{\players, v}$.
Together with the case $v \in T \cup U$ and the case of control vertices above, this proves that $\win^{m}_{\players, v}$ is closed, and that its complement $\win^{m}_{\notplayers, v}$ is open.
Since $\budprof^{(r)} \in \win^{m}_{\players, v}$ and $1 \in \players$, the characterization above gives $\rho_{\players}(\budprof^{(r)}) \ge \rho_{\notplayers}(\budprof^{(r)})$.
Therefore, by~(b), we have $\rho_{\players}(\budprof^{(r)}) \ge 0$.
Therefore, by~(a), there are a player $i^{(r)} \in \players$, a successor $u^{(r)} \in E(v)$, and the bid $\bid^{(r)} = \rho_{\players}(\budprof^{(r)}) \ge \rho_{\notplayers}(\budprof^{(r)})$, such that $\bid^{(r)} \le \bud^{(r)}_{i^{(r)}}$ and $(u^{(r)}, \budprof^{(r)} + f_{i^{(r)}}(\bid^{(r)}))$ is safe.
Since $\players \times E(v)$ is finite, and since we have $0 \le \bid^{(r)} \le \max_\ell \bud^{(r)}_\ell$, which is bounded, we may assume, by passing to a subsequence, that $i^{(r)} = i$ and $u^{(r)} = u$ do not depend on $r$, and that $\bid^{(r)}$ tends to some bid $\bid$.
Then we have $\bid \le \bud_i$.
Moreover, the configuration $(u, \budprof + f_i(\bid))$ is safe, since $\budprof^{(r)} + f_i(\bid^{(r)})$ tends to $\budprof + f_i(\bid)$, and since the set of profiles $\budprof'$ such that $(u, \budprof')$ is safe is closed.
Hence, we have $\bid \in S_{\players}(\budprof)$, and $\rho_{\players}(\budprof) \ge \bid$.
Now, assume towards a contradiction that $\rho_{\notplayers}(\budprof) > \bid$.
Then there are a player $j \in \notplayers$, a successor $u' \in E(v)$, and a bid $\bid' > \bid$ such that $\bid' \le \bud_j$ and $(u', \budprof + f_j(\bid'))$ is unsafe.
Let $\bid'^{(r)} = \min(\bid', \bud^{(r)}_j)$.
Then we have $\bid'^{(r)} \le \bud^{(r)}_j$, and $\bid'^{(r)}$ tends to $\bid'$.
The set of profiles $\budprof'$ such that $(u', \budprof')$ is unsafe is open, and $\budprof^{(r)} + f_j(\bid'^{(r)})$ tends to $\budprof + f_j(\bid')$.
Therefore, the configuration $(u', \budprof^{(r)} + f_j(\bid'^{(r)}))$ is unsafe for every large enough $r$.
Then we have $\bid^{(r)} \ge \rho_{\notplayers}(\budprof^{(r)}) \ge \bid'^{(r)}$, and when $r$ tends to infinity, we obtain $\bid \ge \bid'$, which is a contradiction.
Thus, we have $\rho_{\notplayers}(\budprof) \le \bid \le \rho_{\players}(\budprof)$, and therefore $\budprof \in \win^{m}_{\players, v}$.

This concludes the induction.
Since the game arena, the sets $T$ and $U$, and the horizon are arbitrary, the mechanism $\bidmech$ is determined for $\reachavoid$ specifications.
\end{proof}

\subsection{Almost Determinacy}
\label{app:proof-almost-determinacy}

\paragraph{Handicaps.}
Given $\eps \in \reals$, we write $\budprof \oplus_{\players} \eps$ for the profile that gives $\bud_i + \eps$ to every $i \in \players$, and $\bud_j - \eps$ to every $j \in \notplayers$.
Thus, we have $\budprof \oplus_{\notplayers} \eps = \budprof \oplus_{\players} (-\eps)$.
Moreover, $\budprof \oplus_{\players} \eps$ is favourable to $\budprof \oplus_{\players} \eps'$ for $\players$ whenever $\eps \ge \eps'$.
Handicapped profiles may leave $\reals_+^{n}$.
Therefore, in this subsection, we let budget profiles range over $\reals^{n}$.
A bid profile is compatible with $\budprof \in \reals^{n}$ if we have $0 \le \bid_i \le \max(\bud_i, 0)$ for every $i \in [n]$.
The payment mechanism is given by the formula of \Cref{def:winner-bid-linear}, i.e., $\pay(\budprof, \bidprof, i) = \budprof + f_i(\bid_i)$, which is defined on all of $\reals^{n}$, and all other notions are unchanged.
Since $\pay$ maps $\reals_+^{n}$ into $\reals_+^{n}$, and since the two notions of compatibility agree on $\reals_+^{n}$, a play from a configuration in $\V \times \reals_+^{n}$ stays in $\V \times \reals_+^{n}$.
Hence, the restriction of this extended game to $\reals_+^{n}$ is the original game, and the two games have the same winning regions inside $\reals_+^{n}$.

\thmAlmostDeterminacy*

\begin{proof}
Let $\bidmech$ be winner-linear, with the functions $f_1, \ldots, f_n$ defined at the beginning of this section.
We prove the following claim, by induction on the horizon $m$: for every coalition $\players$, every vertex $v$, every $\budprof \in \reals_+^{n}$ and every $\eps > 0$, we have
\begin{align*}
\budprof \oplus_{\players} \eps \in \win^{m}_{\players, v}
\qquad \text{ or } \qquad
\budprof \oplus_{\notplayers} \eps \in \win^{m}_{\notplayers, v}.
\end{align*}
The proof follows the same scheme as the proof of \Cref{thm:lie-determinacy}, but the notions of safe and unsafe configurations now include a handicap.
The argument below is symmetric in $\players$ and $\notplayers$, with the roles of safe and unsafe configurations exchanged.
We may assume that $\players \neq \emptyset$ and $\notplayers \neq \emptyset$, since the other cases are trivial.

\paragraph{Base case ($m = 0$).}
The only play of horizon $0$ from $(v, \budprof)$ is the path $v$, and whether it belongs to $\reachavoid^{T, U, 0}_{v}$ does not depend on the budget profile.
Therefore, we have either $\win^{0}_{\players, v} = \reals^{n}$, or $\win^{0}_{\notplayers, v} = \reals^{n}$.
In both cases, the claim holds.

\paragraph{Inductive step.}
Let $m \ge 1$, and assume that the claim holds for $m-1$.
Let us fix $\players$, $v$, $\budprof$ and $\eps$.
We assume that $v$ does not already decide the specification, i.e., that some play from $v$ satisfies $\reachavoid^{T, U, m}_{v}$ and some play does not.
Otherwise, one of the two winning regions is $\reals^{n}$, and the claim is immediate.
After the first round, the token is at a successor $u$ of $v$, and the budget profile is some $\budprof' \in \reals_+^{n}$.
Then the coalition $\players$ has won if $u \in T$, it has lost if $u \in U$, and it has to ensure $\reachavoid^{T, U, m-1}_{u}$ otherwise.
Accordingly, we say that the configuration $(u, \budprof')$ is \emph{safe} if $u \in T$, or if $u \notin U$ and $\budprof' \oplus_{\players} \frac{\eps}{2} \in \win^{m-1}_{\players, u}$.
We say that it is \emph{unsafe} if $u \in U$, or if $u \notin T$ and $\budprof' \oplus_{\notplayers} \frac{\eps}{2} \in \win^{m-1}_{\notplayers, u}$.
By induction hypothesis, every configuration is safe or unsafe.
Moreover, if $(u, \budprof')$ is safe, and if $\budprof''$ is favourable to $\budprof' \oplus_{\players} \frac{\eps}{2}$ for $\players$, then $\players$ wins within $m-1$ steps from $(u, \budprof'')$.
Indeed, either $u \in T$, and $\players$ has already won, or $u \notin U$, and we have $\budprof'' \in \win^{m-1}_{\players, u}$ by \Cref{lem:wbl-upward-closed}.

If $v$ belongs to a player $i$, then the round does not change the budget profile, and player~$i$ chooses the successor.
If $i \in \players$, and if $(u, \budprof)$ is safe for some $u \in E(v)$, then player~$i$ chooses that successor.
Then $\players$ wins within $m$ steps from $\budprof \oplus_{\players} \eps$, since that profile is favourable to $\budprof \oplus_{\players} \frac{\eps}{2}$ for $\players$.
Otherwise, every such configuration is unsafe, and $\notplayers$ wins within $m$ steps from $\budprof \oplus_{\notplayers} \eps$, whichever successor player~$i$ chooses.
The case $i \in \notplayers$ is symmetric.

Now, assume that $v$ is a bidding vertex.
The round is decided by who bids the most.
We define two thresholds, with the convention $\sup\emptyset = -\infty$:
\begin{align*}
\rho_{\players}     &= \sup\bigl\{ \bid \ge 0 \;\bigm|\; \exists i \in \players,\ \bid \le \bud_i,\ \exists u \in E(v),\ (u, \budprof + f_i(\bid)) \text{ is safe} \bigr\}, \\
\rho_{\notplayers}  &= \sup\bigl\{ \bid \ge 0 \;\bigm|\; \exists j \in \notplayers,\ \bid \le \bud_j,\ \exists u \in E(v),\ (u, \budprof + f_j(\bid)) \text{ is unsafe} \bigr\}.
\end{align*}
Intuitively, $\rho_{\players}$ is the largest bid with which a player of $\players$ can win the round and move to a safe successor.
Similarly, $\rho_{\notplayers}$ is the largest bid with which a player of $\notplayers$ can win the round and move to an unsafe successor.
The profiles that occur above lie in $\reals_+^{n}$, since they are updates of $\budprof$ by compatible bids.
We have $f_i(0) = 0$ for every $i$, and $v$ has at least one successor, which is safe or unsafe at $\budprof$ itself.
Therefore, the bid~$0$ shows that we have $\rho_{\players} \ge 0$ or $\rho_{\notplayers} \ge 0$.
By symmetry, we may assume that $\rho_{\players} \ge \rho_{\notplayers}$, and hence that $\rho_{\players} \ge 0$.

Since every function $f_i$ is linear, we can fix $\eta \in (0, \eps]$ such that $\| f_i(\bid') - f_i(\bid) \|_{\infty} \le \frac{\eps}{2}$ for every $i \in [n]$ and all bids $\bid, \bid'$ with $| \bid - \bid' | \le \eta$.
Let $\bid > \rho_{\players} - \eta$ be a bid that witnesses $\rho_{\players}$, with a player $i \in \players$ such that $\bid \le \bud_i$, and a successor $u$ such that $(u, \budprof + f_i(\bid))$ is safe.
From $\budprof \oplus_{\players} \eps$, player~$i$ bids $\bid + \eta$ for $u$, which is possible since $\bid + \eta \le \bud_i + \eps$, and every other player of $\players$ bids~$0$.
Since $\bid + \eta > 0$, no other player of $\players$ can win the round.
Whoever wins the round, the next configuration is safe, and, for $\players$, the profile reached is favourable to the profile that witnesses it:
\begin{itemize}
\item If player~$i$ wins the round, then the token moves to the successor that they bid for, which is safe, and the profile reached is $(\budprof + f_i(\bid + \eta)) \oplus_{\players} \eps$.
By the choice of $\eta$, this profile is favourable to $(\budprof + f_i(\bid)) \oplus_{\players} \frac{\eps}{2}$ for $\players$.
\item If a player $\ell \in \notplayers$ wins the round instead, then they bid $\bid_\ell \ge \bid + \eta > \rho_{\players} \ge \rho_{\notplayers}$, with $\bid_\ell \le \bud_\ell - \eps \le \bud_\ell$.
Therefore, by definition of $\rho_{\notplayers}$, player~$\ell$ cannot reach an unsafe successor.
Moreover, the profile reached, $(\budprof + f_\ell(\bid_\ell)) \oplus_{\players} \eps$, is favourable to $(\budprof + f_\ell(\bid_\ell)) \oplus_{\players} \frac{\eps}{2}$ for $\players$.
\end{itemize}
In both cases, $\players$ wins within the remaining $m-1$ steps.
Therefore, we have $\budprof \oplus_{\players} \eps \in \win^{m}_{\players, v}$, and the claim holds for $m$.

\paragraph{Almost-determinacy.}
Let $m \in \natur$, and let $\budprof$ be a budget profile with $\bud_i > 0$ for every $i \in [n]$.
For every $\eps$ with $0 < \eps < \min_i \bud_i$, both profiles $\budprof \oplus_{\players} \eps$ and $\budprof \oplus_{\notplayers} \eps$ lie in $\reals_+^{n}$, where the extended game and the original game coincide, and both are at distance $\eps$ from $\budprof$.
By the claim, one of them lies in $\win^{m}_{\players, v} \cup \win^{m}_{\notplayers, v}$.
Therefore, every budget profile with positive entries lies in $\longclosure{\win^{m}_{\players, v} \cup \win^{m}_{\notplayers, v}} = \longclosure{\win^{m}_{\players, v}} \cup \longclosure{\win^{m}_{\notplayers, v}}$.
This set is closed, and it contains every budget profile with positive entries, so it contains $\reals_+^{n}$.
Since the game, the specification, the vertex and the coalition are arbitrary, the mechanism $\bidmech$ is almost determined for $\reachavoid$ specifications.
\end{proof}

\Cref{thm:almost-determinacy} only states that the two winning regions cover $\reals_+^{n}$ up to closure.
Together with \Cref{lem:wbl-upward-closed}, it implies that one of the two coalitions wins from every budget profile of an open dense set, which is a topological counterpart of a set of full measure.

\begin{corollary}
\label{cor:almost-determinacy-dense}
Let $\bidmech$ be winner-linear.
For every coalition $\players$, every horizon $m$, and every vertex $v$, the set $\interior{\win^{m}_{\players, v}} \cup \interior{\win^{m}_{\notplayers, v}}$ is open and dense in $\reals_+^{n}$.
In particular, the budget profiles from which neither $\players$ nor $\notplayers$ wins form a nowhere dense subset of $\reals_+^{n}$.
\end{corollary}

\begin{proof}
The set is open, as a union of two open sets.
Let $\Gamma$ be the set of vectors of $\reals^{n}$ whose entries are positive for the players of $\players$ and negative for the players of $\notplayers$.
The set $\Gamma$ is open, and, for every $\budprof^{\circ} \in \reals_+^{n}$, every profile of $(\budprof^{\circ} + \Gamma) \cap \reals_+^{n}$ is favourable to $\budprof^{\circ}$ for $\players$.
Let $\budprof$ be a budget profile with positive entries, and let $V \subseteq (0, \infty)^{n}$ be an open set that contains $\budprof$.
By \Cref{thm:almost-determinacy}, we have $\budprof \in \longclosure{\win^{m}_{\players, v}}$ or $\budprof \in \longclosure{\win^{m}_{\notplayers, v}}$, and, by symmetry, we may assume the former.
Then $V$ contains a profile $\budprof^{\circ} \in \win^{m}_{\players, v}$.
The open set $(\budprof^{\circ} + \Gamma) \cap V$ is not empty, since it contains $\budprof^{\circ} + s(\sum_{i \in \players} \mathbf{e}_i - \sum_{j \in \notplayers} \mathbf{e}_j)$ for every small enough $s > 0$.
By \Cref{lem:wbl-upward-closed}, this set is included in $\win^{m}_{\players, v}$, hence in $\interior{\win^{m}_{\players, v}}$.
Thus, every such set $V$ meets $\interior{\win^{m}_{\players, v}} \cup \interior{\win^{m}_{\notplayers, v}}$.
Therefore, the closure of this set contains every budget profile with positive entries, hence all of $\reals_+^{n}$.
Finally, the budget profiles from which neither coalition wins lie outside this open dense set, so they form a nowhere dense set.
\end{proof}

% \subsection{Proof of \Cref{prop:bidprop-not-almost-determined}}
% \label{app:bidprop-not-almost-determined}

\propBidPropNotAlmostDetermined*

\begin{proof}
For each of the two mechanisms, we give a game with a vertex $v$, a coalition $\players$, a $\reachavoid$ specification with horizon $m$, and a nonempty open set of budget profiles that are neither in $\win^{m}_{\players, v}$ nor in $\win^{m}_{\notplayers, v}$.
Since this set is open, it is then also disjoint from $\longclosure{\win^{m}_{\players, v}}$ and $\longclosure{\win^{m}_{\notplayers, v}}$, so we have $\longclosure{\win^{m}_{\players, v}} \cup \longclosure{\win^{m}_{\notplayers, v}} \neq \reals_+^{n}$.

\paragraph{All-pay.}
Consider the two-player All-pay game of \Cref{fig:allpay-not-almost-determined}, which is the game ``win twice in a row'' of~\cite[Example~1.1]{avni2020all}, with $\players = \set{1}$, $T = \set{t_1}$, $U = \emptyset$, and the horizon $m = 2$.
Player~$1$ plays for $\reachavoid^{T, U, 2}_{v}$, and player~$2$ plays for its negation.
Since every play from $v$ visits exactly one of $t_1$ and $t_2$ within two steps, this negation amounts to reaching $t_2$.
We show that no budget profile of the nonempty open set
\begin{align*}
O = \set{\budprof \in \reals_+^{2} \mid 0 < \bud_1 < \bud_2 < 2 \bud_1}
\end{align*}
is winning for either player, whatever the tie-breaking mechanism.

\begin{figure}[htbp]
\centering
\begin{tikzpicture}[->, >=stealth, node distance=1.2cm and 1.4cm]
    \node[circle, draw] (v) {$v$};
    \node[circle, draw, right=of v] (w) {$w$};
    \node[circle, draw, above right=0.7cm and 1.2cm of w] (t1) {$t_1$};
    \node[circle, draw, below right=0.7cm and 1.2cm of w] (t2) {$t_2$};
    \draw (v) to[bend left=30] (t1);
    \draw (v) -- (w);
    \draw (w) -- (t1);
    \draw (w) -- (t2);
    \draw (t1) edge[loop right] (t1);
    \draw (t2) edge[loop right] (t2);
\end{tikzpicture}
\caption{A two-player All-pay game that is not almost determined. Player~$1$ targets $t_1$, and player~$2$ targets $t_2$; $v$ and $w$ are bidding vertices.}
\label{fig:allpay-not-almost-determined}
\end{figure}
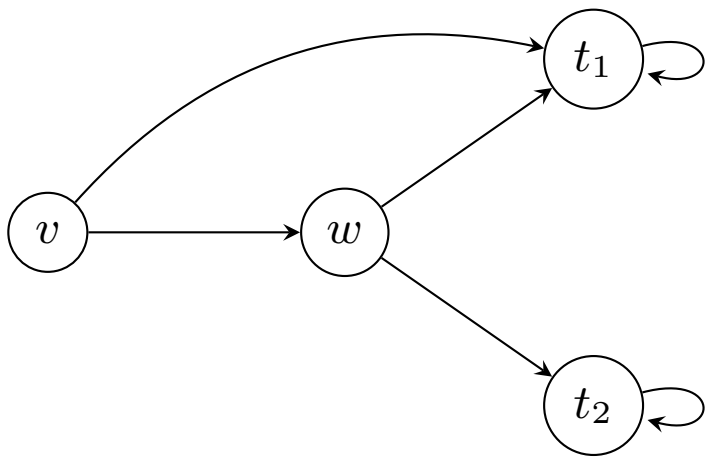

Let $\budprof \in O$.
The round at $w$ decides the play: if the two budgets at $w$ are different, then the richer player wins that round by bidding their whole budget, and moves the token to their target.

\smallskip
\emph{Player~$1$ does not win.}
For every bid $\bid_1 \le \bud_1$ of player~$1$ at $v$, we give a reply of player~$2$ after which the token reaches $t_2$.
Since $\bid_1 \le \bud_1 < \bud_2$, player~$2$ can bid some $\bid_2$ such that $\bid_1 < \bid_2 < \min(\bid_1 + \bud_2 - \bud_1,\ \bud_2)$, and offer $w$.
Then player~$2$ wins the round at $v$, since $\bid_2 > \bid_1$, and the token moves to $w$.
Both players pay their bids, so the budgets at $w$ are $\bud_1 - \bid_1$ and $\bud_2 - \bid_2$, and we have $\bud_2 - \bid_2 > \bud_1 - \bid_1$.
Therefore, player~$2$ wins the round at $w$, and moves the token to $t_2$.

\smallskip
\emph{Player~$2$ does not win.}
For every bid $\bid_2 \le \bud_2$ of player~$2$ at $v$, we give a reply of player~$1$ after which the token reaches $t_1$.
If $\bid_2 < \bud_1$, then player~$1$ bids $\bud_1$ and offers $t_1$.
Player~$1$ wins the round, since $\bud_1 > \bid_2$, and moves the token to $t_1$.
If $\bid_2 \ge \bud_1$, then player~$1$ bids~$0$.
Then player~$2$ wins the round, since $\bid_2 \ge \bud_1 > 0$.
If player~$2$ moves the token to $t_1$, then player~$1$ wins.
If player~$2$ moves the token to $w$, then the budgets at $w$ are $\bud_1$ and $\bud_2 - \bid_2 \le \bud_2 - \bud_1 < \bud_1$, since $\bud_2 < 2\bud_1$.
Therefore, player~$1$ wins the round at $w$, and moves the token to $t_1$.

All the inequalities used above are strict, so these arguments do not depend on the tie-breaking mechanism.

\paragraph{Richman-proportional.}
Consider the Richman-proportional game of \Cref{fig:bidprop-nondeterminacy}, with $\players = \set{2}$, $T = \set{t_2}$, $U = \emptyset$, and the horizon $m = 2$.
Player~$2$ plays for $\reachavoid^{T, U, 2}_{v}$, and the coalition $\set{1, 3}$ plays for its negation, which here amounts to reaching $t_{13}$.
We show that no budget profile $\budprof$ with $|\bud_1 - 3| < \frac{1}{8}$, $|\bud_2 - 4| < \frac{1}{8}$ and $|\bud_3 - 3| < \frac{1}{8}$ is winning for either side.
These profiles form a nonempty open set.

\begin{figure}[htbp]
\centering
\begin{tikzpicture}[->, >=stealth, node distance=1.2cm and 1.4cm]
    \node[circle, draw] (v) {$v$};
    \node[circle, draw, right=of v] (w) {$w$};
    \node[circle, draw, above right=0.7cm and 1.2cm of w] (t2) {$t_2$};
    \node[circle, draw, below right=0.7cm and 1.2cm of w] (t13) {$t_{13}$};
    \draw (v) -- (w);
    \draw (w) -- (t2);
    \draw (w) -- (t13);
    \draw (t2) edge[loop right] (t2);
    \draw (t13) edge[loop right] (t13);
\end{tikzpicture}
\caption{A $3$-player Richman-proportional game that is not almost determined. Player~$2$ targets $t_2$, players~$1$ and~$3$ target $t_{13}$; $v$ and $w$ are bidding vertices.}
\label{fig:bidprop-nondeterminacy}
\end{figure}
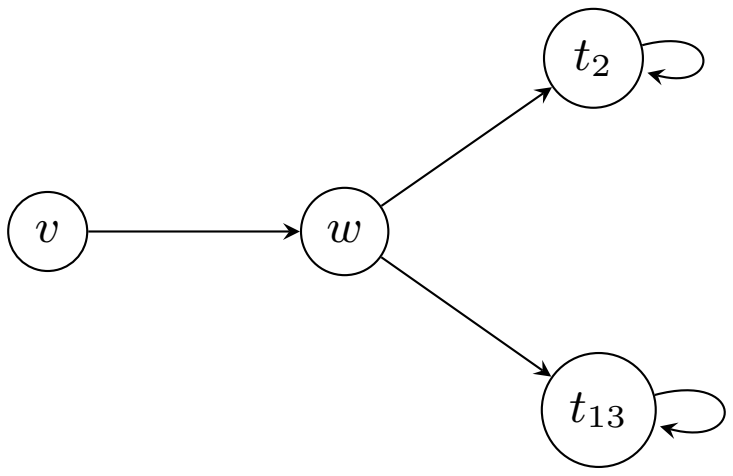

Let us fix such a profile $\budprof$.
Note that we have $\frac{3}{4} < \bud_2 - \bud_1 < \frac{5}{4} < \frac{1}{2}\bud_3$, $\frac{3}{4} < \bud_2 - \bud_3$, and $\max(\bud_1, \bud_3) < \bud_2$.
Since $v$ has a single successor, the first round only changes the budgets, and the second round is played at $w$.
There, whatever the tie-breaking mechanism, player~$2$ wins from a profile $\budprof'$ with $\bud'_2 > \max(\bud'_1, \bud'_3)$, since they outbid both opponents and move to $t_2$.
Similarly, the coalition wins from a profile with $\bud'_2 < \max(\bud'_1, \bud'_3)$, since its richest player outbids player~$2$ and moves to $t_{13}$.

\smallskip
\emph{Player~$2$ does not win.}
For every bid $\bid_2 \le \bud_2$ of player~$2$, we give a reply of the coalition after which we have $\bud'_2 < \bud'_1$ at $w$.
If $\bid_2 \ge \frac{1}{3}\min(\bud_1, \bud_3)$, then player~$1$ bids some $\eta \in (0, \bid_2)$, and player~$3$ bids~$0$.
Then player~$2$ is the unique highest bidder, and pays $\bid_2$.
Player~$1$ is the only loser with a positive bid, so they receive all of it.
Thus, the profile at $w$ is $(\bud_1 + \bid_2,\ \bud_2 - \bid_2,\ \bud_3)$, and we have $\bud_2 - \bid_2 < \bud_1 + \bid_2$, since $\bud_2 - \bud_1 < \frac{5}{4} < \frac{2}{3}\min(\bud_1, \bud_3) \le 2\bid_2$.
If $0 < \bid_2 < \frac{1}{3}\min(\bud_1, \bud_3)$, then player~$1$ bids $3\bid_2$, which is at most $\bud_1$, and player~$3$ bids $\bud_3$.
Then player~$3$ is the unique highest bidder, since $\bud_3 > 3\bid_2$, and they pay $\bud_3$.
The two losers share this amount in proportion to their bids $3\bid_2$ and $\bid_2$.
Thus, the profile at $w$ is $(\bud_1 + \frac{3}{4}\bud_3,\ \bud_2 + \frac{1}{4}\bud_3,\ 0)$, and we have $\bud_2 + \frac{1}{4}\bud_3 < \bud_1 + \frac{3}{4}\bud_3$, since $\bud_2 - \bud_1 < \frac{1}{2}\bud_3$.
If $\bid_2 = 0$, then the same bids, with $3\bid_2$ replaced by some $\eta \in (0, \min(\bud_1, \bud_3))$, leave the profile $(\bud_1 + \bud_3,\ \bud_2,\ 0)$ at $w$, and we have $\bud_2 < \bud_1 + \bud_3$.

\smallskip
\emph{The coalition does not win.}
For every pair of bids $(\bid_1, \bid_3)$ of the coalition, we give a reply of player~$2$ after which we have $\bud'_2 > \max(\bud'_1, \bud'_3)$ at $w$.
If $\bid_1 = \bid_3 = 0$, then player~$2$ bids~$0$ as well.
Nobody pays anything, the profile at $w$ is $\budprof$, and we have $\bud_2 > \max(\bud_1, \bud_3)$.
Otherwise, let $\beta = \max(\bid_1, \bid_3) > 0$.
Player~$2$ bids $\bid_2 = \frac{\bid_1 + \bid_3}{2}$ if $\bid_1 \neq \bid_3$, and $\bid_2 = \beta - \min(\frac{\beta}{2}, \frac{1}{2})$ if $\bid_1 = \bid_3$.
In both cases, we have $0 < \bid_2 < \beta \le \max(\bud_1, \bud_3) < \bud_2$.
Thus, the bid $\bid_2$ is affordable, and the round is won by a coalition player $j$ with $\bid_j = \beta$.
Let $j'$ be the other coalition player.
Player~$j$ pays $\beta$, which is shared between player~$2$ and player~$j'$ in proportion to their bids.
Thus, the profile at $w$ gives $\bud_j - \beta$ to player~$j$, and
\begin{align*}
\bud'_2 = \bud_2 + \beta \frac{\bid_2}{\bid_2 + \bid_{j'}} ,
\qquad
\bud'_{j'} = \bud_{j'} + \beta \frac{\bid_{j'}}{\bid_2 + \bid_{j'}} .
\end{align*}
Then we have $\bud'_2 \ge \bud_2 > \bud_j \ge \bud_j - \beta$, and
$\bud'_{j'} - \bud'_2 = (\bud_{j'} - \bud_2) + \beta \frac{\bid_{j'} - \bid_2}{\bid_2 + \bid_{j'}} < -\frac{3}{4} + \frac{1}{2} < 0$.
Indeed, we have $\bid_{j'} \le \bid_2$ when $\bid_1 \neq \bid_3$.
Otherwise, we have $\bid_{j'} - \bid_2 = \min(\frac{\beta}{2}, \frac{1}{2})$ and $\bid_2 + \bid_{j'} \ge \beta$, so the second term is at most $\frac{1}{2}$.
Therefore, player~$2$ wins at $w$.
\end{proof}

\section{Appendix for Section~\ref{sec:winning}}\label{app:winning}

\subsection{General Linear Mechanisms}

\lemWinningPre*
\begin{proof}
    \begin{itemize}
        \item \textit{LRA Membership.} Each coordinate of $\pay_i(\budprof,\bidprof)$ is a rational linear expression in the budgets and bids. Substituting these expressions for the free budget variables of $\psi_u$ therefore preserves LRA. Since $\cp_Q$ and $H_i$ are conjunctions of linear inequalities, the Boolean combinations and quantifiers defining $\Pre_v$ also belong to LRA.

        \item \textit{Correctness.} Fix a bidding vertex $v$ and a budget profile $\budprof$ satisfying $\Pre_v[(\psi_u)_{u \in \V}]$. Choose witnessing bids $\bidprof_\players$ and, for each $i \in \players$, a successor $u_i \in \E(v)$ satisfying $F_{i,u_i}$. The formula $\cp_\players$ ensures that these choices form compatible coalition offers. Consider any compatible opposing offer profile and any selected highest bidder. If the winner is $i \in \players$, then $H_i$ holds and $F_{i,u_i}$ gives
    \[
        \pay_i(\budprof,\bidprof) \in \llbracket\psi_{u_i}\rrbracket.
    \]
        If the winner is $j \in \notplayers$, then $G_v$ gives
        $\pay_j(\budprof,\bidprof) \in \llbracket\psi_u\rrbracket$ for every $u \in \E(v)$, including the successor chosen by $j$. Thus every possible next configuration belongs to the specified region.

        Conversely, suppose the coalition has offers $((u_i,\bid_i))_{i \in \players}$ that guarantee entry into the specified region in one transition. Their bids satisfy $\cp_\players$. Fix any compatible opposing bid profile. Whenever $H_i$ holds for $i \in \players$, adversarial tie-breaking may select $i$, so the guarantee implies $\psi_{u_i}(\pay_i(\budprof,\bidprof))$. Hence $F_{i,u_i}$ holds for each $i \in \players$. Similarly, whenever $H_j$ holds for $j \in \notplayers$, the opposition may have $j$ selected and choose any successor $u \in \E(v)$. Since payments do not depend on the chosen successors, the guarantee implies every conjunct required by $G_v$. The coalition's bids therefore witness $\Pre_v[(\psi_u)_{u \in \V}]$.
    \end{itemize}\end{proof}

\thmWinningGeneral*
\begin{proof}
    We prove the first two claims by induction on $k$. For $k=0$, the objective is satisfied exactly at vertices in $T$, so the constant formulas $\rho^0_v$ represent $\mathcal{R}^0_v$. Suppose the claims hold at horizon $k$. At a vertex in $T$, the objective is already satisfied; at a vertex in $U$, it is already violated, since $T \cap U = \emptyset$. This justifies the first two cases of the recurrence.

    Now let $v \notin T \cup U$. At a vertex owned by a coalition player, the coalition chooses a successor, and the budget profile does not change. A winning continuation therefore exists exactly when $\rho^k_u$ holds for some $u \in \E(v)$. At a vertex owned by an opposing player, the coalition must have a winning continuation for every successor, giving the conjunction over $\E(v)$. At a bidding vertex, Lemma~\ref{lem:pre} shows that the predecessor formula describes exactly the budget profiles from which the coalition can force the next configuration into one of the regions $\mathcal{R}^k_u$. Quantifier elimination preserves this set and yields a quantifier-free LRA formula. The other cases use only Boolean combinations of such formulas, so they are also quantifier-free LRA formulas.

    To justify the use of winning continuations, after observing the next configuration the coalition follows a strategy witnessing membership in the corresponding $\mathcal{R}^k_u$. Conversely, the first-round offers of any winning strategy must lead only to configurations in these regions: restricting the strategy to any history that can arise after the first transition yields a winning continuation for the remaining $k$ transitions. Since $v \notin T \cup U$, this continuation satisfies precisely the remaining reach-avoid objective. This proves $\llbracket\rho^{k+1}_v\rrbracket=\mathcal{R}^{k+1}_v$.

    For the complexity bound, formula length includes the binary encoding of all rational coefficients. We implement $\QE$ by successive single-variable elimination. For quantifier-free LRA formulas of length $L \geq 2$, the linear quantifier-elimination procedure of Loos and Weispfenning~\cite{LoosWeispfenning1993} eliminates one existentially quantified variable in polynomial time and produces a formula of polynomial length. With rational coefficients, the arithmetic used in each substitution also has polynomial bit complexity. Universal quantifiers have the same bound, using $\forall x\,\psi \equiv \neg\exists x\,\neg\psi$. Thus, for an absolute constant $c>1$, eliminating $m$ variables successively has cost and output length at most
    \[
        L^{c^m}=L^{2^{O(m)}}.
    \]

    Let $L_k \geq 2$ bound the length of every formula $\rho^k_v$. Constructing a predecessor copies successor formulas only polynomially many times in $\length$ and substitutes rational linear expressions for their budget variables. Its length and construction time are therefore at most $(\length L_k)^a$ for an absolute constant $a$. First eliminate the $|\notplayers|$ bid variables separately in each universal block $F_{i,u}$ and $G_v$, and then eliminate the $|\players|$ outer existential variables. There are only polynomially many universal blocks, so their costs add; the two successive elimination stages multiply their exponents. Since $|\players|+|\notplayers|=n$, there is a bound $q=2^{O(n)}$, with $q \geq 2$, such that
    \[
        L_{k+1}\leq (\length L_k)^q,
    \]
    and the same expression bounds the work at one vertex. The cases without bidding require only polynomial work and satisfy this bound as well.

    Writing $L_k \leq \length^{a_k}$, we may take $a_0=O(1)$ and $a_{k+1}=q(a_k+1)$. Hence $a_k=q^{O(k)}=2^{O(nk)}$. Accounting for all vertices and all horizons up to $K$ gives total time
    \[
        (K+1)|\V|\,\length^{2^{O(nK)}}
        = \length^{2^{O(nK)}},
    \]
    where the factors $|\V|\leq\length$ and $K+1\leq\length^{K}$ are absorbed by increasing the constant in the exponent. The bound depends on the numerical value of $K$.\end{proof}

\subsection{Fixed Piecewise Linear Tie-Breaking}\label{app:winning-fixed-ties}

Assume that $\bidmech=\langle\winf,\pay\rangle$ has rational linear payment maps and a fixed winner-determination mechanism $\winf$, which resolves ties among the highest bidders. Thus, for an offer profile $\offprof=(\vertprof,\bidprof)$, where $\vertprof=(u_i)_{i\in[n]}$, the winner is $\winf(\offprof)=\winf(\vertprof,\bidprof)\in[n]$, and is always a highest bidder. The rule may depend on both the bids and the proposed successors, as in least-index endorsement.

We assume that $\winf$ is \emph{piecewise linear} in the following precise sense: for each bidding vertex $v$, each successor profile $\vertprof\in\E(v)^{n}$, and each player $i$, there is an effectively given quantifier-free LRA formula $T^{\winf}_{i,\vertprof}(\bidprof)$ with rational coefficients such that
\[
    T^{\winf}_{i,\vertprof}(\bidprof)
    \quad\Longleftrightarrow\quad
    \winf(\vertprof,\bidprof)=i.
\]
Here $\E(v)^Q$ denotes the set of successor profiles indexed by $Q\subseteq[n]$. Since the output of $\winf$ is a player index, this assumption describes a piecewise constant selection on regions specified by linear comparisons of bids; the successors are discrete inputs. Strict inequalities are allowed, so the formulas specify the rule on ties as well as away from ties. In particular, exactly one selection formula holds for each nonnegative bid profile, and it selects a highest bidder.

Both least-index and least-index endorsement satisfy this assumption. For least-index tie-breaking, one can take
\[
    T^{\mathrm{LI}}_{i,\vertprof}(\bidprof)
    = H_i(\bidprof)\wedge\bigwedge_{h<i}(\bid_h<\bid_i).
\]
For least-index endorsement (Section~\ref{subsec:lie}), once $\vertprof$ is fixed, all tests of equality between proposed successors are constants. The set of highest bidders is determined by the linear comparisons in $H_i$, and the elected successor and least-index highest bidder endorsing it are then determined by finite Boolean combinations of these tests. Hence its selection formulas also belong to quantifier-free LRA.

\paragraph{Predecessor under $\winf$.}
Let $(\psi_u)_{u\in\V}$ be successor-region formulas, and retain $\cp_Q$ and $H_i$ from Section~\ref{sec:winning-general}. For a fixed full successor profile $\vertprof\in\E(v)^{n}$, replace the formulas $F_{i,u}$ and $G_v$ by
\[
\begin{aligned}
    F^{\winf}_{i,\vertprof}(\budprof,\bidprof_\players)
    \coloneqq{}&\forall\bidprof_{\notplayers}\;
    \Bigl(\cp_{\notplayers}(\budprof,\bidprof_{\notplayers})\rightarrow{}\\
    &\qquad\bigl((H_i(\bidprof)\wedge T^{\winf}_{i,\vertprof}(\bidprof))
    \rightarrow\psi_{u_i}(\pay_i(\budprof,\bidprof))\bigr)\Bigr),
    \qquad i\in\players,\\[1ex]
    G^{\winf}_{\vertprof}(\budprof,\bidprof_\players)
    \coloneqq{}&\forall\bidprof_{\notplayers}\;
    \Bigl(\cp_{\notplayers}(\budprof,\bidprof_{\notplayers})\rightarrow{}\\
    &\qquad\bigwedge_{j\in\notplayers}
    \bigl((H_j(\bidprof)\wedge T^{\winf}_{j,\vertprof}(\bidprof))
    \rightarrow\psi_{u_j}(\pay_j(\budprof,\bidprof))\bigr)\Bigr).
\end{aligned}
\]
The guard $H_i\wedge T^{\winf}_{i,\vertprof}$ requires a winning continuation only when $i$ is the highest bidder actually selected by $\winf$. Although $T^{\winf}_{i,\vertprof}$ already implies $H_i$, we retain both terms to make the change from the adversarial predecessor explicit. In $G^{\winf}_{\vertprof}$, the successor is the opponent's proposed vertex $u_j$; all opposing successor choices are quantified in the predecessor below.

For each $v\in\Vbid$, define
\[
\begin{aligned}
    \Pre^{\winf}_v[(\psi_u)_{u\in\V}](\budprof)
    \coloneqq{}&\exists\bidprof_\players\;
    \exists\vertprof_\players\in\E(v)^\players\;\Bigl(
    \cp_\players(\budprof,\bidprof_\players)\wedge{}\\
    &\quad\forall\vertprof_{\notplayers}\in\E(v)^{\notplayers}\;
    \Bigl(\bigwedge_{i\in\players}
    F^{\winf}_{i,\vertprof}(\budprof,\bidprof_\players)
    \wedge G^{\winf}_{\vertprof}(\budprof,\bidprof_\players)\Bigr)\Bigr).
\end{aligned}
\]
Here $\vertprof$ combines the coalition and opposing successor profiles. The bounded existential and universal quantifiers over successors abbreviate finite disjunctions and conjunctions, respectively. Together with the bid quantifiers in $F^{\winf}$ and $G^{\winf}$, the formula therefore expresses the order
\[
    \exists\bidprof_\players\;
    \exists\vertprof_\players\in\E(v)^\players\;
    \forall\bidprof_{\notplayers}\;
    \forall\vertprof_{\notplayers}\in\E(v)^{\notplayers}.
\]
Thus the coalition commits to its complete offers before the opposing offers are known. The coalition's successor choices must be made jointly, since changing any player's proposed successor may change which player $\winf$ selects.

\begin{lemma}\label{lem:pre-fixed-ties}
    For each bidding vertex $v$, $\Pre^{\winf}_v[(\psi_u)_{u\in\V}]$ is an LRA formula with only budget variables free. Its satisfying assignments are exactly the budget profiles from which $\players$ can force entry into the specified successor regions in one transition under $\winf$.
\end{lemma}
\begin{proof}
    Expanding the bounded successor quantifiers leaves only finite Boolean combinations and real quantifiers. The selection guards are LRA formulas, and substituting rational linear payment maps into the successor formulas preserves LRA. This proves the first claim.

    Suppose that $\budprof$ satisfies the predecessor formula. Its existential witnesses specify compatible coalition offers. Fix any compatible opposing offers, and let $h=\winf(\vertprof,\bidprof)$. The guard $H_h\wedge T^{\winf}_{h,\vertprof}$ holds. If $h\in\players$, the corresponding formula $F^{\winf}_{h,\vertprof}$ gives $\psi_{u_h}(\pay_h(\budprof,\bidprof))$; if $h\in\notplayers$, the same conclusion follows from $G^{\winf}_{\vertprof}$. Hence the next configuration belongs to the required region.

    Conversely, take coalition offers that guarantee entry into the specified regions. Use their bids and proposed successors as the existential witnesses. For every compatible opposing offer profile, the guarantee gives $\psi_{u_h}(\pay_h(\budprof,\bidprof))$ for the selected winner $h$. Every other winner guard is false, so all implications in $F^{\winf}$ and $G^{\winf}$ hold. The coalition offers therefore satisfy the predecessor formula.
\end{proof}

\paragraph{Exact winning regions.}
Define $\rho^{k,\winf}_v$ by the recurrence of Section~\ref{sec:winning-general}, using $\rho^{0,\winf}_v=\top$ for $v\in T$ and $\bot$ otherwise, and replacing the bidding-vertex case by
\[
    \rho^{k+1,\winf}_v
    =\QE\bigl(\Pre^{\winf}_v[(\rho^{k,\winf}_u)_{u\in\V}]\bigr)
    \qquad\text{for }v\in\Vbid\setminus(T\cup U).
\]
The target, unsafe, and control-vertex cases remain as in that recurrence.

\begin{theorem}\label{thm:winning-fixed-ties}
    Under the assumptions above, for every $v\in\V$ and $0\leq k\leq K$, the formula $\rho^{k,\winf}_v$ is an effectively computable quantifier-free LRA formula and
    \[
        \llbracket\rho^{k,\winf}_v\rrbracket=\win^k_{\players,v},
    \]
    where the winning region is taken under the fixed tie-breaking mechanism $\winf$.
\end{theorem}
\begin{proof}
    Apply the induction from Theorem~\ref{thm:winning-general}, using Lemma~\ref{lem:pre-fixed-ties} at bidding vertices. At horizon zero and at target, unsafe, and control vertices, the same arguments apply. At a bidding vertex, the lemma characterizes exactly the offers that force a successor configuration with a winning continuation for the remaining horizon. Quantifier elimination preserves that set and yields a quantifier-free LRA formula. This proves both claims.
\end{proof}

\paragraph{Complexity.}
Let $d=\max_{v\in\V}|\E(v)|$ be the maximum outdegree. At a bidding vertex $v$, expanding the successor quantifiers produces
\[
    |\E(v)|^{|\players|}\,|\E(v)|^{|\notplayers|}
    =|\E(v)|^n\leq d^n
\]
full successor profiles. Thus the dependence on $d^n$ must be included before applying quantifier elimination.

Let $\length\geq2$ be the binary encoding length of the arena, rational payment maps, coalition, target and unsafe sets, and the piecewise-linear tie-breaking mechanism $\winf$.

Let $L_k\geq2$ bound the length of every $\rho^{k,\winf}_v$. For an absolute constant $a$, constructing the expanded predecessor at one vertex produces a formula of length at most
\[
    d^n(\length L_k)^a.
\]
First eliminate the opposing bid variables separately in each copy of $F^{\winf}$ and $G^{\winf}$, and then eliminate the coalition bid variables. The costs of the separate universal blocks add, while the two elimination stages multiply their exponents. As in the proof of Theorem~\ref{thm:winning-general}, there is a $q=2^{O(n)}$, with $q\geq2$, such that both the work at one vertex and the resulting formula length are bounded by
\[
    L_{k+1}\leq(\length d^n L_k)^q.
\]
Since $d\leq\length$, we have $\length d^n\leq\length^{n+1}$, and iterating this recurrence gives $L_k\leq \length^{(n+1)2^{O(nk)}}=\length^{2^{O(nk)}}$, where the factor $n+1$ is absorbed by increasing the constant in the exponent, since $n+1\leq 2^{nk}$ for $k\geq1$. Consequently, all regions up to horizon $K$ can be computed in total time
\[
    (K+1)|\V|\,\length^{2^{O(nK)}}
    =\length^{2^{O(nK)}},
\]
where, as in the proof of Theorem~\ref{thm:winning-general}, the factors $|\V|\leq\length$ and $K+1\leq\length^{K}$ are absorbed into the exponent. Hence the $d^n$ successor profiles are subsumed by the doubly exponential cost of quantifier elimination.

\subsection{Self-linear Mechanisms}

\lemWinningUpwardClosed*
\begin{proof}
    We prove the claim by induction on $k$. At horizon zero and at target and unsafe vertices, the regions are either empty or all of $\allbudprof$, so they are upward closed. Suppose that every region $\mathcal{R}^k_u$ is upward closed. At a control vertex, the region for horizon $k+1$ is a union or intersection of these successor regions, and is therefore upward closed as well.

    Now let $v\in\Vbid\setminus(T\cup U)$, $\budprof\in \mathcal{R}^{k+1}_v$, and let $\budprof'$ be favourable to $\budprof$ for $\players$. Choose coalition offers witnessing $\budprof\in \mathcal{R}^{k+1}_v$. These offers remain compatible at $\budprof'$, since every coalition budget is at least as large. Fix any opposing offers compatible at $\budprof'$. They are also compatible at $\budprof$, since every opposing budget is at least as large there. Thus the combined bid profile $\bidprof$ is compatible at both budget profiles.

    Fix any highest bidder $h$ and let $u$ be their chosen successor. This outcome is possible under adversarial tie-breaking at both budget profiles. For a self-linear mechanism, applying the same bids and selecting the same winner preserves the difference between the budgets:
    \[
        \pay_h(\budprof',\bidprof)-\pay_h(\budprof,\bidprof)
        =\budprof'-\budprof.
    \]
    Indeed, the change to coordinate $r$ is $d_{r,h}\bid_h-c_{r,h}\bid_r$ at both profiles. Consequently, $\pay_h(\budprof',\bidprof)$ is favourable to $\pay_h(\budprof,\bidprof)$ for $\players$.
    The original offers guarantee $\pay_h(\budprof,\bidprof)\in \mathcal{R}^k_u$. By the induction hypothesis, $\pay_h(\budprof',\bidprof)\in \mathcal{R}^k_u$ as well. Since the opposing offers and the selected highest bidder were arbitrary, the same coalition offers guarantee a winning continuation from $\budprof'$. Hence $\budprof'\in \mathcal{R}^{k+1}_v$.\end{proof}

\thmWinningTwoBidPredecessor*
\begin{proof}
    Fix a budget profile $\budprof$. We prove the equivalence in two directions. Throughout the proof, both predecessor operators are applied to the same family $(\psi_u)_{u\in\V}$.

    \begin{itemize}
    \item $(\Pre^{\mathrm{two}}_v \Rightarrow \Pre_v)$
    Suppose that $\budprof$ satisfies $\Pre^{\mathrm{two}}_v$. By its definition, there is a player $i\in\players$, a bid $\bid_i\geq0$, and a successor $u\in\E(v)$ such that
    \[
        \bid_i\leq\bud_i,
        \qquad p_i(\budprof,\bid_i)\in \llbracket\psi_u\rrbracket,
    \]
    and, for every opponent $j\in\notplayers$ and every bid $\bid_j$ with $\bid_i\leq \bid_j\leq\bud_j$,
    \[
        q_{i,j}(\budprof,\bid_i,\bid_j)\in \llbracket\psi_w\rrbracket
        \qquad\text{for every }w\in\E(v).
    \]
    We must construct compatible coalition offers that reach the prescribed successor regions against every opposing offer and every resolution of a tie.

    Let player $i$ bid $\bid_i$ and let every other coalition member bid zero. Let all coalition members choose $u$ as their successor. These offers are compatible because $0\leq \bid_i\leq\bud_i$. Fix any compatible opposing offers. Write $\bidprof_{\notplayers}=(\bid_r)_{r\in\notplayers}$ for the opposing bid vector, and consider any highest bidder selected as the winner. There are two cases.
    \begin{itemize}
        \item \textit{A coalition member wins.} The successor is $u$, since all coalition members chose $u$.

        If $\bid_i>0$, player $i$ is the only coalition member who can win. Let $\budprof'$ be the resulting budget profile. Compared with $p_i(\budprof,\bid_i)$, the coalition budgets are the same and each opposing budget $r$ changes by $-c_{r,i}\bid_r\leq0$. Thus, $\budprof'$ is favourable to $p_i(\budprof,\bid_i)$ for $\players$. If $\bid_i=0$, a coalition member can win only when every bid is zero; then $\budprof'=\budprof=p_i(\budprof,0)$, regardless of which member wins.
        Since $p_i(\budprof,\bid_i)\in \llbracket\psi_u\rrbracket$ and $\llbracket\psi_u\rrbracket$ is upward closed, we obtain $\budprof'\in \llbracket\psi_u\rrbracket$.

        \item \textit{An opponent $j$ wins.} Let $w$ be the successor chosen by $j$. Since $j$ is a highest bidder and their bid is compatible, $\bid_i\leq \bid_j\leq\bud_j$. Our assumption therefore gives $q_{i,j}(\budprof,\bid_i,\bid_j)\in \llbracket\psi_w\rrbracket$.

        Let $\budprof'$ be the resulting budget profile. Compared with $q_{i,j}(\budprof,\bid_i,\bid_j)$, only the budgets of opponents $r\neq j$ change, each by $-c_{r,j}\bid_r\leq0$. Hence, $\budprof'$ is favourable to $q_{i,j}(\budprof,\bid_i,\bid_j)$ for $\players$.
        Since $\llbracket\psi_w\rrbracket$ is upward closed, we obtain $\budprof'\in \llbracket\psi_w\rrbracket$.
    \end{itemize}
    Every possible outcome therefore lies in its prescribed successor region. By Lemma~\ref{lem:pre}, the constructed offers witness that $\budprof$ satisfies $\Pre_v$.
    \item $(\Pre_v \Rightarrow \Pre^{\mathrm{two}}_v)$
    Suppose that $\budprof$ satisfies $\Pre_v$. By Lemma~\ref{lem:pre}, there are compatible coalition offers that reach the prescribed successor regions against every opposing offer and every tie resolution. Let $\bidprof_{\players}$ be their bid vector, extended by zero outside $\players$. Choose a coalition member $i$ whose bid is maximal, and put
    \[
        \bid_i=\max_{h\in\players}\bid_h.
    \]
    Let $u$ be the successor chosen by $i$ in these offers. We show that this choice of $\bid_i$ and $i$ satisfies the two requirements $F^{\mathrm{two}}_{v,i}$ and $G^{\mathrm{two}}_{v,i}$.
    \begin{itemize}
        \item \textit{Checking $F^{\mathrm{two}}_{v,i}(\budprof,\bid_i)$.} The original offers are compatible, so $0\leq \bid_i\leq\bud_i$. It remains to show $p_i(\budprof,\bid_i)\in \llbracket\psi_u\rrbracket$.

        Let every opponent bid zero. Player $i$ is then a highest bidder, including when $\bid_i=0$, so adversarial tie-breaking may select $i$ and move to $u$. The guarantee of the original offers implies that the resulting budget profile belongs to $\llbracket\psi_u\rrbracket$.

        Let $\budprof'$ be this profile. Setting the bids of coalition members $r\neq i$ to zero increases their budgets by $c_{r,i}\bid_r\geq0$ and leaves all other budgets unchanged. Thus, $p_i(\budprof,\bid_i)$ is favourable to $\budprof'$ for $\players$.
        Since $\budprof'\in \llbracket\psi_u\rrbracket$ and $\llbracket\psi_u\rrbracket$ is upward closed, we obtain $p_i(\budprof,\bid_i)\in \llbracket\psi_u\rrbracket$. Thus $F^{\mathrm{two}}_{v,i}$ holds.

        \item \textit{Checking $G^{\mathrm{two}}_{v,i}(\budprof,\bid_i)$.} Fix any opponent $j$, any bid $\bid_j$ with $\bid_i\leq \bid_j\leq\bud_j$, and any successor $w\in\E(v)$. We must show $q_{i,j}(\budprof,\bid_i,\bid_j)\in \llbracket\psi_w\rrbracket$.

        Let $j$ bid $\bid_j$ and choose $w$, and let all other opponents bid zero. Keep the original coalition offers. Player $j$ is a highest bidder, so adversarial tie-breaking may select $j$. The guarantee of the original offers implies that the resulting budget profile belongs to $\llbracket\psi_w\rrbracket$.

        Let $\budprof'$ be this profile. Setting the bids of coalition members $r\neq i$ to zero increases their budgets by $c_{r,j}\bid_r\geq0$ and leaves all other budgets unchanged. Thus, $q_{i,j}(\budprof,\bid_i,\bid_j)$ is favourable to $\budprof'$ for $\players$.
        Upward closedness of $\llbracket\psi_w\rrbracket$ again gives the required membership. Since $j$, $\bid_j$, and $w$ were arbitrary, every implication in $G^{\mathrm{two}}_{v,i}$ holds whenever its premise is true. Thus $G^{\mathrm{two}}_{v,i}$ holds.
    \end{itemize}
    We have $F^{\mathrm{two}}_{v,i}(\budprof,\bid_i)$ and $G^{\mathrm{two}}_{v,i}(\budprof,\bid_i)$. These are precisely the conditions witnessing that $\budprof$ satisfies $\Pre^{\mathrm{two}}_v$. This completes the equivalence proof.
    \end{itemize}

    Finally, all coordinates of $p_i$ and $q_{i,j}$ are rational linear expressions, so the substitutions, Boolean operations, and quantifiers defining $\Pre^{\mathrm{two}}_v$ preserve LRA.\end{proof}

\corWinningTwoBid*
\begin{proof}
    Correctness follows from Theorem~\ref{thm:two-bid-predecessor} and the induction in Theorem~\ref{thm:winning-general}. Lemma~\ref{lem:adversarial-winning-upward-closed} ensures that the regions are upward closed at each round for self-linear mechanisms.

    Let $L_k\geq2$ bound the length of every region formula at horizon $k$. The specialized predecessor contains $O(n^2|\E(v)|)$ copies of successor formulas, and linear substitution has polynomial cost in $\length$ and $L_k$. For each $i\in\players$, first eliminate $\bid_j$ separately in each universally quantified conjunct of $G^{\mathrm{two}}_{v,i}$, then eliminate $\bid_i$ in the corresponding disjunct of the predecessor. By the single-variable elimination bound used in Theorem~\ref{thm:winning-general}, there is an absolute constant $c\geq2$, independent of $n$ and $k$, such that
    \[
        L_{k+1}\leq(\length L_k)^c,
    \]
    and the same expression bounds the work at one vertex. Writing $L_k\leq \length^{a_k}$ gives $a_0=O(1)$ and $a_{k+1}\leq c(a_k+1)$, so $a_k=2^{O(k)}$. Summing over vertices and horizons yields total time $(K+1)|\V|\,\length^{2^{O(K)}}=\length^{2^{O(K)}}$, absorbing the factors $|\V|\leq\length$ and $K+1\leq\length^{K}$ into the exponent. The same bound applies to the output length.\end{proof}

\begin{lemma}\label{lem:budget-perturbation}
    Let $\bidmech$ be self-linear with any tie-breaking mechanism. If $\budprof\in\win^k_{\players,v}$ and the change from $\budprof$ to $\budprof'$ is strictly favourable to $\players$, then $\budprof'\in \mathcal{R}^k_v$.
\end{lemma}
\begin{proof}
    We prove the claim by induction on $k$. At horizon zero and at target and unsafe vertices, the claim follows from the terminal conditions. At a control vertex, a winning coalition strategy has a winning continuation at its selected successor, or at every successor if the vertex belongs to the opposition. The budget change is preserved, so the induction hypothesis applies.

    Consider a bidding vertex $v\notin T\cup U$ with $k>0$. Take the first-round offers of a winning coalition strategy at $\budprof$. Let $\alpha$ be its bid vector extended by zero outside $\players$, let $\bid=\max_{i\in\players}\alpha_i$, and put $h=\budprof'-\budprof$. Against one fixed opposing offer profile with all bids zero, let $u$ be the successor selected by the fixed tie-breaking mechanism. If $\bid>0$, let $i\in\players$ be the selected winner, so $\alpha_i=\bid$. If $\bid=0$, choose any $i\in\players$; in this case all bids are zero and the budget profile remains unchanged. We construct offers at $\budprof'$ in which only $i$ bids $\bid+\eps$, and all coalition members choose successor $u$.
    The reference outcome against zero opposing bids has budget profile
    \[
        X=(\bud_1+d_{1,i}\bid-c_{1,i}\alpha_1,\ldots,
           \bud_n+d_{n,i}\bid-c_{n,i}\alpha_n)
        \in\win^{k-1}_{\players,u}.
    \]
    Choose $\eps>0$ small enough that $\bid+\eps\leq\bud_i'$, that
    \[
        h_i+\eps(d_{i,i}-c_{i,i})>0,
        \qquad h_i-\eps c_{i,j}>0\quad\text{for every }j\in\notplayers,
    \]
    and that $h_r+\eps d_{r,i}$ has the same sign as $h_r$ for every $r\neq i$. Such a choice exists because $h$ is strictly favourable and there are only finitely many coefficients.

    Let $\beta$ be any actual opposing bid vector at $\budprof'$, extended by zero on $\players$, and let $Z$ be the resulting budget profile.
    \begin{itemize}
        \item \textit{Player $i$ wins.} The successor is $u$, and
        \[
            Z_r-X_r=\begin{cases}
                h_i+\eps(d_{i,i}-c_{i,i}) & r=i,\\
                h_r+\eps d_{r,i}+c_{r,i}\alpha_r & r\in\players\setminus\{i\},\\
                h_r+\eps d_{r,i}-c_{r,i}\beta_r & r\in\notplayers.
            \end{cases}
        \]
        Since $c_{r,i}\geq0$, this change is strictly favourable to $\players$.

        \item \textit{An opponent $j$ wins.} Put $q=\beta_j\geq \bid+\eps$. This bid is affordable at $\budprof$ and makes $j$ the unique highest bidder against the original offers when all other opponents bid zero. Let $Y$ be the resulting budget profile at $\budprof$. The original winning strategy guarantees $Y\in\win^{k-1}_{\players,w}$ for every $w\in\E(v)$. Moreover,
        \[
            Z_r-Y_r=\begin{cases}
                h_i-\eps c_{i,j} & r=i,\\
                h_r+c_{r,j}\alpha_r & r\in\players\setminus\{i\},\\
                h_j & r=j,\\
                h_r-c_{r,j}\beta_r & r\in\notplayers\setminus\{j\}.
            \end{cases}
        \]
        Since $c_{r,j}\geq0$, this change is again strictly favourable to $\players$.
    \end{itemize}
    In all cases, the induction hypothesis places the successor in the appropriate region $\mathcal{R}^{k-1}$. Thus the constructed offers win against every opposing offer and every tie resolution.\end{proof}

\thmWinningBoundary*
\begin{proof}
    Suppose $\budprof\in\interior{\win^K_{\players,v}}$. Since the interior is taken in $\reals^n$, every coordinate of $\budprof$ is positive. For sufficiently small $\eta>0$, decreasing every coalition budget by $\eta$ and increasing every opposing budget by $\eta$ gives a nonnegative profile $\budprof^-$ that is still winning. The change from $\budprof^-$ to $\budprof$ is strictly favourable to $\players$, so Lemma~\ref{lem:budget-perturbation} gives $\budprof\in \mathcal{R}^k_v$. Conversely, $\mathcal{R}^k_v\subseteq\win^K_{\players,v}$ by the definition of adversarial tie-breaking. Since $\interior{\win^K_{\players,v}}$ is an open subset of $\mathcal{R}^k_v$, these inclusions imply equality of their interiors. The second claim follows by combining this with Corollary~\ref{cor:two-bid-winning}.\end{proof}

\section{Appendix for \Cref{sec:nash-existence}}
\label{app:nash-existence}

Throughout this section, $(\G, \bidmech, \specprof)$ is a fixed $n$-player non-zero-sum bidding game, where $\bidmech$ is winner-linear and $\specprof$ is a profile of $\reachavoid$ specifications.
For each player~$i$, we have $\spec_i = \reachavoid^{T_i, U_i, k_i}_{v}$, and we use the functions $f_i$ of \Cref{app:almost-determinacy}, so that $\pay(\budprof, \bidprof, i) = \budprof + f_i(\bid_i)$.

\paragraph{Preprocessing.}
We do a preprocessing by adding to the vertices a memory of which players have already won or lost, and a counter of the steps taken if the horizons differ.
Therefore, we may assume that all the specifications have the same horizon $k$, that every set $U_i$ is empty, and that every set $T_i$ is absorbing.
Then, for every $m \ge 1$, a play from a vertex $v$ satisfies $\reachavoid^{T_i, \emptyset, m}_{v}$ if and only if the rest of the play, from its second vertex $u$, satisfies $\reachavoid^{T_i, \emptyset, m-1}_{u}$ (if $v \in T_i$, both hold, since $T_i$ is absorbing).
Thus, what a player still has to achieve only depends on the current vertex and on the remaining horizon.

\paragraph{Winning regions.}
For every horizon $m \le k$, every vertex $u$ and every player~$i$, we write $\win^{m}_{i, u}$ for the set of budget profiles from which player~$i$ alone can ensure $\reachavoid^{T_i, \emptyset, m}_{u}$ against the other players, and $\win^{m}_{-i, u}$ for the set of budget profiles from which the other players together can ensure its negation.
These are the regions of \Cref{app:almost-determinacy} for the coalition $\set{i}$.
For every horizon $m \le k$ and every vertex $u$, we denote by $\mathcal{N}^{m}_{u}$ the set of budget profiles from which there is an NE for the specifications $(\reachavoid^{T_i, \emptyset, m}_{u})_{i \in [n]}$.
In particular, $\mathcal{N}^{k}_{u}$ is the set $\mathcal{N}_u$ of \Cref{sec:nash-existence}.

\paragraph{Good and bad configurations.}
Let $v$ be a vertex, and let $m \ge 1$ be a horizon.
We say that a configuration $(u, \budprof)$ with $u \in E(v)$ is \emph{good for $i$} if $\budprof \in \win^{m-1}_{i, u}$, and \emph{bad for $i$} if $\budprof \in \win^{m-1}_{-i, u}$.
By the preprocessing, if the first round from $v$ leads to a configuration that is good for $i$, then player~$i$ can ensure on their own that the play satisfies $\reachavoid^{T_i, \emptyset, m}_{v}$.
If it leads to a configuration that is bad for $i$, then the other players can ensure that it does not.

The following lemma shows how to obtain an NE from a first round after which every player either is a winner, or is deterred from deviating.
Note that a player who can ensure their specification on their own is a winner of every NE, since otherwise they would have a profitable deviation.
Therefore, such a player never needs to be deterred.

\begin{lemma}
\label{lem:ne-deterrence}
Let $m \ge 1$, let $\offprof$ be an offer profile compatible with $(v, \budprof)$, and let $c^{\ast} = (u^{\ast}, \budprof^{\ast})$ be the configuration to which it leads.
For each player~$i$, let $D_i$ be the set of configurations, other than $c^{\ast}$, to which a unilateral deviation of player~$i$ from $\offprof$ can lead.
Assume that $\budprof^{\ast} \in \mathcal{N}^{m-1}_{u^{\ast}}$, and that, for every player~$i$, either $c^{\ast}$ is good for $i$, or every configuration of $D_i$ is bad for $i$.
Then we have $\budprof \in \mathcal{N}^{m}_{v}$.
\end{lemma}

\begin{proof}
Since $\budprof^{\ast} \in \mathcal{N}^{m-1}_{u^{\ast}}$, there is an NE $\stratprof^{\ast}$ from $c^{\ast}$ under horizon $m-1$.
We define the strategy profile $\stratprof$ from $(v, \budprof)$ as follows.
First, the players follow the offer profile $\offprof$.
If the first round leads to $c^{\ast}$, then the players follow $\stratprof^{\ast}$.
If it leads to another configuration $c$ because a single player~$i$ has deviated from $\offprof$, then we have $c \in D_i$.
In that case, if $c$ is bad for $i$, then the other players follow, from $c$, a strategy profile against which player~$i$ cannot win.
Note that the players know which player has deviated, since the offers are part of the history.
After every other history, the players' strategies are defined arbitrarily.

When all players follow $\stratprof$, the game goes to $c^{\ast}$, from which the players follow $\stratprof^{\ast}$.
Therefore, by the preprocessing, the winners of $\stratprof$ are exactly the winners of $\stratprof^{\ast}$.

Now, let $i$ be a player who loses $\stratprof$, and let $\strat'_i$ be an alternative strategy for player~$i$.
Then player~$i$ also loses the NE $\stratprof^{\ast}$, so they cannot ensure their specification from $c^{\ast}$ on their own, i.e., $c^{\ast}$ is not good for $i$.
Therefore, by assumption, every configuration of $D_i$ is bad for $i$.
We then have two cases.
If the first round still leads to $c^{\ast}$, then the other players follow $\stratprof^{\ast}_{-i}$ from there.
Since $\stratprof^{\ast}$ is an NE that player~$i$ loses, player~$i$ cannot win against $\stratprof^{\ast}_{-i}$.
If the first round leads to another configuration, then that configuration is in $D_i$, hence it is bad for $i$, and the other players prevent player~$i$ from winning.
In both cases, player~$i$ has no profitable deviation.
\end{proof}

\subsection{Existence of Nash equilibria under Least-index Endorsement}
\label{app:lie-NE}

Throughout this subsection, ties are broken by least-index endorsement.
By the claim proved by induction in the proof of \Cref{thm:lie-determinacy}, applied to the coalition $\set{i}$, the regions $\win^{m}_{i, u}$ and $\win^{m}_{-i, u}$ partition $\reals_+^{n}$.
Moreover, the region $\win^{m}_{1, u}$ is closed, and the region $\win^{m}_{i, u}$ is open for every $i \neq 1$.
In particular, a configuration that is not good for $i$ is bad for $i$.
Therefore, the second hypothesis of \Cref{lem:ne-deterrence} becomes: for every player~$i$, either $c^{\ast}$ is good for $i$, or no configuration of $D_i$ is good for $i$.

We use least-index endorsement only through the following two consequences of its definition, recorded in \Cref{app:lie-determinacy}.
First, the token always moves to the successor endorsed by the winner.
Second, if player~$1$ endorses a successor that some highest bidder also endorses, then that successor is elected, and the round is won by the least-index highest bidder that endorses it.

\thmLieNE*

\begin{proof}
We prove, by induction on $m \le k$, that $\mathcal{N}^{m}_{u} = \reals_+^{n}$ for every vertex $u$.

\paragraph{If $m = 0$.}
In any strategy profile from $u$, each player~$i$ wins under horizon $0$ if and only if we have $u \in T_i$.
Thus, every strategy profile is an NE, and we have $\mathcal{N}^{0}_{u} = \reals_+^{n}$.

\paragraph{If $m \ge 1$.}
We assume that the claim holds for $m - 1$.
Let $v$ be a vertex, and let $\budprof$ be a budget profile.
By induction hypothesis, the first hypothesis of \Cref{lem:ne-deterrence} holds for every offer profile.
Therefore, we only have to find an offer profile after which every player either is a winner, or is deterred from deviating.

For each player~$i$, we let
\begin{align*}
S_i = \set{\bid \in [0, \bud_i] \mid \exists u \in E(v),\ (u, \budprof + f_i(\bid)) \text{ is good for } i}
\end{align*}
be the set of \emph{good bids} of player~$i$, and we let $\rho_i = \sup S_i$, with $\sup \emptyset = -\infty$.
Intuitively, a good bid of player~$i$ is a bid with which player~$i$ can win the round and then ensure their specification on their own.
We say that a good bid $\bid$ is \emph{witnessed} by $u$ if $(u, \budprof + f_i(\bid))$ is good for $i$.
Note that if a player~$i$ wins a round with a bid $\bid \notin S_i$, then the configuration reached is not good for $i$, whichever successor is elected.
This is how we deter deviations throughout the proof.
As in part~(a) of the proof of \Cref{thm:lie-determinacy}, the set $S_1$ is closed, since the regions $\win^{m-1}_{1, u}$ are closed.
Therefore, if $\rho_1 \ge 0$, then we have $\rho_1 \in S_1$.
For $i \neq 1$, the set $S_i$ may not be closed.

\smallskip
\emph{Control vertices.}
We first assume that $v$ belongs to a player~$i$.
Then the round does not change the budgets, and only the successor offered by player~$i$ matters.
Therefore, if player~$i$ offers $u$, then the round leads to $c^{\ast} = (u, \budprof)$, the set $D_i$ is included in $\set{(u', \budprof) \mid u' \in E(v)}$, and we have $D_\ell = \emptyset$ for every $\ell \neq i$.
If there is a successor $u$ such that $(u, \budprof)$ is good for $i$, then we choose such a successor, and $c^{\ast}$ is good for $i$.
Otherwise, we choose any successor $u$, and no configuration of $D_i$ is good for $i$.
In both cases, \Cref{lem:ne-deterrence} gives $\budprof \in \mathcal{N}^{m}_{v}$.

\smallskip
\emph{Bidding vertices.}
We now assume that $v$ is a bidding vertex.
Let $\rho^{\ast} = \max_i \rho_i$, and let $J = \set{i \mid \rho_i = \rho^{\ast}}$ be the set of players whose threshold is the largest.
We then have three cases.

\smallskip
\emph{First case: we have $\rho^{\ast} > 0$, and either $\rho^{\ast} \in S_p$ for some player~$p$, or $J$ is a singleton.}
We first choose a player $j$ and a bid $\beta$.
If $\rho^{\ast} \in S_p$ for some player~$p$, then we let $j$ be the least such player, and we let $\beta = \rho^{\ast}$.
By minimality of $j$, we have $\beta \notin S_i$ for every $i < j$.
Otherwise, the set $J = \set{j}$ is a singleton, and no set $S_p$ contains $\rho^{\ast}$.
Then we have $j \neq 1$: otherwise, since $S_1$ is closed, we would have $\rho^{\ast} = \rho_1 \in S_1$.
Since we have $\rho_i < \rho^{\ast} = \sup S_j$ for every $i \neq j$, we can choose $\beta \in S_j$ such that $\beta > 0$, and $\beta > \rho_i$ for every $i \neq j$.
Then we have $\beta \notin S_i$ for every $i \neq j$.
In both cases, the bid $\beta$ is a good bid of player~$j$, witnessed by some successor $u^{\ast}$.
Moreover, we have $0 < \beta \le \rho^{\ast}$, we have $\beta \ge \rho_i$ for every $i \neq j$, and we have $\beta \notin S_i$ for every $i < j$.

Let $\offprof$ be the offer profile in which player~$j$ offers $(u^{\ast}, \beta)$ and every other player offers $(u^{\ast}, 0)$.
Since $\beta > 0$, player~$j$ is the unique highest bidder, so they win the round, and the token moves to $u^{\ast}$.
Thus, the configuration reached is $c^{\ast} = (u^{\ast}, \budprof + f_j(\beta))$.
It is good for $j$, so player~$j$ does not need to be deterred.
Now, let a player $i \neq j$ deviate, by offering $(u_i, \bid_i)$.
\begin{itemize}
\item If $\bid_i < \beta$, then player~$j$ is still the unique highest bidder, and the configuration reached is still $c^{\ast}$.
\item If $\bid_i > \beta$, then player~$i$ is the unique highest bidder, and wins the round with the bid $\bid_i > \beta \ge \rho_i$.
Thus, the configuration reached is not good for $i$.
\item If $\bid_i = \beta$, then the highest bidders are $i$ and $j$.
If $u_i = u^{\ast}$, then $u^{\ast}$ is elected, and the round is won by the least of $i$ and $j$.
Thus, the configuration reached is $c^{\ast}$ if $j < i$, and $(u^{\ast}, \budprof + f_i(\beta))$ if $i < j$; in the latter case, it is not good for $i$, since $\beta \notin S_i$.
If $u_i \neq u^{\ast}$ and $i \neq 1$, then player~$1$ endorses $u^{\ast}$, so $u^{\ast}$ is elected, player~$j$ wins the round, and the configuration reached is $c^{\ast}$.
If $u_i \neq u^{\ast}$ and $i = 1$, then $u_1$ is elected, and player~$1$ wins the round; since $1 < j$, we have $\beta \notin S_1$, so the configuration reached is not good for player~$1$.
\end{itemize}
Thus, no configuration of $D_i$ is good for $i$, and \Cref{lem:ne-deterrence} applies.

\smallskip
\emph{Second case: we have $\rho^{\ast} > 0$, no set $S_p$ contains $\rho^{\ast}$, and $J$ has at least two elements.}
Then we have $S_i \subseteq [0, \rho^{\ast})$ for every player~$i$.
Therefore, if a player deviates and wins the round with a bid of at least $\rho^{\ast}$, then the configuration reached is not good for them.
This is what deters the deviations below.
Moreover, we have $1 \notin J$: otherwise, since $S_1$ is closed, we would have $\rho^{\ast} = \rho_1 \in S_1$.
Hence, we have $\rho_1 < \rho^{\ast}$, and the region $\win^{m-1}_{q, u}$ is open for every $q \in J$ and every $u$.

Let $q \in J$.
The supremum $\rho_q = \rho^{\ast}$ is not attained, and $E(v)$ is finite.
Therefore, there are a successor $u_q$ and good bids $\beta^{(1)}_{q} < \beta^{(2)}_{q} < \cdots$ of player~$q$ that tend to $\rho^{\ast}$ and that are all witnessed by $u_q$.
We write $\budprof^{q} = \budprof + f_q(\rho^{\ast})$.
Then the profiles $\budprof + f_q(\beta^{(r)}_{q})$ tend to $\budprof^{q}$, and we have $\rho^{\ast} \le \bud_q$.
For two distinct players $p, q \in J$, we write $p \to q$ if the configuration $(u_p, \budprof^{p})$ is not good for $q$.
This defines a directed graph on $J$.

\smallskip
\emph{Sub-case 2A: some player $i \in J$ has no outgoing edge.}
This means that the configuration $(u_i, \budprof^{i})$ is good for every player $q \in J \setminus \set{i}$, i.e., that we have $\budprof^{i} \in \win^{m-1}_{q, u_i}$ for every such $q$.
Since these regions are open, and since the profiles $\budprof + f_i(\beta^{(r)}_{i})$ tend to $\budprof^{i}$, the configuration $(u_i, \budprof + f_i(\beta^{(r)}_{i}))$ is good for every $q \in J \setminus \set{i}$ when $r$ is large enough.
It is also good for $i$, since the bid $\beta^{(r)}_{i}$ is witnessed by $u_i$.
Moreover, when $r$ is large enough, we have $\beta^{(r)}_{i} > 0$, and $\beta^{(r)}_{i} > \rho_\ell$ for every $\ell \notin J$, since $\rho^{\ast} > 0$ and $\rho_\ell < \rho^{\ast}$.
We fix such an $r$, and we let $\beta = \beta^{(r)}_{i}$.

Let $\offprof$ be the offer profile in which player~$i$ offers $(u_i, \beta)$ and every other player offers $(u_i, 0)$.
Since $\beta > 0$, player~$i$ is the unique highest bidder, so $\offprof$ leads to $c^{\ast} = (u_i, \budprof + f_i(\beta))$, which is good for every player of $J$.
Now, let a player $\ell \notin J$ deviate.
If player~$\ell$ does not win the round, then player~$i$ wins it, since the other players bid~$0$, and the configuration reached is still $c^{\ast}$.
If player~$\ell$ wins the round, then their bid is at least $\beta > \rho_\ell$, so the configuration reached is not good for $\ell$.
Thus, \Cref{lem:ne-deterrence} applies.

\smallskip
\emph{Sub-case 2B: every player of $J$ has an outgoing edge.}
Then the graph contains a cycle $C$.
In each offer profile below, two players of $J$ bid $\rho^{\ast}$, and every other player bids~$0$.
Thus, the highest bid is $\rho^{\ast}$, and a deviating player who wins the round has bid at least $\rho^{\ast}$.
As noted above, such deviations are deterred.
Therefore, we only have to consider the deviations after which the deviating player does not win the round.
After such a deviation, the winner is one of the two players of $J$ that bid $\rho^{\ast}$, and the token moves to the successor that this winner endorses.

We first assume that $v$ has at least two successors, and that the configuration $(u_s, \budprof^{s})$ is not good for player~$1$, for some $s \in C$.
Let $s'$ be the successor of $s$ on $C$.
Then we have $s \to s'$, so $(u_s, \budprof^{s})$ is not good for $s'$ either.
Let also $w \neq u_s$ be a successor of $v$.
Let $\offprof$ be the offer profile in which player~$s'$ offers $(w, \rho^{\ast})$, player~$s$ offers $(u_s, \rho^{\ast})$, and every other player offers $(w, 0)$.
Note that we have $1 \notin \set{s', s}$, since $1 \notin J$.
The highest bidders are $s'$ and $s$, and player~$1$ endorses $w$.
Thus, $w$ is elected, player~$s'$ wins the round, and we have $c^{\ast} = (w, \budprof^{s'})$.
Now, consider a deviation after which the deviating player does not win the round.
If the deviating player is neither player~$1$ nor player~$s'$, then player~$1$ still endorses $w$, and player~$s'$ still bids $\rho^{\ast}$ for $w$.
Thus, $w$ is still elected, and the round is won by the least-index highest bidder that endorses $w$.
Since the deviating player does not win, this is player~$s'$, and the configuration reached is $c^{\ast}$.
If the deviating player is player~$1$ or player~$s'$, then the winner is $s'$ or $s$, so the configuration reached is $c^{\ast}$ or $(u_s, \budprof^{s})$.
The configuration $(u_s, \budprof^{s})$ is not good for player~$1$ by assumption, and it is not good for player~$s'$ since $s \to s'$.
Thus, \Cref{lem:ne-deterrence} applies.

We now assume that $v$ has a single successor, or that the configuration $(u_s, \budprof^{s})$ is good for player~$1$ for every $s \in C$.
Let $s$ be the least-index player of $C$, and let $t$ be their predecessor on $C$, so that we have $t \to s$ and $s < t$.
Let $\offprof$ be the offer profile in which player~$s$ offers $(u_s, \rho^{\ast})$, player~$t$ offers $(u_t, \rho^{\ast})$, and every other player offers $(u_s, 0)$.
The highest bidders are $s$ and $t$, and player~$1$ endorses $u_s$.
Thus, $u_s$ is elected, and the round is won by the least-index highest bidder that endorses $u_s$, namely $s$.
Therefore, we have $c^{\ast} = (u_s, \budprof^{s})$.
Now, consider a deviation after which the deviating player does not win the round.
If the deviating player is player~$s$, then the winner is $t$, and the configuration reached is $(u_t, \budprof^{t})$, which is not good for player~$s$ since $t \to s$.
If the deviating player is player~$1$ and $v$ has at least two successors, then $c^{\ast}$ is good for player~$1$ by assumption, so we do not have to consider this deviation.
Otherwise, player~$1$ still endorses $u_s$ (if $v$ has a single successor, every player endorses it), and player~$s$ still bids $\rho^{\ast}$ for $u_s$.
Thus, $u_s$ is still elected, and the round is won by the least-index highest bidder that endorses $u_s$.
Since the deviating player does not win, and since $s < t$, this is player~$s$, and the configuration reached is $c^{\ast}$.
Thus, \Cref{lem:ne-deterrence} applies.

\smallskip
\emph{Third case: we have $\rho^{\ast} \le 0$.}
Then every set $S_i$ is included in $\set{0}$.
If there is a successor $u^{\ast}$ such that $(u^{\ast}, \budprof)$ is good for player~$1$, then we choose such a successor; otherwise, we choose any successor $u^{\ast}$.
Let $\offprof$ be the offer profile in which every player offers $(u^{\ast}, 0)$.
All players are highest bidders, and player~$1$ endorses $u^{\ast}$, so $u^{\ast}$ is elected, player~$1$ wins the round, and we have $c^{\ast} = (u^{\ast}, \budprof)$.
If $\rho_1 = 0$, then $c^{\ast}$ is good for player~$1$.
Otherwise, we have $S_1 = \emptyset$, so no configuration that player~$1$ can reach by winning a round is good for player~$1$.
Now, let a player $i \neq 1$ deviate.
If player~$i$ bids~$0$, then player~$1$ is still a highest bidder and still endorses $u^{\ast}$, so the configuration reached is still $c^{\ast}$.
If player~$i$ bids $\bid_i > 0$, then player~$i$ wins the round with $\bid_i > 0 \ge \rho_i$, so the configuration reached is not good for $i$.
Thus, \Cref{lem:ne-deterrence} applies.

This concludes the induction, and the proof.
\end{proof}

\subsection{Almost Existence of Nash Equilibria}
\label{app:proof-almost-NE}

By \Cref{lem:wbl-upward-closed}, the regions $\win^{m}_{i, u}$ and $\win^{m}_{-i, u}$ are upward closed with respect to $\set{i}$ and $-\set{i}$, respectively.

The closure $\longclosure{\win^{m}_{i, u}}$ is also upward closed with respect to $\set{i}$.
Indeed, let $\budprof \in \longclosure{\win^{m}_{i, u}}$, and let $\budprof'$ be a profile that is favourable to $\budprof$ for $\set{i}$.
There are profiles $\budprof^{(r)} \in \win^{m}_{i, u}$ that tend to $\budprof$.
If we replace by~$0$ the negative entries of the profiles $\budprof^{(r)} + \budprof' - \budprof$, we obtain profiles that are favourable to $\budprof^{(r)}$ for $\set{i}$, hence that belong to $\win^{m}_{i, u}$, and that tend to $\budprof'$.
Thus, we have $\budprof' \in \longclosure{\win^{m}_{i, u}}$.

The next lemma is our main tool.
By \Cref{thm:almost-determinacy}, we have $\longclosure{\win^{m}_{i, u}} \cup \longclosure{\win^{m}_{-i, u}} = \reals_+^{n}$, but this says nothing about the profiles on the boundaries of these regions.
Item~(a) shows that a profile of $\longclosure{\win^{m}_{i, u}}$ moves to $\interior{\win^{m}_{i, u}}$ if we give a little more budget to player~$i$.
Item~(b) shows that a profile outside $\longclosure{\win^{m}_{i, u}}$ has a whole neighbourhood in $\win^{m}_{-i, u}$, and item~(c) extends~(b) to all the bids of player~$i$ in an interval at once.

\begin{lemma}
\label{lem:ne-robustness}
Let $i$ be a player, let $m \le k$ be a horizon, let $u$ be a vertex, and let $\budprof \in \reals_+^{n}$ be a profile with $\bud_\ell > 0$ for every $\ell \neq i$.
\begin{enumerate}[(a)]
\item If $\budprof \in \longclosure{\win^{m}_{i, u}}$, then we have $\budprof + t \mathbf{e}_i \in \interior{\win^{m}_{i, u}}$ for every $t > 0$.
\item If $\budprof \notin \longclosure{\win^{m}_{i, u}}$, then some neighbourhood of $\budprof$ in $\reals_+^{n}$ is included in $\win^{m}_{-i, u}$.
\item Let $\beta_0 \ge 0$, and assume that we have $\budprof + f_i(\bid) \notin \longclosure{\win^{m}_{i, u}}$ for every bid $\bid \in [\beta_0, \bud_i]$.
Then $\budprof$ has an open neighbourhood $O$ such that $\budprof'' + f_i(\bid) \in \win^{m}_{-i, u}$ for every $\budprof'' \in O \cap \reals_+^{n}$ and every bid $\bid \in [\beta_0, \bud''_i]$.
\end{enumerate}
\end{lemma}

\begin{proof}
Let $\Gamma$ be the set of vectors of $\reals^{n}$ whose $i$-th entry is positive and whose other entries are negative.
The set $\Gamma$ is open, and, for every profile $\budprof' \in \reals_+^{n}$, every profile of $(\budprof' + \Gamma) \cap \reals_+^{n}$ is favourable to $\budprof'$ for $\set{i}$.

(a)
We first show that $\interior{\win^{m}_{i, u}}$ is a cone, i.e., that we have $\lambda \interior{\win^{m}_{i, u}} = \interior{\win^{m}_{i, u}}$ for every $\lambda > 0$.
Let $R$ be the set of budget profiles from which player~$i$ can ensure $\reachavoid^{T_i, \emptyset, m}_{u}$ when ties are broken adversarially, as in \Cref{sec:winning}.
By \Cref{thm:winning-boundary}, applied to the coalition $\set{i}$, we have $\interior{R} = \interior{\win^{m}_{i, u}}$.
Moreover, the set $R$ is a cone.
Indeed, if we multiply all budgets and bids by some $\lambda > 0$, then the set of highest bidders does not change, and, since the functions $f_j$ are linear, every profile $\budprof' + f_j(\bid)$ is multiplied by $\lambda$ as well.
Therefore, this multiplication maps the plays from $(u, \budprof')$ to the plays from $(u, \lambda\budprof')$, and the winning strategies from $(u, \budprof')$ to winning strategies from $(u, \lambda\budprof')$.
Consequently, $\interior{\win^{m}_{i, u}}$ is a cone, and so is $\longclosure{\interior{\win^{m}_{i, u}}}$.

Now, let $\budprof \in \longclosure{\win^{m}_{i, u}}$, and let $t > 0$.
We first show that we have $\budprof \in \longclosure{\interior{\win^{m}_{i, u}}}$.
Let $\budprof^{\circ} \in \win^{m}_{i, u}$ be close to $\budprof$, so that we have $\bud^{\circ}_\ell > 0$ for every $\ell \neq i$, and let $Z = (\budprof^{\circ} + \Gamma) \cap (0, \infty)^{n}$.
The set $Z$ is open, and, by \Cref{lem:wbl-upward-closed}, it is included in $\win^{m}_{i, u}$, since its profiles are favourable to $\budprof^{\circ}$ for $\set{i}$.
Therefore, we have $Z \subseteq \interior{\win^{m}_{i, u}}$.
Moreover, $Z$ contains the profile $\budprof^{\circ} + s(\mathbf{e}_i - \sum_{\ell \neq i} \mathbf{e}_\ell)$ for every small enough $s > 0$, so we have $\budprof^{\circ} \in \closure{Z}$.
Hence, we have $\budprof^{\circ} \in \longclosure{\interior{\win^{m}_{i, u}}}$, and therefore $\budprof \in \longclosure{\interior{\win^{m}_{i, u}}}$.
Since this set is a cone, we also have $\lambda\budprof \in \longclosure{\interior{\win^{m}_{i, u}}}$ for every $\lambda > 0$.

Let us now fix $\lambda > 1$ such that $(\lambda - 1)\bud_i < t$.
Then we have $\budprof + t \mathbf{e}_i \in \lambda\budprof + \Gamma$: the $i$-th entry of $\budprof + t \mathbf{e}_i - \lambda\budprof$ is $t - (\lambda - 1)\bud_i > 0$, and its other entries are $(1 - \lambda)\bud_\ell < 0$.
Since $\Gamma$ is open, there is a profile $\budprof' \in \interior{\win^{m}_{i, u}}$, close to $\lambda\budprof$, such that $\budprof + t \mathbf{e}_i \in \budprof' + \Gamma$.
Then the open set $(\budprof' + \Gamma) \cap (0, \infty)^{n}$ contains $\budprof + t \mathbf{e}_i$, whose entries are all positive, and, by \Cref{lem:wbl-upward-closed}, it is included in $\win^{m}_{i, u}$.
Thus, we have $\budprof + t \mathbf{e}_i \in \interior{\win^{m}_{i, u}}$.

(b)
Let $G = \reals_+^{n} \setminus \longclosure{\win^{m}_{i, u}}$.
The set $G$ is open in $\reals_+^{n}$, and it contains $\budprof$.
By \Cref{thm:almost-determinacy}, applied to the coalition $\set{i}$, we have $G \subseteq \longclosure{\win^{m}_{-i, u}}$.
The profiles $\budprof' \in G$ such that $\bud'_\ell > 0$ for every $\ell \neq i$ form a neighbourhood of $\budprof$ in $\reals_+^{n}$, and we show that they all belong to $\win^{m}_{-i, u}$.
Let $\budprof'$ be such a profile.
For every small enough $s > 0$, the profile $\budprof' + s(\mathbf{e}_i - \sum_{\ell \neq i} \mathbf{e}_\ell)$ is in $(\budprof' + \Gamma) \cap G$, so that set is not empty.
Since this set is open in $\reals_+^{n}$ and included in $\longclosure{\win^{m}_{-i, u}}$, it contains a profile $\budprof'' \in \win^{m}_{-i, u}$.
As $\budprof'' \in \budprof' + \Gamma$, the profile $\budprof''$ is favourable to $\budprof'$ for $\set{i}$.
Therefore, by upward closedness with respect to $-\set{i}$ (\Cref{lem:wbl-upward-closed}), we have $\budprof' \in \win^{m}_{-i, u}$.

(c)
Assume, towards a contradiction, that $\budprof$ has no such open neighbourhood.
Then there are profiles $\budprof^{(r)} \in \reals_+^{n}$ that tend to $\budprof$, and bids $\bid^{(r)} \in [\beta_0, \bud^{(r)}_i]$, such that $\budprof^{(r)} + f_i(\bid^{(r)}) \notin \win^{m}_{-i, u}$ for every $r$.
By passing to a subsequence, we may assume that the bids $\bid^{(r)}$ tend to some bid $\bid$, and then we have $\bid \in [\beta_0, \bud_i]$.
Since $d_\ell \ge 0$ for every $\ell \neq i$, the profile $\budprof + f_i(\bid)$ gives every player $\ell \neq i$ at least $\bud_\ell > 0$.
Moreover, by assumption, we have $\budprof + f_i(\bid) \notin \longclosure{\win^{m}_{i, u}}$.
Therefore, by~(b), applied to that profile, it has a neighbourhood in $\reals_+^{n}$ that is included in $\win^{m}_{-i, u}$.
But the profiles $\budprof^{(r)} + f_i(\bid^{(r)})$ are in $\reals_+^{n}$ and tend to $\budprof + f_i(\bid)$, so they are in that neighbourhood for every large enough $r$, which is a contradiction.
\end{proof}

\thmAlmostNE*

\begin{proof}
We prove, by induction on $m \le k$, that $\mathcal{N}^{m}_{u}$ is dense in $\reals_+^{n}$, i.e., that $\longclosure{\mathcal{N}^{m}_{u}} = \reals_+^{n}$, for every vertex $u$.
For $m = k$, this is the statement of the theorem.

\paragraph{If $m = 0$.}
In any strategy profile from $u$, each player~$i$ wins under horizon $0$ if and only if we have $u \in T_i$.
Thus, every strategy profile is an NE, and we have $\mathcal{N}^{0}_{u} = \reals_+^{n}$.

\paragraph{If $m \ge 1$.}
We assume that the claim holds for $m - 1$.
Let $v$ be a vertex, let $\budprof$ be a budget profile, and let $V$ be a neighbourhood of $\budprof$ in $\reals_+^{n}$.
We have to find a profile of $\mathcal{N}^{m}_{v}$ in $V$.
Since $V$ contains profiles whose entries are all positive, we may assume that the entries of $\budprof$ are all positive, and that $V$ is an open subset of $\reals^{n}$ whose profiles have positive entries.
Then every neighbourhood of a profile of $V$ contains an open neighbourhood of that profile included in $V$.

In each case below, we choose a successor $u^{\ast} \in E(v)$, a vector $\Delta \in \reals^{n}$, an offer profile $\offprof$, and a nonempty open set $O \subseteq V$, such that the following holds for every $\budprof'' \in O$: the offer profile $\offprof$ is compatible with $(v, \budprof'')$, it leads to the configuration $c^{\ast} = (u^{\ast}, \budprof'' + \Delta)$, and it satisfies the second hypothesis of \Cref{lem:ne-deterrence} from $(v, \budprof'')$.
That is, for every player~$i$, either $c^{\ast}$ is good for $i$, or every configuration of $D_i$ is bad for $i$, where $D_i$ is the set of configurations, other than $c^{\ast}$, to which a unilateral deviation of player~$i$ from $\offprof$ can lead from $(v, \budprof'')$.
This is enough.
Indeed, the set $O + \Delta$ is open and not empty, and it is included in $\reals_+^{n}$, since it is made of budget profiles reached with compatible offers.
Therefore, by induction hypothesis, it contains a profile $\budprof'' + \Delta \in \mathcal{N}^{m-1}_{u^{\ast}}$, with $\budprof'' \in O$.
Then, by \Cref{lem:ne-deterrence}, we have $\budprof'' \in \mathcal{N}^{m}_{v} \cap V$.

\smallskip
\emph{Control vertices.}
We first assume that $v$ belongs to a player~$i$.
Then the round does not change the budgets, and only the successor offered by player~$i$ matters.
If player~$i$ offers $u^{\ast}$, the round leads from $(v, \budprof'')$ to $(u^{\ast}, \budprof'')$, so we take $\Delta = 0$.
A deviation of another player does not change the configuration reached, and a deviation of player~$i$ leads to some configuration $(u, \budprof'')$ with $u \in E(v)$.
We then have two cases.
If we have $\budprof \in \longclosure{\win^{m-1}_{i, u^{\ast}}}$ for some $u^{\ast} \in E(v)$, then we fix such a successor $u^{\ast}$, and some $t > 0$ such that $\budprof + t \mathbf{e}_i \in V$.
By \Cref{lem:ne-robustness}(a), the profile $\budprof + t \mathbf{e}_i$ has an open neighbourhood $O \subseteq V$ that is included in $\win^{m-1}_{i, u^{\ast}}$.
Then, for every $\budprof'' \in O$, the configuration $c^{\ast} = (u^{\ast}, \budprof'')$ is good for $i$.
Otherwise, we fix any successor $u^{\ast} \in E(v)$.
By \Cref{lem:ne-robustness}(b), the profile $\budprof$ has an open neighbourhood $O \subseteq V$ that is included in $\win^{m-1}_{-i, u}$ for every $u \in E(v)$.
Then, for every $\budprof'' \in O$, every configuration to which a deviation of player~$i$ can lead is bad for $i$.

\smallskip
\emph{Bidding vertices.}
We now assume that $v$ is a bidding vertex.
For every player~$i$, we let
\begin{align*}
\rho_i = \max\set{\bid \in [0, \bud_i] \mid \exists u \in E(v),\ \budprof + f_i(\bid) \in \longclosure{\win^{m-1}_{i, u}}} ,
\end{align*}
with $\max \emptyset = -\infty$.
Intuitively, $\rho_i$ is the largest bid with which player~$i$ can win the round and reach $\longclosure{\win^{m-1}_{i, u}}$ for some successor $u$.
This maximum exists, since the set above is closed and bounded: it is the intersection of $[0, \bud_i]$ with a finite union of preimages of closed sets under the continuous maps $\bid \mapsto \budprof + f_i(\bid)$.
Note also that, for every profile $\budprof^{\circ}$ and every bid $\bid \le \bud^{\circ}_i$, the profile $\budprof^{\circ} + f_i(\bid)$ gives each player $\ell \neq i$ at least $\bud^{\circ}_\ell$, since $d_\ell \ge 0$.
Therefore, when the entries of $\budprof^{\circ}$ are positive, \Cref{lem:ne-robustness} can be applied to player~$i$ and to the profile $\budprof^{\circ} + f_i(\bid)$.
We then have two cases.

\smallskip
\emph{First case: we have $\rho_i \ge 0$ for some player~$i$.}
Let $j$ be a player for whom $\rho_j$ is maximal, let $\rho = \rho_j$, and let $u^{\ast} \in E(v)$ be a successor such that $\budprof + f_j(\rho) \in \longclosure{\win^{m-1}_{j, u^{\ast}}}$.
Player~$j$ will win the round with a bid slightly above $\rho$.
For that, we first give them a little more budget: we fix $t > 0$ such that the profile $\budprof' = \budprof + t \mathbf{e}_j$ is in $V$.
By \Cref{lem:ne-robustness}(a), we have $\budprof' + f_j(\rho) = \budprof + f_j(\rho) + t \mathbf{e}_j \in \interior{\win^{m-1}_{j, u^{\ast}}}$.
Therefore, by continuity, there is $\delta \in (0, t)$ such that $\budprof' + f_j(\beta) \in \interior{\win^{m-1}_{j, u^{\ast}}}$, where $\beta = \rho + \delta$.
Note that we have $0 < \beta < \bud_j + t = \bud'_j$.

Let now $i \neq j$ be another player, and let $u \in E(v)$.
Every bid $\bid \in [\beta, \bud_i]$ satisfies $\bid > \rho \ge \rho_i$, so, by definition of $\rho_i$, we have $\budprof + f_i(\bid) \notin \longclosure{\win^{m-1}_{i, u}}$.
Since $\longclosure{\win^{m-1}_{i, u}}$ is upward closed with respect to $\set{i}$, and since $\budprof + f_i(\bid)$ is favourable to $\budprof' + f_i(\bid)$ for $\set{i}$ (it only gives less to $j$), we also have $\budprof' + f_i(\bid) \notin \longclosure{\win^{m-1}_{i, u}}$.
Moreover, we have $\bud'_i = \bud_i$.
Therefore, we can apply \Cref{lem:ne-robustness}(c) to $\budprof'$ and to $\beta_0 = \beta$.
We obtain an open neighbourhood $O_{i, u}$ of $\budprof'$ such that, for every $\budprof'' \in O_{i, u} \cap \reals_+^{n}$ and every bid $\bid \in [\beta, \bud''_i]$, the configuration $(u, \budprof'' + f_i(\bid))$ is bad for $i$.

Let $O \subseteq V$ be an open neighbourhood of $\budprof'$ that is included in all the sets $O_{i, u}$, and such that every $\budprof'' \in O$ satisfies $\beta < \bud''_j$ and $\budprof'' + f_j(\beta) \in \win^{m-1}_{j, u^{\ast}}$.
Such a set exists, since we have $\beta < \bud'_j$ and $\budprof' + f_j(\beta) \in \interior{\win^{m-1}_{j, u^{\ast}}}$.
Let $\offprof$ be the offer profile in which player~$j$ offers $(u^{\ast}, \beta)$ and every other player offers $(u^{\ast}, 0)$, and let $\Delta = f_j(\beta)$.

Let $\budprof'' \in O$.
The offer profile $\offprof$ is compatible with $(v, \budprof'')$.
Since $\beta > 0$, player~$j$ is the unique highest bidder, so $\offprof$ leads to $c^{\ast} = (u^{\ast}, \budprof'' + f_j(\beta))$, which is good for $j$.
Now, let a player $i \neq j$ deviate, by offering $(u, \bid)$.
If $\bid < \beta$, then player~$j$ is still the unique highest bidder, and the configuration reached is still $c^{\ast}$.
If $\bid \ge \beta$, then the round is won either by $j$, and the configuration reached is again $c^{\ast}$, or by $i$.
In the latter case, the configuration reached is $(u, \budprof'' + f_i(\bid))$, with $\beta \le \bid \le \bud''_i$, and it is bad for $i$ since $\budprof'' \in O_{i, u}$.
Thus, every configuration of $D_i$ is bad for $i$.

\smallskip
\emph{Second case: we have $\rho_i = -\infty$ for every player~$i$.}
Then we have $\budprof + f_i(\bid) \notin \longclosure{\win^{m-1}_{i, u}}$ for every player~$i$, every $u \in E(v)$ and every bid $\bid \in [0, \bud_i]$.
Therefore, we can apply \Cref{lem:ne-robustness}(c) with $\beta_0 = 0$ to every player~$i$ and every $u \in E(v)$.
We obtain an open neighbourhood $O \subseteq V$ of $\budprof$ such that, for every $\budprof'' \in O$, every player~$i$, every $u \in E(v)$ and every bid $\bid \le \bud''_i$, the configuration $(u, \budprof'' + f_i(\bid))$ is bad for $i$.
We fix $u^{\ast} \in E(v)$, we let $\offprof$ be the offer profile in which every player offers $(u^{\ast}, 0)$, and we let $\Delta = 0$.
From every configuration $(v, \budprof'')$, whoever wins the round, the token moves to $u^{\ast}$ and nobody pays.
Thus, the offer profile $\offprof$ leads to $c^{\ast} = (u^{\ast}, \budprof'')$.
If a deviation of a player~$i$ leads to another configuration, then player~$i$ wins the round, since the other players bid $0$ for $u^{\ast}$.
Therefore, that configuration is of the form $(u, \budprof'' + f_i(\bid))$, with $u \in E(v)$ and $\bid \le \bud''_i$, and it is bad for $i$.

This concludes the induction, and the proof.
\end{proof}

The proof of \Cref{thm:almost-NE} shows more: there is an NE from every budget profile of an open dense set, which is a topological counterpart of a set of full measure.

\begin{corollary}
\label{cor:almost-NE-dense}
For any winner-linear $\bidmech$, the interior $\interior{\mathcal{N}_v}$ is dense in $\reals_+^{n}$ for every vertex $v$.
In particular, the budget profiles from which there is no NE form a nowhere dense subset of $\reals_+^{n}$.
\end{corollary}

\begin{proof}
We prove, by induction on $m \le k$, that $\interior{\mathcal{N}^{m}_{u}}$ is dense in $\reals_+^{n}$ for every vertex $u$, along the lines of the proof of \Cref{thm:almost-NE}.
For $m = 0$, we have $\mathcal{N}^{0}_{u} = \reals_+^{n}$.
Let $m \ge 1$, let $v$ be a vertex, and let $V$ be a nonempty open set of profiles with positive entries.
The proof of \Cref{thm:almost-NE} gives a successor $u^{\ast} \in E(v)$, a vector $\Delta \in \reals^{n}$, and a nonempty open set $O \subseteq V$ such that $O + \Delta \subseteq \reals_+^{n}$, and such that, for every $\budprof'' \in O$, we have $\budprof'' \in \mathcal{N}^{m}_{v}$ as soon as $\budprof'' + \Delta \in \mathcal{N}^{m-1}_{u^{\ast}}$, by \Cref{lem:ne-deterrence}.
By the induction hypothesis, the open set $O + \Delta$ meets $\interior{\mathcal{N}^{m-1}_{u^{\ast}}}$.
Thus, their intersection is a nonempty open set $O' + \Delta$, with $O' \subseteq O$, and we have $O' \subseteq \mathcal{N}^{m}_{v}$.
Therefore, the nonempty open set $O'$ is included in $\interior{\mathcal{N}^{m}_{v}} \cap V$.
Since the profiles with positive entries are dense in $\reals_+^{n}$, this shows that $\interior{\mathcal{N}^{m}_{v}}$ is dense in $\reals_+^{n}$.
For $m = k$, we obtain the first statement.
The second one follows, since the budget profiles from which there is no NE lie outside the open dense set $\interior{\mathcal{N}_v}$.
\end{proof}

\subsection{No Almost Existence of Nash Equilibria for All-pay}
\label{app:allpay-no-NE}

\propAllPayNotAlmostNE*

In this subsection, we drop the assumption that $\bidmech$ is winner-linear: $\bidmech$ is All-pay.

\begin{proof}
Consider the two-player All-pay game of \Cref{fig:allpay-not-almost-determined}, from the proof of \Cref{prop:bidprop-not-almost-determined}.
For $i \in \set{1, 2}$, the specification of player~$i$ is $\reachavoid^{\set{t_i}, \emptyset, 2}_{v}$.
Every play from $v$ visits exactly one of $t_1$ and $t_2$ within two steps, so every play is won by exactly one of the two players.

In such a game, an NE is the same as a winning strategy for one of the players.
Indeed, let $\stratprof$ be an NE, and assume, for example, that player~$1$ wins $\stratprof$.
Then player~$2$ has no strategy $\strat'_2$ such that $(\strat_1, \strat'_2)$ is winning for player~$2$.
Since every play is won by one of the two players, this means that $\strat_1$ is winning for player~$1$.

In the proof of \Cref{prop:bidprop-not-almost-determined}, we have shown that, for every budget profile $\budprof$ of the nonempty open set
\begin{align*}
O = \set{\budprof \in \reals_+^{2} \mid 0 < \bud_1 < \bud_2 < 2 \bud_1},
\end{align*}
neither player has a winning strategy from $(v, \budprof)$, whatever the tie-breaking mechanism.
Therefore, we have $\mathcal{N}_v \cap O = \emptyset$, hence $\longclosure{\mathcal{N}_v} \cap O = \emptyset$ since $O$ is open, and thus $\longclosure{\mathcal{N}_v} \neq \reals_+^{2}$.
\end{proof}

\section{Appendix for \Cref{sec:nash-computing}}
\label{app:nash-computation-section}

\subsection{More details on \Cref{ex:tie-breaking}}

Let us first compute the sets $\mathcal{N}^1(v)$.
    With least-index, the winner only depends on the bids: if player~$2$ or~$3$ won the round at $v$, they could propose their own target with the same bid instead.
    Hence player~$1$ has to win that round, with a bid that neither player~$2$ nor player~$3$ can exceed, hence $\mathcal{N}^{1}_{\mathrm{LI}}(v) = \set{\budprof \in \reals_+^3 \mid \bud_1 \geq \max(\bud_2, \bud_3)}$.
    With least-index endorsement, player~$1$ can also resolve the ties between players~$2$ and~$3$ (see \Cref{rem:endorsement}): if all players bid for $t_1$, players~$2$ and~$3$ bidding their whole budgets and player~$1$ bidding $0$, and if $\bud_2 = \bud_3$, then a deviation of player~$2$ or~$3$ produces at best a tie with the other one, in which $t_1$ is still elected.
    This gives $\mathcal{N}^{1}_{\mathrm{LIE}}(v) = \mathcal{N}^{1}_{\mathrm{LI}}(v) \cup \set{\budprof \in \reals_+^3 \mid \bud_2 = \bud_3}$: outside that set, one of players~$2$ and~$3$ is richer than the two others, and can win the round alone.

    Now, since $\mathcal{N}^1(z) = \emptyset$, the round at $v'$ has to move the token to $v$, in a configuration of $\mathcal{N}^1(v)$.
    With least-index endorsement, this is possible from every budget profile such that $\bud_3 < \bud_2 \leq 2\bud_3$: let players~$1$, $2$, and~$3$ offer $(v, 0)$, $(v, \bud_2 - \bud_3)$, and $(z, \bud_2 - \bud_3)$, respectively.
    The successor $v$, endorsed by player~$1$, is elected, player~$2$ wins and pays $\bud_2 - \bud_3$, and the token reaches $(v, (\bud_1, \bud_3, \bud_3))$.
    If player~$2$ bids less than $\bud_2 - \bud_3$, or bids $\bud_2 - \bud_3$ for $z$, then the token reaches $z$; if he bids more than $\bud_2 - \bud_3$, then the token reaches $z$, or $v$ with a budget smaller than $\bud_3$ for player~$2$, from where player~$3$ prevents him from winning.
    Similarly, a deviation of player~$3$ leaves the outcome unchanged, or sends the token to $z$, or makes player~$3$ pay more than $\bud_2 - \bud_3$, after which player~$2$ is richer than her and prevents her from winning at $v$.
    The case $\bud_2 < \bud_3 \leq 2\bud_2$ is symmetric.
    With least-index, on the other hand, the configuration reached at $v$ must satisfy $\bud_1 \geq \max(\bud_2, \bud_3)$, which is impossible when $\bud_1 < \min(\bud_2, \bud_3)$, since the round at $v'$ only decreases the budget of its winner.
    A case analysis on the winner of the round at $v'$ yields
    \begin{align*}
        \mathcal{N}^{2}_{\mathrm{LI}}(v') &= \set{\budprof \in \reals_+^3 \mid \min(\bud_2, \bud_3) \leq \bud_1 \text{ and } \max(\bud_2, \bud_3) \leq 2\bud_1}, \\
        \mathcal{N}^{2}_{\mathrm{LIE}}(v') &= \mathcal{N}^{2}_{\mathrm{LI}}(v') \cup \set{\budprof \in \reals_+^3 \mid \max(\bud_2, \bud_3) \leq 2\min(\bud_2, \bud_3)}.
    \end{align*}
    Both sets are cones, whose slices at $\bud_1 = 1$ are depicted in \Cref{fig:tie-breaking} (right).
\subsection{Characterization of Nash equilibria}
\label{app:Nk}

\thmNk*

\begin{proof}
    Let $k \geq 1$, and let $(v, \budprof)$ be a configuration.

    \paragraph{If such an offer profile exists, then there exists an NE from $(v, \budprof)$ with winner set $\players$.}

    \begin{itemize}
        \item \emph{Construction of the strategy profile $\stratprof$.}

    Let $\offprof$ be such an offer profile.
    Let $(v', \budprof') = \bidmech((v, \budprof), \offprof) \in \mathcal{N}^{k-1}$.
    By definition of $\mathcal{N}^{k-1}$, there is a strategy profile $\stratprof'$ from the configuration $(v', \budprof')$ that constitutes an NE with winner set $\players$ under horizon $k-1$.
    
    We define the strategy profile $\stratprof$ as follows.
    First, the players follow the offer profile $\offprof$; then, from the configuration $(v', \budprof')$, they follow the strategy profile $\stratprof'$.

    Moreover, if a player $j \not\in \players$ deviates and chooses, at the first step, an offer $\off'_j$, let $(v'', \budprof'') = \bidmech((v, \budprof), (\offprof_{-j}, \off'_j))$.
    By definition of $\offprof$ we have $(v'', \budprof'') \in \win_{-j}^{k-1}$.
    Therefore, there exists a strategy profile $\stratprof^{v''\budprof''}_{-j}$ from $(v'', \budprof'')$ against which player $j$ cannot win within $k-1$ steps: the players follow that strategy profile (and player $j$ plays arbitrarily).
    After every other history, the players' strategies are defined arbitrarily.

        \item \emph{With horizon $k$, the strategy profile $\stratprof$ is won by exactly the players in $\players$.}
        Indeed, when all players follow the strategy profile $\stratprof$, the game goes to the configuration $(v', \budprof')$, from which the players follow $\stratprof'$.
        Therefore, each player $j$ wins if and only if they win in the strategy profile $\stratprof'$, i.e., if and only if we have $j \in \players$.

        \item \emph{The strategy profile $\stratprof$ is an NE under horizon $k$.}
        Let $j$ be a player that loses the strategy profile $\stratprof$, i.e. $j \not\in \players$.
        Let $\strat'_j$ be an alternative strategy for player $j$.

        We then have two cases.
        If player $j$ does not deviate at the first step, then the configuration $(v', \budprof')$ is reached, and all players except $j$ follow the strategy profile $\stratprof'_{-j}$.
        Otherwise, a configuration $(v'', \budprof'')$ is reached, and they follow the strategy profile $\stratprof^{v''\budprof''}_{-j}$.
        In both cases, player $j$ cannot win within $k-1$ steps, hence they have no profitable deviation.
    \end{itemize}

        \paragraph{If $(v, \budprof) \in \mathcal{N}^k$, then such an offer profile exists.}

        Let $\stratprof$ be an NE, from the configuration $(v, \budprof)$, with winner set $\players$.
        Let $\offprof$ be the offer profile that is performed at the first step, and let $(v', \budprof') = \bidmech((v, \budprof), \offprof)$.
        
        Let $\stratprof'$ be the strategy profile that is followed from that configuration.
        The strategy profile $\stratprof'$ has winner set $\players$, and every profitable deviation in $\stratprof'$ under horizon $k-1$ would entail a profitable deviation in $\stratprof$ under horizon $k$, hence the strategy profile $\stratprof'$ is an NE under horizon $k-1$.
        By definition of $\mathcal{N}^{k-1}$, we have $(v', \budprof') \in \mathcal{N}^{k-1}$.

        Moreover, for every player $j \notin \players$, if player $j$ deviates from their strategy and chooses an offer $\off'_j$, then let $(v'', \budprof'') = \bidmech((v, \budprof), (\offprof_{-j}, \off'_j))$.
        Since the strategy profile $\stratprof$ is an NE, whichever strategy player $j$ chooses after having reached $(v'', \budprof'')$, they cannot win within horizon $k-1$.
        Therefore, we have $(v'', \budprof'') \in \win^{k-1}_{-j}$, and thus $\offprof$ is such an offer profile.
\end{proof}

\subsection{Computation of Nash Equilibria} \label{app:nash-computation}

\thmNashComputation*

\begin{proof}
    As in \Cref{sec:winning-general}, we represent sets of budget profiles by LRA formulas whose free variables are the budgets, and for such a formula $\psi$, we write $\llbracket\psi\rrbracket = \set{\budprof \in \reals_+^n \mid \psi(\budprof)}$.
    We denote by $\omega_{\vertprof, i}(\bidprof)$ the LRA formula that evaluates to true if and only if we have $\winf(\vertprof, \bidprof) = i$.

    We also use the formulas $\cp_Q$ from \Cref{sec:winning}:
    the offer profiles compatible with $(v, \budprof)$ are exactly the pairs $(\vertprof, \bidprof)$ such that $\vertprof \in \E(v)^n$ and $\cp_{[n]}(\budprof, \bidprof)$ holds.

    From Appendix~\ref{app:winning-fixed-ties}, we know that we can compute in time $\length^{2^{O(nK)}}$, for each $v, j$, and $k$, a formula $\lambda^k_{j,v}$ such that $\llbracket\lambda^k_{j,v}\rrbracket = \set{\budprof \mid (v, \budprof) \in \win^k_{-j}}$.
 
    \paragraph{The $\Post$ operator.}
    Let $v \in \V$, let $\vertprof \in \E(v)^n$, and let $i \in [n]$.
    If $v \in \Vbid$, we let $\omega^v_{\vertprof, i} = \omega_{\vertprof, i}$ and $\pay^v_i = \pay_i$.
    If $v \in \V_\ell$, we let $\omega^v_{\vertprof, i} = \top$ if $i = \ell$ and $\omega^v_{\vertprof, i} = \bot$ otherwise, and $\pay^v_i(\budprof, \bidprof) = \budprof$.
    Given a family $\boldsymbol{\psi} = (\psi_w)_{w \in \V}$ of LRA formulas whose free variables are the budgets, we define
    \[
        \Post^v_{\vertprof}[\boldsymbol{\psi}](\budprof, \bidprof) \coloneqq \bigwedge_{i \in [n]} \Big(\omega^v_{\vertprof, i}(\bidprof) \rightarrow \psi_{u_i}\big(\pay^v_i(\budprof, \bidprof)\big)\Big).
    \]

\begin{lemma}
    The formula $\Post^v_{\vertprof}[\boldsymbol{\psi}](\budprof, \bidprof)$ evaluates to true if and only if we have
    $$\bidmech((v, \budprof), (\vertprof, \bidprof)) \in \set{(w, \budprof') \mid w \in \V,\ \budprof' \in \llbracket\psi_w\rrbracket}.$$
\end{lemma}

\begin{proof}
    Let $\budprof \in \reals_+^n$, and let $\bidprof$ be a bid profile compatible with $\budprof$.
    Exactly one player $i$ satisfies $\omega^v_{\vertprof, i}(\bidprof)$, namely $\winf(\vertprof, \bidprof)$ if $v \in \Vbid$, and $\ell$ if $v \in \V_\ell$; for that player, we have $\bidmech((v, \budprof), (\vertprof, \bidprof)) = (u_i, \pay^v_i(\budprof, \bidprof))$, where $\pay^v_i(\budprof, \bidprof) \in \reals_+^n$.
    Hence the conclusion.
\end{proof}

    \paragraph{The sets $\mathcal{N}^k$.}
    For each vertex $v$, we denote by $\mathcal{N}^k(v)$ the set of budget profiles $\budprof$ such that $(v, \budprof) \in \mathcal{N}^k$.
    Let us define formulas of the form $\nu^k_v$, where the free variables are the budgets, which will define the set $\mathcal{N}^k(v)$.
    
    For each vertex $v$, we let $\nu^0_v = \top$ if $\players = \set{i \in [n] \mid v \in T_i}$, and $\nu^0_v = \bot$ otherwise.
    For each vertex $v$, each $k \in [0;K]$, each $\vertprof \in \E(v)^n$, and each player $j \in \notplayers$, we let
    \[
        \Delta^k_{v, \vertprof, j}(\budprof, \bidprof) \coloneqq \bigwedge_{u' \in \E(v)} \forall \bid'_j\; \Big(\cp_{\set{j}}(\budprof, \bid'_j) \rightarrow \Post^v_{(\vertprof_{-j}, u')}[\boldsymbol{\lambda}^k_j]\big(\budprof, (\bidprof_{-j}, \bid'_j)\big)\Big),
    \]
    which states that every deviation of player~$j$ from the offer profile $(\vertprof, \bidprof)$ leads to the winning region $\win^k_{-j}$, and
    \[
        \nu^{k+1}_v \coloneqq \QE\Big(\bigvee_{\vertprof \in \E(v)^n} \exists \bidprof\; \Big(\cp_{[n]}(\budprof, \bidprof) \wedge \Post^v_{\vertprof}[\boldsymbol{\nu}^k](\budprof, \bidprof) \wedge \bigwedge_{j \in \notplayers} \Delta^k_{v, \vertprof, j}(\budprof, \bidprof)\Big)\Big),
    \]
    where $\boldsymbol{\nu}^k = (\nu^k_w)_{w \in \V}$.
    We now show that the formulas $\nu_v^k$ define the regions $\mathcal{N}^k(v)$.

    \begin{lemma}
        For every vertex $v$ and integer $k$, we have $\llbracket\nu^k_v\rrbracket = \mathcal{N}^k(v)$.
    \end{lemma}

    \begin{proof}
        We proceed by induction on $k$.
        For $k = 0$, every strategy profile from $v$ is an NE whose winners are exactly the players $i$ such that $v \in T_i$, hence $\llbracket\nu^0_v\rrbracket = \mathcal{N}^0(v)$.
        Assume now the claim for $k$, and let $\budprof \in \reals_+^n$.
        By the characterization in \Cref{thm:Nk}, $\budprof \in \mathcal{N}^{k+1}(v)$ if and only if there exists an offer profile $\offprof = (\vertprof, \bidprof)$ compatible with $(v, \budprof)$ such that $\bidmech((v, \budprof), \offprof) \in \mathcal{N}^k$, and such that $\bidmech((v, \budprof), (\offprof_{-j}, \off'_j)) \in \win^k_{-j}$ for every player $j \in \notplayers$ and every offer $\off'_j = (u', \bid'_j)$ of player~$j$ compatible with $(v, \budprof)$, i.e., such that $u' \in \E(v)$ and $\cp_{\set{j}}(\budprof, \bid'_j)$ holds.
        By induction hypothesis, since $(\offprof_{-j}, \off'_j) = ((\vertprof_{-j}, u'), (\bidprof_{-j}, \bid'_j))$, the formula to which $\QE$ is applied above expresses exactly that condition.
    \end{proof}

    \paragraph{Complexity.}
    We implement $\QE$ as in the proof of \Cref{thm:winning-general}: eliminating $m$ variables successively from a formula of length $L \geq 2$ has cost and output length at most $L^{c^m}$, for an absolute constant $c > 1$.
    Let $L_k \geq 2$ bound the length of every formula $\lambda^k_{j,v}$ and $\nu^k_v$.
    Since the formulas $\omega_{\vertprof, i}$ are part of the input, every formula $\omega^v_{\vertprof, i}$ has length at most $\length$; and substituting the rational linear expressions $\pay^v_i(\budprof, \bidprof)$ for the budget variables of a formula multiplies its length by a factor polynomial in $\length$.
    Consequently, in each disjunct of the formulas to which $\QE$ is applied in the definitions of $\lambda^{k+1}_{j,v}$ and $\nu^{k+1}_v$, the part outside the universal blocks, as well as each universal block quantified over $\bid_j$ or $\bid'_j$, has length at most $(\length L_k)^a$, for an absolute constant $a \geq 1$.
    We first eliminate the variable of each universal block, which yields a quantifier-free formula of length at most $(\length L_k)^{ac}$; as each disjunct contains at most $n|\E(v)| \leq \length^2$ universal blocks, its matrix then has length at most $(\length L_k)^a + \length^2 (\length L_k)^{ac} + \length^2 \leq (\length L_k)^{ac+4}$.
    We then eliminate the at most $n$ existential bid variables of each disjunct, which yields length at most $(\length L_k)^{(ac+4)c^n}$; and there are at most $|\E(v)|^n \leq \length^n$ disjuncts.
    Hence $L_{k+1} \leq (\length L_k)^{(ac+4)c^n + n + 1}$, and the time needed to compute one formula $\lambda^{k+1}_{j,v}$ or $\nu^{k+1}_v$ from the formulas of level $k$ is bounded by an expression of the same form.    
    So there is a bound $q = 2^{O(n)}$, with $q \geq 2$, such that $L_{k+1} \leq (\length L_k)^q$ and each formula of level $k+1$ can be computed in time $(\length L_k)^q$.
    % Writing $L_k \leq \length^{a_k}$, we may take $a_0 = 1$ and $a_{k+1} = q(a_k + 1)$; by induction on $k$, we get $a_k + 1 \leq 2(2q)^k$, hence $a_k = 2^{O(n(k+1))}$.
    % Therefore, every formula of level $k+1 \leq K$ is computed in time at most $(\length L_k)^q \leq \length^{a_{k+1}} \leq \length^{a_K}$, and every formula of level $0$ in time polynomial in $\length$.
    By induction, we get that the level $k$ formulae can be computed in time $\length^{2(2q)^k} = \length^{2^{O(nk)}}$.
    
    The algorithm computes the $(K+1)|\V|$ formulas $\nu^k_v$, and the at most $nK|\V|$ formulas $\lambda^k_{j,v}$ with $j \notin \players$ and $k < K$, which gives the total time
    \[
        (n+1)(K+1)|\V| \big(\length^{2^{O(nK)}} + \length^{O(1)}\big) =  \length^{2^{O(nK)}}.
    \]
    As in \Cref{thm:winning-general}, the bound depends on the numerical value of $K$.
\end{proof}

\end{document}